\documentclass[reqno,11pt]{amsart}

\usepackage[nosort,nocompress,noadjust]{cite}

\usepackage[hyphens]{url}

\usepackage{graphicx}
\usepackage{amssymb}
\usepackage{amsmath}
\usepackage{amsfonts}
\usepackage{amsthm}
\usepackage[svgnames]{xcolor}
\usepackage{hyperref}
\usepackage[mathscr]{eucal}
\usepackage{enumerate}
\usepackage{times}
\usepackage{authblk}
\usepackage[foot]{amsaddr}
\usepackage{comment}
\usepackage{mathrsfs}

\usepackage{upgreek}
\usepackage{mathrsfs}
\usepackage{graphicx}

\usepackage{physics}
\usepackage{cleveref}

\usepackage[normalem]{ulem}

\usepackage{cancel}
\usepackage{tikz}

\numberwithin{equation}{section}
\allowdisplaybreaks[1]

\theoremstyle{plain}
\newtheorem{Def}{Definition}[section]
\newtheorem{Thm}[Def]{Theorem}
\newtheorem{Prop}[Def]{Proposition}
\newtheorem{Lemma}[Def]{Lemma}
\newtheorem{Corollary}[Def]{Corollary}

\theoremstyle{definition}
\newtheorem{Remark}[Def]{Remark}

\newcommand{\beq}{\begin{equation}}
\newcommand{\eeq}{\end{equation}}
\newcommand{\Proof}{\begin{proof}}
\newcommand{\QED}{\end{proof} \noindent}

\newcommand{\M}{\mathcal{M}}

\newcommand{\R}{\mathbb{R}}

\newcommand{\Riem}{{\rm Riem}}
\newcommand{\Ric}{{\rm Ric}}
\newcommand{\A}{\mathcal{A}}

\newcommand{\Fl}{{\rm Fl}}

\newcommand{\Hess}{\operatorname{Hess}}

\newcommand{\eps}{\varepsilon}

\newcommand{\loc}{\ensuremath{\text{loc}}}

\DeclareMathOperator*{\esssup}{ess\,sup}

\newcommand{\U}{\mathbf{U}}

\title[Trapped Surfaces and Null Incompleteness]{Trapped Surfaces and Null Incompleteness in H\"older Spacetimes with $L^p$ Curvature}
\author{Michael Kunzinger}
\thanks{M.\ Kunzinger, R.\ Steinbauer, and I.\ Vega-Gonz\'alez:
  Faculty of Mathematics, University of Vienna,
  Oskar-Morgenstern-Platz 1, 1090 Wien, Austria.}
\email{michael.kunzinger@univie.ac.at}

\author{Moritz Reintjes}
\thanks{M.\ Reintjes: Department of Mathematics,
  City University of Hong Kong, SAR Hong Kong.}
\email{moritzreintjes@gmail.com}

\author{Roland Steinbauer}
\email{roland.steinbauer@univie.ac.at}

\author{In\'es Vega-Gonz\'alez}
\email{ines.vega.gonzalez@univie.ac.at}


\begin{document}

\begin{abstract}

We develop the concepts of trapped surfaces and null focusing for
H\"older continuous Lorentzian metrics $g\in W^{1,p}_{\mathrm{loc}}$ with
$\mathrm{Riem}[g]\in L^p_{\mathrm{loc}}$, where $2n<p<\infty$ and $n\geq3$
is the spacetime dimension. Such metrics need not be locally Lipschitz.
Our approach is based on a new notion of smeared-out null expansions, which
we combine with RT-regularisation and manifold convolution, extending our
earlier work on the Hawking singularity theorem from timelike to null
geometry. By means of elliptic regularity theory, RT-regularisation raises the regularity of the metric by one derivative, but the change of atlas it requires lowers the regularity of surfaces below $C^2$. We therefore define these expansions on a spacetime neighbourhood of a spacelike surface $S$ of codimension two and show that the resulting trapping condition is invariant under RT-regularisation and stable under manifold convolution. As an application we prove the first analytic Penrose singularity theorem beyond $C^1$-regularity. In fact, if the spacetime satisfies the null energy condition almost everywhere and admits a noncompact Cauchy surface, and if $S$ is closed, acausal and future trapped in this sense, then the spacetime is future null geodesically incomplete in the sense of RT-geodesics.

\end{abstract}

\maketitle

\tableofcontents

\section{Introduction}

Closed trapped surfaces and the focusing of null geodesics are among the
central concepts of General Relativity. Following Penrose
\cite{Pen:65}, a closed spacelike surface of codimension two is called
future trapped if its area element initially decreases along both families
of future-directed orthogonal null geodesics, i.e., if both of its future null
expansions are negative. Under the null energy condition (NEC) these geodesics
are focused and cannot remain maximising beyond a finite affine parameter.
This line of argument allowed Penrose to dispense with spherical symmetry in the
study of gravitational collapse. His singularity theorem states that a spacetime which satisfies the NEC and admits a noncompact Cauchy surface is future null geodesically incomplete if it contains a closed future trapped surface.
Since then, trapped surfaces and null focusing have been fundamental to the
theory of singularities and black holes \cite{HP:70,HE:73,SG:15}.

In this paper we develop these concepts for  H\"older continuous metrics with $L^p$-bounded curvature, which in general fail to be locally Lipschitz, the usual threshold for a full causality theory \cite{CG:12,GKSS:20}. Our approach is based on a new notion of \emph{smeared-out null expansions}, which we combine with RT-regularisation \cite{ReintjesTemple_essreg}. The latter raises the regularity
of the metric by one derivative using elliptic regularity theory. This, however, comes at the price of a change of atlas, which lowers the regularity of the surfaces below the classical threshold of $C^2$. This is where the smeared-out null expansions enter. Then, to apply the classical focusing arguments, a further regularisation based on manifold convolution is necessary. A combination
of these two regularisation methods was put forward in \cite{KunReiSteVeg_Hawking} to treat the mean curvature of spacelike hypersurfaces and timelike focusing. Here we extend this set of ideas to null geometry and null focusing, where the surfaces have codimension two and the energy condition only constrains null vectors, while the null cones change under regularisation. As an application of the new techniques we prove the Penrose theorem at this regularity, the first analytic one below $C^1$.
\vskip6pt

In more detail, we consider a globally hyperbolic spacetime $(\M,g)$ of
dimension $n\geq3$ under the regularity assumptions
\[
  g\in W^{1,p}_{\loc},\qquad \Riem[g]\in L^p_{\loc},
  \qquad 2n<p<\infty .
\]
The metric is thus H\"older continuous of exponent
$\alpha=1-n/p\in(1/2,1)$. Its first
weak derivatives are locally square integrable and its inverse
is locally bounded, so that its curvature is (stably) defined as a
distribution in the sense of Geroch-Traschen \cite{GT:87,LM:07,SV:09}.

The additional integrability assumption on the full Riemann tensor
allows us, in particular, to impose the NEC in an almost
everywhere sense. Moreover, it enables the use of
our main technical tool, the RT-regularisation of Reintjes-Temple
\cite{ReintjesTemple_ell1,ReintjesTemple_ell4,ReintjesTemple_essreg}, which
allows us to raise the regularity of the metric by one derivative to
$W^{2,p}_{\loc}\subset C^{1,\alpha}_{\loc}$, at the cost of changing to a merely
$W^{2,p}_{\loc}$-related atlas. The change of atlas is a $C^{1,\alpha}_{\loc}$-diffeomorphism, so that causal relations, global hyperbolicity, and the Cauchy surface property are unchanged.
At this point the spacetime metric has the regularity required for the
Penrose theorem for $C^1$-metrics in \cite[Thm.~5.7]{G:20}. There are,
however, two obstructions to applying Graf's theorem in the new atlas and overcoming them
is the core of this paper.

The first obstruction concerns the trapped surface, which that theorem
requires to be smooth in the atlas in which the metric is $C^1$. Now, in
this atlas, surfaces which are smooth in the original one are merely of
regularity $C^{1,\alpha}_{\loc}$. This is below the threshold of $C^2$ for the
classical definition of the null expansions of a spacelike surface. Indeed,
the second derivatives of their defining functions are only in $L^p_{\loc}(\M)$ and need not have traces on the surface, and in the
original atlas the Christoffel symbols entering the classical expansions
present the same difficulty. We therefore introduce \emph{smeared-out null
expansions} on a spacetime neighbourhood of such a surface and call the latter
future trapped if both of them are essentially bounded above by a negative
constant. For smooth data this condition is equivalent to classical trappedness  (Proposition~\ref{prop:rough-classical-trapped-equivalence}).

The second obstruction concerns the null energy condition. The one of
\cite[Def.~5.1]{G:20} requires a distributional lower bound on smooth fields
which are sufficiently close to null and have unit length in an auxiliary
Riemannian metric. Our almost everywhere condition only constrains null
vectors and is strictly weaker (even in the new atlas, Remark~\ref{rem:rough-NEC-graf}).

To apply the classical focusing arguments, we further regularise the
metric and the surfaces in the new atlas by manifold convolution, building
on \cite{KunReiSteVeg_Hawking}. We approximate $g\in W^{2,p}_{\loc}$ by smooth metrics $\check g_\eps\prec g$ with narrower light cones, a technique that goes back to \cite{CG:12}. Moreover, we smooth the defining functions of a trapped surface $S$, whose common zero set near $S$ is now a moving surface $S_\eps$. Our two main technical results show that the trapping condition and the null energy condition are stable under this procedure.

The first one is an approximation theorem for null expansions
(Theorem~\ref{Prop:Mean-curvature-convergence}). On compact sets $K$, the
null expansions computed from the smooth data differ from the convolution
of the smeared-out null expansions by at most $C_K\eps^{1-2n/p}$. The
exponent comes from pairing a $W^{1,p}$ coefficient with an $L^p$ Hessian in
a Friedrichs-type estimate. This is where the restriction $p>2n$ enters, which goes beyond the condition $p>n$ necessary for the rest of our arguments, in particular, the RT-regularisation itself. As a consequence, the surfaces $S_\eps$ are future trapped for $\check g_\eps$, with a uniform negative upper bound on their classical null expansions (Corollary~\ref{cor:mc-uniform-trapping}).

The second one is a stability result for null Ricci bounds
(Proposition~\ref{prop:nec-Ricci-compact}). Here the difficulty is that a
null vector for $\check g_\eps$ need not be null for $g$.
%We use the $L^p$ bound on $\Ric[g]$ to control the error in replacing a nearly null vector by a $g$-null one in the convolution.
On each compact subset of $T\M$ disjoint from the zero section we obtain $\Ric[\check g_\eps](v,v)\geq-\delta$ on $\check g_\eps$-null vectors, for any prescribed $\delta>0$ and all sufficiently small $\eps$. Thus the first result controls the initial expansions and the second one the curvature entering the focusing argument.
\vskip6pt

Our main application concerns Penrose's singularity theorem. Its
classical proof, like those of the Hawking and Hawking-Penrose theorems,
requires the metric to be at least $C^2$. This raises the question, already
discussed by Hawking and Ellis in \cite[Sec.~8.4]{HE:73} (see also
\cite[Sec.~6.1]{Sen:98}), whether the singularity theorems do indeed imply
geodesic incompleteness, or just a relatively harmless drop in regularity to
a rough but otherwise non-singular geometry.

We prove the following first analytic Penrose theorem beyond $C^1$-regularity. Let $(\M,g)$ be as above and
satisfy the NEC a.e. Suppose that $\M$ has a noncompact Cauchy
surface and contains a smooth, acausal, closed spacelike surface $S$
of codimension two. If $S$ is future trapped in the above sense, then
$(\M,g)$ is future null geodesically incomplete
(Theorems~\ref{thm:main-penrose} and~\ref{thm:app-penrose}). Thus, under these hypotheses, a drop in regularity to the class considered here does not suffice to avoid null incompleteness.

Here geodesic completeness is understood in terms of \emph{RT-geodesics}
\cite{ReintjesTemple_geod,KunReiSteVeg_Hawking}, i.e., classical solutions
of the geodesic equation in the new atlas. Their affine parametrisation and
completeness are independent of the regularising atlas
\cite[Lem.~3.3]{KunReiSteVeg_Hawking}. Observe that in the original atlas the
Christoffel symbols are merely in $L^p_{\loc}$ and not even Filippov's
solution concept \cite{Fil:88} (which has been useful in case of
$L^\infty$-Christoffel symbols \cite{Ste:14,LLS:21}) applies. RT-geodesics
with given initial data may be nonunique, and our arguments allow for
this.

A refinement of the proof of the theorem gives more: if both smeared-out
null expansions are essentially bounded above by $-\kappa<0$ near $S$, there
is a future inextendible null RT-geodesic which starts on $S$ in one of its
two future null normal directions, remains in the future horismos
$E^+_g(S)=J^+_g(S)\setminus I^+_g(S)$, and has affine length at most
$(n-2)/\kappa$ in the corresponding normalisation, the same bound as in
the smooth case (Corollary~\ref{cor:main-incomplete-generator} and
Remark~\ref{rem:app-incomplete-generator}). Moreover, without the noncompactness assumption,
future null RT-completeness implies that $E^+_g(S)$ is
compact and homeomorphic to every Cauchy surface
(Theorem~\ref{thm:main-compact-horismos} and Theorem \ref{thm:app-penrose}).
%\medskip

Regularisation-based extensions of the Penrose theorem are available for $C^{1,1}$-metrics \cite{KSV:15} and for $C^1$-metrics
\cite{G:20}. Beyond $C^1$, results of this type are so far only available
for the Hawking theorem, namely for locally Lipschitz metrics
\cite{CGHKS:25} and, below Lipschitz, under the regularity assumptions of
this paper \cite{KunReiSteVeg_Hawking}. The Hawking-Penrose theorem and the Gannon-Lee theorem are also known for $C^1$-metrics \cite{KOSS:22,SS:21}. Compared to the Penrose theorem for $C^1$-metrics, our assumptions lower the differentiability of the metric in its given atlas while imposing an integrability condition on curvature which does not follow from $C^1$-regularity.

In a parallel development, synthetic versions of geodesic focusing and the singularity
theorems have been proved using optimal transport in Lorentzian length
spaces \cite{KS:18}: the Hawking theorem by Cavalletti-Mondino \cite{CM:24}
and, building on \cite{McC:24,K:24,CMM:25a}, a Penrose theorem for continuous
spacetimes by Cavalletti-Manini-Mondino \cite[Cor.~8.8]{CMM:25b}. 
The compatibility of the synthetic with the analytic approach
hinges on the subtle relation between distributional and synthetic energy
conditions. For related results on Riemannian and timelike Ricci bounds see 
\cite{KOV:22,BC:24,MR:25} and, for locally Lipschitz
spacetimes, \cite{BS:26}. For spacetimes of the regularity considered in
this paper nothing definite is known so far.

Together with \cite{KunReiSteVeg_Hawking}, the present work provides a
common approach to timelike and null focusing for H\"older continuous
metrics with $L^p$-bounded curvature.
\vskip6pt

We organise our work as follows: We fix our notation and conventions in Section~\ref{sec:preliminaries} where we also recall the smooth focal estimate, while in  Section~\ref{Sec_RT} we summarise the necessary results on RT-regularisation. Section~\ref{sec:rough} deals with the trapped-surface
condition and the NEC, and Section~\ref{sec:mean-curvature-approximation}
proves the approximation theorem for the null expansions. The null
Ricci and horismos estimates of Section~\ref{sec:nec-approximation}
enter the proofs of the main results in Section~\ref{sec:penrose-proof}.
Finally, Appendix~\ref{app:coorientation} treats one-sided surfaces, whereas the main text assumes $S$ to be cooriented in a Cauchy surface, i.e., two-sided.
Reversing the local choice of normal interchanges the two expansions,
so their simultaneous negativity can be imposed locally. A
two-sheeted spacetime cover then allows us to apply the cooriented
theorem upstairs and descend its conclusions to $\M$.

%%%%%%%%%%%%%%%%%%%%%%%%%%%%%%%%%%%%%%%%%%%%%%%%%%%%%%%%%%%%%%%%%%%%
\vspace{1cm}
%%%%%%%%%%%%%%%%%%%%%%%%%%%%%%%%%%%%%%

\section{Prerequisites and conventions}\label{sec:preliminaries}

In this section we collect preliminaries used throughout the paper, thereby fixing our notation and conventions. Our standard references are \cite{ONe:83} for Lorentzian geometry, \cite{Min:19} for causality theory, \cite{Sae:16} for Lorentzian geometry with continuous metrics, and \cite[Sec.\ 2]{KOSS:22} for distributions on manifolds.

\subsection{Lorentzian geometry}\label{sec:lor}

Throughout $\M$ denotes a connected, Hausdorff, second countable manifold of dimension $n\geq 3$.
We fix a smooth atlas as a background differentiable structure and work with it unless another atlas is explicitly specified.
To accommodate the changes of coordinates arising from RT-regularisation, we also consider atlases whose transition maps have regularity $W^{2,p}_\loc$, with $p>n$.
Here $W^{s,p}_\loc$ denotes the local Sobolev space of integer order $s\geq 1$ and integrability exponent $1\leq p\leq\infty$.
For $n<p<\infty$, Morrey's inequality gives
\[
W^{s,p}_\loc\subset C^{s-1,\alpha}_\loc \quad\mbox{where}
\quad \alpha=1-\frac{n}{p},
\]
so these coordinate changes are at least $C^{1,\alpha}_\loc$.
In case $p=\infty$, we use the identifications
$W^{1,\infty}_\loc=C^{0,1}_\loc$ and $W^{2,\infty}_\loc=C^{1,1}_\loc$.
Since tensor regularity depends on the differentiable structure, we write $g\in W^{s,p}_{\A,\loc}$ when it is necessary to specify the atlas $\A$ in which the metric components have this regularity.

A Lorentzian metric $g$ on $\M$ is assumed to be at least continuous unless stated otherwise, and to have signature $(-,+,\dots,+)$.
A \emph{spacetime} is a pair $(\M,g)$ equipped with a time orientation, which we represent by a smooth timelike vector field in the chosen background smooth structure.
We call $(\M,g)$ a $C^k$-spacetime if $g$ is of class $C^k$, $k=0,1,\dots$, and use analogous terminology for Sobolev and Lipschitz regularity.
When the choice of atlas matters, we write $(\M,\A,g)$.

Our main interest is in metrics $g\in W^{1,p}_\loc$ with $p>n$.
For finite $p$, such metrics are locally H\"older continuous with exponent $\alpha=1-n/p$, but need not be locally Lipschitz. Continuity and pointwise nondegeneracy imply that $g^{-1}$ is locally bounded and in $W^{1,p}_\loc$ by the weak differentiation formula for the inverse.
In particular, since $p>n\geq 2$, both $g$ and $g^{-1}$ belong to $W^{1,2}_\loc\cap L^\infty_\loc$, and the metric is uniformly nondegenerate on compact sets.
Thus these metrics belong to the Geroch-Traschen class and admit distributional curvature tensors \cite{GT:87,LM:07,SV:09}. Throughout the paper we use $C>0$ to denote a generic constant, which may change from step to step.

For the classical curvature and hypersurface formulas below, we assume that $g$ is at least $C^2$ and denote its Levi-Civita connection by $\nabla$ and write
\begin{align}
R(X,Y)Z&=R_{XY}Z
:=\nabla_{[X,Y]}Z-[\nabla_X,\nabla_Y]Z,
\quad \mbox{and}\\
\mathrm{Ric}(X,Y) &=\sum_{i=1}^{n}\eps_i g(R(X,E_i)Y,E_i)
=-\sum_{i=1}^{n}\eps_i g(R(E_i,X)Y,E_i),
\end{align}
for its Riemann and Ricci tensor, respectively. Here $X,Y,Z\in\mathfrak{X}(\M)$, $(E_1,\dots,E_n)$ is a local orthonormal frame and $\eps_i:=g(E_i,E_i)=\pm1$.

\medskip

We will work in the following setup: Let $\Sigma\subset\M$ be a smooth spacelike hypersurface with future directed unit normal $n$, i.e., $g(n,n)=-1$, and let $\nabla^\Sigma$ denote the Levi-Civita connection its induced Riemannian metric. Further, let $S\subset\Sigma$ be a smooth hypersurface in $\Sigma$, hence a spacelike submanifold of codimension two in $\M$, which we assume to be two-sided. This is automatic if $S$ is a regular level set of a function on $\Sigma$, which is the situation of Section \ref{sec:rough}, and the assumption is removed altogether in Appendix \ref{app:coorientation}. We may hence choose a global unit normal $m$ to $S$ in $\Sigma$, i.e.\ $g(m,m)=1$ and $g(n,m)=0$, which we call `outer'. Note that this a mere convention, reversing it interchanges the null normals $\ell^\pm$ below.
Along $S$ we then have the orthogonal decomposition $T\M=TS\oplus\mathrm{span}\{m\}\oplus\mathrm{span}\{n\}$, and the two future directed null normals to $S$ determined by $(n,m)$ are
\begin{equation}\label{eq:smooth-ell-pm}
\ell^\pm:=n\pm m .
\end{equation}

\begin{figure}[htbp]
  \centering
  \def\SheetBend{0.050}
  \def\Sradius{1.22}
  \begin{tikzpicture}[
    x={(1.50cm,0.12cm)}, y={(0.82cm,-0.57cm)}, z={(0cm,1.64cm)},
    line cap=round, line join=round, font=\small,
    every node/.style={inner sep=2pt},
    sheet/.style={fill=SteelBlue!8, draw=SlateGray!65, line width=.5pt},
    guide/.style={draw=SlateGray!32, line width=.35pt},
    section curve/.style={draw=DarkSlateGray, line width=.9pt},
    vector/.style={->, >=stealth, draw=black!85, line width=.95pt},
    null vector/.style={vector, draw=Sienna!85!black},
    variable=\t, samples=25, smooth,
    declare function={
      sheetz(\u,\v)=\SheetBend*(.45*\v*\v-\u*\u);
      curveu(\t)=\Sradius*(cos(\t)-1);
      curvev(\t)=\Sradius*sin(\t);
    }
  ]
    % Boundary and coordinate curves of the same surface patch.
    \path[sheet]
         plot[domain=-3.05:2.06] (\t,-1.85,{sheetz(\t,-1.85)})
      -- plot[domain=-1.85:1.92] (2.06,\t,{sheetz(2.06,\t)})
      -- plot[domain=2.06:-3.05] (\t,1.92,{sheetz(\t,1.92)})
      -- plot[domain=1.92:-1.85] (-3.05,\t,{sheetz(-3.05,\t)})
      -- cycle;
    \foreach \u in {-1.65,.78}
      \draw[guide] plot[domain=-1.85:1.92] (\u,\t,{sheetz(\u,\t)});
    \draw[guide] plot[domain=-3.05:2.06] (\t,-.82,{sheetz(\t,-.82)});

    \node at (1.58,.65,{sheetz(1.58,.65)}) {$\Sigma$};
    \node at (-2.65,-.35,.96) {$\M$};

    % S is the lift of a circle. At t=0 it passes through P
    % with tangent in the positive v-direction.
    \draw[section curve] plot[smooth cycle, domain=-180:170, samples=36]
      ({curveu(\t)},{curvev(\t)},{sheetz(curveu(\t),curvev(\t))});
    \coordinate (farS) at ({curveu(180)},0,{sheetz(curveu(180),0)});
    \node[below left] at (farS) {$S$};

    % At P the projected unit axes are m, e_A, n, in that order.
    \coordinate (P) at (0,0,0);
    \path (P) +(1,0,0) coordinate (Mtip)
              +(0,1,0) coordinate (Etip)
              +(0,0,1) coordinate (Ntip);
    \path (Ntip) +(1,0,0)  coordinate (Lplus)
                 +(-1,0,0) coordinate (Lminus);

    \draw[null vector] (P) -- (Lminus) node[above left]  {$\ell^-$};
    \draw[null vector] (P) -- (Lplus)  node[above right] {$\ell^+$};
    \draw[vector] (P) -- (Ntip) node[above] {$n$};
    \draw[vector] (P) -- (Mtip) node[right] {$m$};
    \draw[vector] (P) -- (Etip) node[right] {$e_A$};
    \fill (P) circle[radius=1.5pt];
    \node[below left] at (P) {$p$};
  \end{tikzpicture}
  \caption{Future null normals $\ell^\pm=n\pm m$ at
    $p\in S\subset\Sigma\subset\M$, with $m$ pointing to the chosen
    outer side. \\ \emph{\small TikZ code prepared with the assistance of ChatGPT.} }
\end{figure}
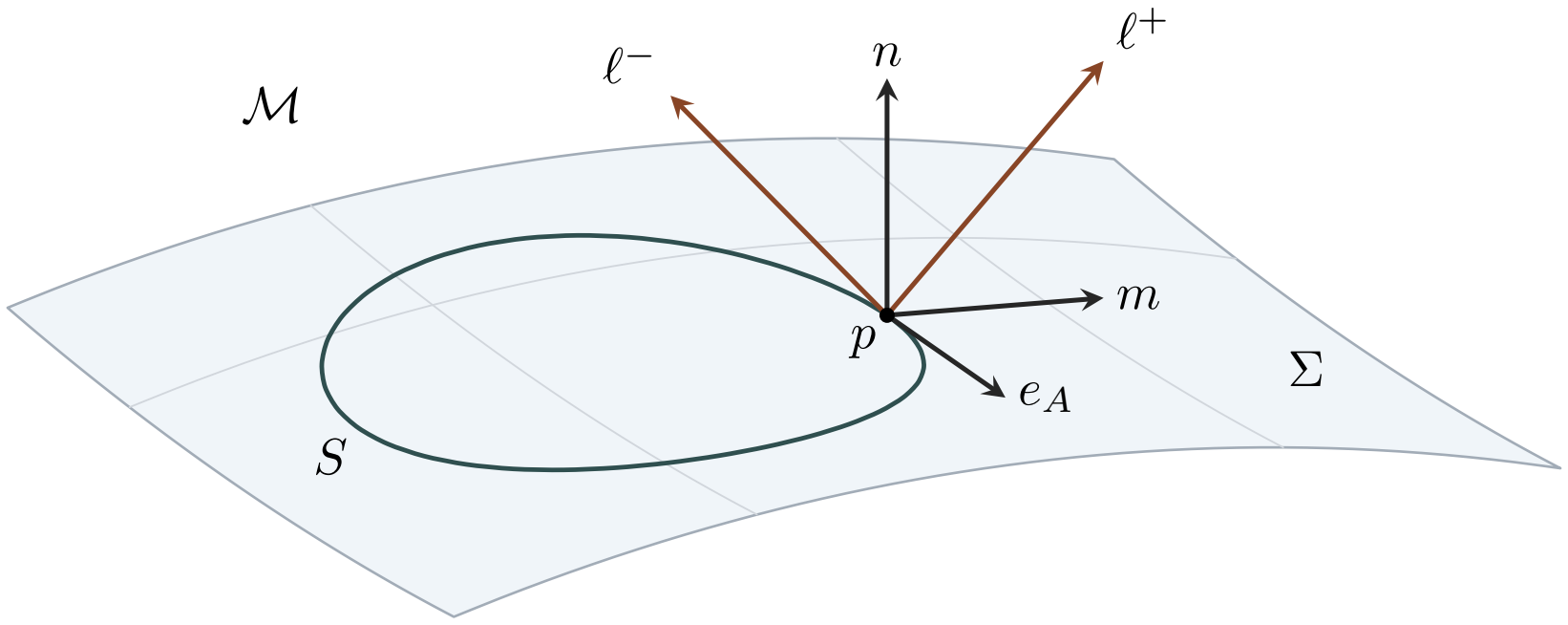

Our sign conventions for extrinsic curvature follow \cite{G:20} and differ by a sign from \cite{ONe:83}. The \emph{second fundamental form} of $\Sigma$ is
\begin{equation}\label{eq:K-def}
K(X,Y):=g(\nabla_Xn,Y)=-g(n,\nabla_XY),\qquad X,Y\in T\Sigma,
\end{equation}
so that the Gauss formula reads $\nabla_XY=\nabla^\Sigma_XY+K(X,Y)\,n$, and the (not normalised) mean curvature of $\Sigma$ is $\tr_\Sigma K$. Analogously, the mean curvature of $S$ in $\Sigma$ with respect to $m$ is
\begin{equation}\label{eq:HS-def}
H_S:=\sum_{A=1}^{n-2}g(\nabla^\Sigma_{e_A}m,e_A),
\end{equation}
where $(e_1,\dots,e_{n-2})$ is a local orthonormal frame of $TS$.
For a normal null vector field $L$ along $S$, its \emph{null expansion} is the tangential trace
\begin{equation}\label{eq:theta-general}
\theta_L:=q^{ab}\nabla_aL_b=\sum_{A=1}^{n-2}g(\nabla_{e_A}L,e_A),
\end{equation}
where $q_{ab}=g_{ab}+n_an_b-m_am_b$ is the orthogonal projector onto $TS$.
For the null normals \eqref{eq:smooth-ell-pm} we have
\begin{equation}\label{eq:theta-trK-HS}
\theta^\pm_S:=\theta_{\ell^\pm}=\tr_SK\pm H_S,
\end{equation}
where $\tr_SK:=\sum_{A=1}^{n-2}K(e_A,e_A)=\tr_\Sigma K-K(m,m)$ is the trace of $K$ over $TS$. Finally, we call $S$ \emph{future trapped} if both $\theta^+_S<0$ and $\theta^-_S<0$.

\subsection{Causality theory}

Following \cite{Sae:16} we will base causality in continuous spacetimes on locally Lipschitz curves $\gamma: I\to {\mathcal M}$ which we call \emph{timelike, null, causal, future} or \emph{past directed} if $\dot\gamma$ has the respective properties almost everywhere. With these we define the usual notions $p\ll q$, $p\leq q$, $I^+(A):=\{q\in {\mathcal M}:\, p\ll q\ , \,p\in A\}$, and $J^+(A):=\{q\in {\mathcal M}:\, p\leq q\ ,\,p\in A\}$.

We will benefit from using Minguzzi's cone structures \cite{Min:19}, which are
multivalued maps ${\mathcal M}\ni p\mapsto C_p$ where $C_p\subset T_p{\mathcal M}\setminus 0$ is a closed sharp convex non-empty cone. Any $g\in C^0$ defines a continuous and proper cone structure via
\begin{equation}
 C_p:=\{v\in T_p{\mathcal M}\,\backslash\,\{0\}:g(v,v)\leq0, v\text{ future directed}\},
\end{equation}
\cite[Ex.\ 2.1, Props.\ 2.3--2.5]{Min:19}. Here \emph{proper} means that the cone structure is \emph{closed} (as a subbundle of the slit tangent bundle) and all $\mathrm{ Int}(C_p)$ are non-empty.

We call $({\mathcal M},g)$ \emph{globally hyperbolic} if it is causal and all causal diamonds $J(p, q)$ are compact, which coincides with the definition in \cite{Sae:16} by \cite[Prop.\ 2.20]{Min:19}, and it implies strong causality \cite[Prop.\ 5.6]{Sae:16}. The associated proper cone structure has the same causal curves and causal relation, so it is globally hyperbolic if and only if
$(\M,g)$ is, see \cite[Prop.~2.20 and Cor.~2.4]{Min:19}.
Global hyperbolicity also implies that
$J:=\{(p,q)\in\M\times\M:p\le q\}$ is closed
\cite[Theorem~2.39]{Min:19}.

A \emph{Cauchy hypersurface} $\Sigma\subset {\mathcal M}$ is met exactly once by every inextendible \emph{causal} curve, and it is always a closed acausal topological hypersurface. $({\mathcal M},g)$ is globally hyperbolic iff it possesses a Cauchy hypersurface $\Sigma$, in which case ${\mathcal M}\cong\R\times\Sigma$ \cite[Sec.\ 5]{Sae:16}. In accordance with \cite{BS:06} we assume all spacelike Cauchy hypersurfaces to be smooth, but to avoid confusion we will always explicitly say so.

A function $T\in C^1(\M)$ is called \emph{temporal} if
$\operatorname{grad}_gT$ is past-directed timelike everywhere.
It is \emph{Cauchy temporal} if its restriction to every
inextendible causal curve has image $\R$, or equivalently if every
level set $T^{-1}(c)$, $c\in\R$, is a Cauchy hypersurface.
Every globally hyperbolic continuous spacetime admits a smooth
Cauchy temporal function \cite[Theorem~2.45]{Min:19};
see also \cite{FS:12,BS:18}.

By the Avez-Seifert theorem \cite[Prop.\ 6.4]{Sae:16} every pair of causally related points in a globally hyperbolic spacetime can be connected by a maximising causal curve, which for $g\in C^{0,1}_\loc$ is a $C^{1,1}$-curve and a geodesic in the sense of Filippov \cite{LLS:21}.

We define the future \emph{time separation} of two points $p,q\in {\mathcal M}$ as
\begin{equation}
    \tau(p,q):=\sup\left(\left\{ L(\gamma):\gamma\;\text{future directed causal from }p\text{ to }q\right\} \cup\{0\}\right),\label{eq:point time sep}
\end{equation}
and the time separation to a subset $S$ as $\tau_{S}(p):=\sup_{q\in S}\tau(q,p)$.

Some causality features (push up principle, openness of $I^+$) fail for continuous metrics \cite{CG:12,GKSS:20}, however they hold for so-called \emph{causally plain} metrics, including all $g\in C^{0,1}$ \cite[Thm.\ 1.20]{CG:12} and all $W^{1,p}_\text{loc}$-metrics with $L^p_\text{loc}$-Riemann tensor for $\max\{4,n\}<p<\infty$ \cite[Section\,4]{KunReiSteVeg_Hawking}.

\subsection{The smooth focal estimate}

In this section, we will introduce two results that are on the smooth analytic core of the Penrose argument. The first one is the null counterpart of the estimate in \cite[Lemma 4.10]{G:20}.

\begin{Lemma}
Let $(M,g)$ be smooth, let $S$ be a smooth spacelike codimension-two submanifold, and let $\gamma:[0,b]\to M$ be an affinely parametrised future null geodesic
which starts orthogonally from $S$ and maximises the distance from $S$
to each of its points.  Put $m=n-2$ and suppose
\begin{equation}\label{eq:hypothesis_lemma}
    \theta_{\dot\gamma(0)}\le-c<0,
        \qquad
        \Ric(\dot\gamma,\dot\gamma)\ge-\delta
        \quad\hbox{on }[0,b].
\end{equation}
Then
\begin{equation}\label{eq:focal-basic-ineq}
        0\le \frac mb+\frac{\delta b}{3}-c.
\end{equation}
Consequently, if $B>0$ satisfies
\begin{equation}
    \frac mB+\frac{\delta B}{3}<c,
\end{equation}
no such maximising segment can have affine length at least $B$.
\end{Lemma}

\begin{proof}
The summed index-form estimate in
\cite[proof of Lemma~5.6]{G:20}, expressed in our
null-expansion convention, gives
\[
0\le \frac{m}{b}
  -\int_0^b\left(1-\frac{s}{b}\right)^2
     \Ric(\dot\gamma,\dot\gamma)\,\dd s
  +\theta_{\dot\gamma(0)}.
\]
Using \eqref{eq:hypothesis_lemma} and
$\int_0^b(1-s/b)^2\,\dd s=b/3$, we obtain
\eqref{eq:focal-basic-ineq}.
\end{proof}

To conclude this section, we state a version of the classical Penrose theorem, cf.\ \cite[Ch.\ 14]{ONe:83}, whose hypotheses and conclusions correspond directly to our main results, Theorems~\ref{thm:main-penrose} and~\ref{thm:main-compact-horismos} below.

\begin{Thm}[Classical Penrose theorem]
\label{thm:smooth-penrose-summary}
Let $(\M,g)$ be a connected smooth globally hyperbolic spacetime of
dimension $n\ge3$ satisfying the null energy condition $\Ric_g(k,k)\ge0$ for every null vector $k$.
Let $S\subset\M$ be a nonempty compact smooth spacelike acausal
embedded submanifold of codimension two without boundary.
Suppose that $S$ is cooriented in a smooth spacelike Cauchy hypersurface $\Sigma$ and is future trapped.

If $(\M,g)$ has a noncompact Cauchy hypersurface, then it is
future null incomplete.

If instead $(\M,g)$ is future null complete, then:
\begin{enumerate}[(i)]
\item The future horismos satisfies
\begin{equation}
 E_g^+(S)=J_g^+(S)\setminus I_g^+(S)
        =\partial I_g^+(S)=\partial J_g^+(S)
\end{equation}
and is a compact achronal topological hypersurface without
boundary, containing $S$.
\item The set $E_g^+(S)$ is homeomorphic to every Cauchy hypersurface
of $(\M,g)$. In particular, every Cauchy hypersurface is compact.
\item Every inextendible timelike curve meets $E_g^+(S)$ exactly once,
and every inextendible causal curve meets it at least once.
\end{enumerate}
\end{Thm}

\begin{Remark}
\label{rem:smooth-penrose-comparison}
Some remarks on our choice of conditions are in order.
\begin{enumerate}[(i)]
    \item For a compact smooth spacelike acausal $S$, the existence of a smooth spacelike Cauchy hypersurface $\Sigma\supset S$ (and a smooth Cauchy temporal function $T$ with $\Sigma=T^{-1}(0)$) follows from \cite[Theorems~1.1 and~1.2]{BS:06}. Thus the Cauchy-slice requirement adds no restriction to acausality.
    \item On the other hand, the condition of coorientation is a real restriction. It is equivalent to the existence of a single defining function for $S$ on a neighbourhood in $\Sigma$. We include it here as well as in our main results, Theorems~\ref{thm:main-penrose}
    and~\ref{thm:main-compact-horismos}, for simplicity and remove it in Appendix \ref{app:coorientation}, see Theorem~\ref{thm:app-penrose}.
    \item Finally, the assumption of acausality is also a real restriction, which we retain throughout. It comes about since we require $S$ to lie in a Cauchy hypersurface and follow the convention common in the low-regularity literature to define Cauchy surfaces via unique intersections with inextendible \emph{causal} curves.

    This deviates from some classical sources, most notably \cite{ONe:83}, where unique intersections with merely inextendible \emph{timelike} curves are used. Consequently, while our Cauchy surfaces are acausal, O'Neill works with the larger class of merely achronal Cauchy surfaces. Thus conclusion (iii) makes $E_g^+(S)$ a Cauchy hypersurface in his sense; see also Remark~\ref{rem:main-Cauchy-convention} for the low-regularity situation.

Now observe that the acausality imposed here is stronger than the achronality assumed in O'Neill's formulation \cite[Chapter~14, Theorem~61]{ONe:83}. However, neither condition on the trapped surface is imposed in Penrose's original formulation \cite{Pen:65}, see also e.g.\ \cite[Theorem~7.2]{CGP:10}.
    \end{enumerate}
\end{Remark}

\subsection{Distributions and regularisations}

To transparently do estimates on tensor fields we use the norms $|\ |_h$ induced by a fixed complete background Riemannian metric $h$ on $\M$ with covariant derivative $\nabla_h$ and induced distance $d^h$. Estimates for norms on compact sets, denoted by $K\Subset\M$, which will be written as $\|T\|_{\infty,K}:=\sup_{x\in K}|T(x)|_h$ for a tensor field $T$ then do not depend on that choice.

We write $\mathscr{D}(\M)=C^\infty_c(\M)$ for the space of test functions, $\mathscr{D}'(\M)$ for the space of scalar distributions, and $\mathscr{D}'\mathcal{T}^r_s(\M)$ for spaces of distributional tensor fields.
We will regularise such tensor distributions $T$ following \cite{GKOS:01,KSSV:14,G:20} using the following ingredients: (a) a countable, locally finite cover $(U_\alpha,\psi_\alpha)_{\alpha\in A}$ by relatively compact chart neighbourhoods; (b) a subordinate smooth partition of unity $(\xi_\alpha)_{\alpha\in A}$ with $\mathrm{supp}(\xi_\alpha)\subset U_\alpha$; (c)
cut-off functions $0\leq\chi_\alpha\leq1$ in $\mathscr{D}(U_\alpha)$, equal to one near $\mathrm{supp}(\xi_\alpha)$; (d) a nonnegative, spherically symmetric $\rho\in\mathscr{D}(B_1(0))$ with unit integral.
We then set $\rho_\eps(x):=\eps^{-n}\rho(x/\eps)$, $\varepsilon\in(0,1]$, and
define
\begin{equation}\label{eq:M-convolution}
T\star_\mathcal{M} \rho_\eps(p):= \sum\limits_{\alpha\in A}\chi_\alpha(p)\,(\psi_\alpha)^*\Big[\big((\psi_{\alpha})_* (\xi_\alpha\cdot T)\big)*\rho_\eps\Big](p),
\end{equation}
where ${}_*$ and ${}^*$ denote push-forward and pull-back under the chart diffeomorphisms. In each chart the distribution $(\psi_\alpha)_*(\xi_\alpha T)$ is extended by zero to $\R^n$, and $*$ means componentwise convolution.
The construction ensure smooth dependence of $T\star_\mathcal{M} \rho_\eps$ on both variables  $(\eps,p)\in(0,1]\times\M$, and also preserves positivity of scalar distributions, i.e., $u\star_\M\rho_\eps\geq0$ for every nonnegative scalar distribution $u$.

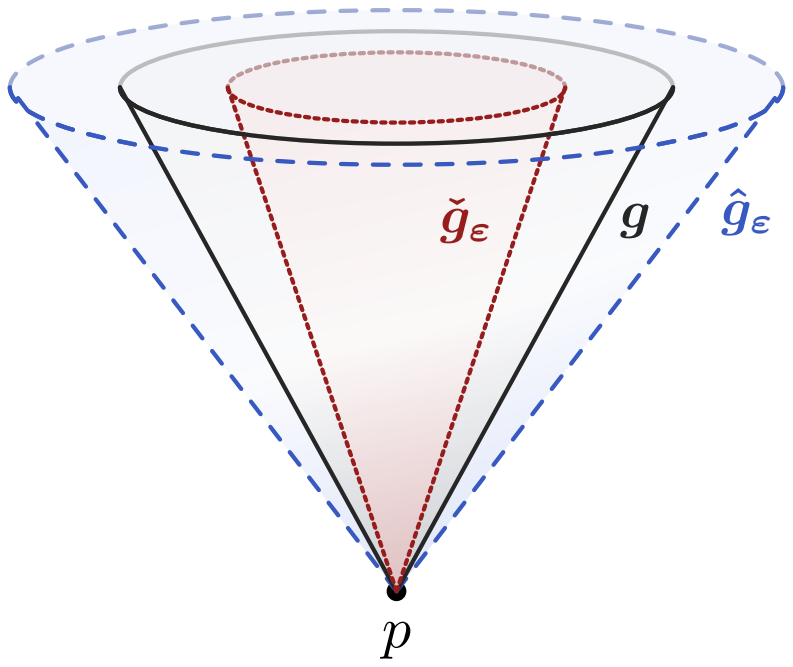
\begin{figure}[htbp]
    \centering
    \begin{tikzpicture}[scale=1.55,line cap=round,line join=round]
        \coordinate (O) at (0,0);
        \fill[black] (O) circle (1.2pt);
        \node[below=2pt] at (O) {$p$};

        % Outer cone \hat{g}_\varepsilon
        \path[fill=RoyalBlue!12, draw=none, opacity=.35]
            (O) -- (-1.65,2.15)
            arc[start angle=180,end angle=0,x radius=1.65,y radius=0.33]
            -- cycle;
        \path[shade, left color=RoyalBlue!8, right color=RoyalBlue!35,
              middle color=white, shading angle=18, draw=none, opacity=.45]
            (O) -- (-1.65,2.15)
            arc[start angle=180,end angle=360,x radius=1.65,y radius=0.33]
            -- cycle;
        \draw[thick, dashed, RoyalBlue!70!black, opacity=.45]
            (1.65,2.15)
            arc[start angle=0,end angle=180,x radius=1.65,y radius=0.33];
        \draw[thick, dashed, RoyalBlue!85!black] (O) -- (-1.65,2.15);
        \draw[thick, dashed, RoyalBlue!85!black] (O) -- ( 1.65,2.15);
        \draw[thick, dashed, RoyalBlue!85!black]
            (-1.65,2.15)
            arc[start angle=180,end angle=360,x radius=1.65,y radius=0.33];
        \node[RoyalBlue!85!black,font=\small\boldmath] at (1.50,1.62) {$\hat{g}_\varepsilon$};

        % Middle cone g
        \path[fill=black!5, draw=none, opacity=.45]
            (O) -- (-1.18,2.15)
            arc[start angle=180,end angle=0,x radius=1.18,y radius=0.24]
            -- cycle;
        \path[shade, left color=black!4, right color=black!28,
              middle color=white, shading angle=15, draw=none, opacity=.55]
            (O) -- (-1.18,2.15)
            arc[start angle=180,end angle=360,x radius=1.18,y radius=0.24]
            -- cycle;
        \draw[thick, black!60, opacity=.4]
            (1.18,2.15)
            arc[start angle=0,end angle=180,x radius=1.18,y radius=0.24];
        \draw[thick, black!85] (O) -- (-1.18,2.15);
        \draw[thick, black!85] (O) -- ( 1.18,2.15);
        \draw[thick, black!85]
            (-1.18,2.15)
            arc[start angle=180,end angle=360,x radius=1.18,y radius=0.24];
        \node[black!85,font=\small\boldmath] at (1.02,1.58) {$g$};

        % Inner cone \check{g}_\varepsilon
        \path[fill=FireBrick!12, draw=none, opacity=.40]
            (O) -- (-0.72,2.15)
            arc[start angle=180,end angle=0,x radius=0.72,y radius=0.15]
            -- cycle;
        \path[shade, left color=FireBrick!8, right color=FireBrick!35,
              middle color=white, shading angle=12, draw=none, opacity=.55]
            (O) -- (-0.72,2.15)
            arc[start angle=180,end angle=360,x radius=0.72,y radius=0.15]
            -- cycle;
        \draw[thick, densely dotted, FireBrick!65!black, opacity=.4]
            (0.72,2.15)
            arc[start angle=0,end angle=180,x radius=0.72,y radius=0.15];
        \draw[thick, densely dotted, FireBrick!85!black] (O) -- (-0.72,2.15);
        \draw[thick, densely dotted, FireBrick!85!black] (O) -- ( 0.72,2.15);
        \draw[thick, densely dotted, FireBrick!85!black]
            (-0.72,2.15)
            arc[start angle=180,end angle=360,x radius=0.72,y radius=0.15];
        \node[FireBrick!85!black,font=\small\boldmath] at (0.30,1.58) {$\check{g}_\varepsilon$};

        % Redraw the front rims so they stay visible above the fills
        \draw[thick, dashed, RoyalBlue!85!black]
            (-1.65,2.15)
            arc[start angle=180,end angle=360,x radius=1.65,y radius=0.33];
        \draw[thick, black!85]
            (-1.18,2.15)
            arc[start angle=180,end angle=360,x radius=1.18,y radius=0.24];
    \end{tikzpicture}
    \caption{Nested future light cones corresponding to the approximations $\check{g}_\varepsilon \prec g \prec \hat{g}_\varepsilon$.\\ \emph{\small TikZ code prepared with the assistance of ChatGPT.} }
    \label{fig:nested_lightcones}
\end{figure}

When regularising Lorentzian metrics we will also need to control the light cones.
We write $g_1\prec g_2$ and say that $g_1$ has \emph{strictly narrower light cones} than $g_2$ if, for every nonzero vector $X$,
\begin{align}\label{Eq:prec}
g_1(X,X)\leq0\quad \text{implies}\quad g_2(X,X)<0.
\end{align}
Any continuous Lorentzian metric $g$ admits families of smooth approximations $\check g_\eps\prec g\prec\hat g_\eps$ \cite{CG:12,KSSV:14,G:20}; see Figure~\ref{fig:nested_lightcones}.
We use the following facts on the regularisations.

\begin{Lemma}[Convergence of approximating metrics]\label{Le:approximating metrics}
Let $g\in C^0(\M)$ be a Lorentzian metric and set
$g_\eps=g\star_\M\rho_\eps$. There are smooth Lorentzian metrics
$\check g_\eps\prec g\prec\hat g_\eps$ on $\M$ with the following properties,
where $\tilde g_\eps$ denotes either approximation:
\begin{enumerate}[(i)]
\item $\tilde g_\eps\to g$ and $\tilde g_\eps^{-1}\to g^{-1}$ locally uniformly.
\item If $g\in W^{s,p}_{\loc}(\M)$, $s\in\mathbb N_0$, $1\le p<\infty$
(resp.\ $C^1(\M)$), the convergences in (i) also hold in
$W^{s,p}_{\loc}(\M)$ (resp.\ $C^1_{\loc}(\M)$).
\item $\tilde g_\eps-g_\eps\to0$ in $C^\infty_{\loc}(\M)$.
\item If $g\in C^1(\M)$, then for every $K\Subset\M$ and all sufficiently small $\eps$,
\begin{align}
 \|\nabla_h^k(\tilde g_\eps-g_\eps)\|_{\infty,K}
 &\le C\eps \quad(k\ge0),\label{eq:metric_diff}\\
 \|\nabla_h^k(\tilde g_\eps^{-1}-g_\eps^{-1})\|_{\infty,K}
 &\le C\eps \quad(k=0,1),\label{eq:inv_diff_01}
\end{align}
\item If $g\in C^1(\M)$, then
$\Ric[\tilde g_\eps]-\Ric[g]\star_\M\rho_\eps\to0$
in $C^0_{\loc}(\M)$.
\item For every $K\Subset\M$, there is a sequence $\eps_j\searrow0$ such that
$\check g_{\eps_j}\prec\check g_{\eps_{j+1}}$ and
$\hat g_{\eps_{j+1}}\prec\hat g_{\eps_j}$ on $K$ for all $j\in\mathbb N$.
\end{enumerate}
\end{Lemma}

\begin{proof}
Items (i)--(iii), (vi) appear in
\cite[Lemma~2.2]{KunReiSteVeg_Hawking}, except for the $C^1$ assertion
in (ii), which follows from \cite[Lemma~4.2(iii)]{G:20} and continuity
of matrix inversion in $C^1$.
The estimates (iv) are \cite[Lemma~2.3, equations~(2.10)--(2.11)]{KunReiSteVeg_Hawking}.
Finally, (v) combines \cite[Lemma~4.5 and the comparison in the proof of Lemma~4.6]{G:20};
see also \cite[proof of Proposition~7.3]{KunReiSteVeg_Hawking}.
\end{proof}

The estimates in Lemma~\ref{Le:approximating metrics}~(iv) will be key in the proof of the main approximation result Theorem~\ref{Prop:Mean-curvature-convergence}. The regularity $g\in C^1$ required in Lemma~\ref{Le:approximating metrics}~(iv) is a main technical reasons why RT-regularization cannot be replaced by mollification in this paper, cf. the discussion in the Introduction.  They extend \cite[Lem.\ 4.2 and Cor.\ 4.3]{G:20}.

\section{RT-regularization} \label{Sec_RT}

In this section we apply regularizations by the RT-equations, as developed by Reintjes and Temple in \cite{ReintjesTemple_ell1, ReintjesTemple_ell2, ReintjesTemple_ell3, ReintjesTemple_ell4, ReintjesTemple_ell6, ReintjesTemple_essreg}, and referred to here as RT-regularizations, to raise the regularity of the metric by one order from $W^{1,p}_\text{loc}$ to $W^{2,p}_\text{loc}$ in an $W^{2,p}_\text{loc}$-related atlas. More details can be found in our prior paper \cite{KunReiSteVeg_Hawking}, which contains in its appendix a brief summary of the theory of the RT-equations (which apply more generally to affine connections and connections on vector bundles). We begin by stating the theorem on RT-regularisations, (cf. Theorem 2.3 in \cite{ReintjesTemple_essreg}), which is the starting point of the methods in this paper.

\begin{Thm}[RT-regularisation] \label{Thm_smoothing_preliminaries}
On a smooth manifold $(\M,\A)$ assume we are given a Lorentzian metric $g \in W^{1,p}_{\A,\text{loc}}$, where $p>{\rm max}\{4,n\}$, $p<\infty$.  Then there exists a smooth atlas $\A'$, which is $W^{2,p}_\text{loc}$-compatible with $\A$, (i.e., $\A'$ is a subatlas of the maximal $W^{2,p}_\text{loc}$-extension of $\A$), such that $g \in W^{2,p}_{\A',\text{loc}}$, if and only if $\Riem[g]\in L^p_{\mathcal{A},\text{loc}}$.
\end{Thm}

By Morrey's inequality, the regularized metrics $g \in W^{2,p}_{\A',\text{loc}}$ are also in $C^{1,\alpha}_{\A'}$, for $\alpha = 1- \frac{n}{p}$, the space of metrics with H\"older continuous derivatives. This metric regularity is crucial for the methods in this paper to succeed.

The regularisation of Theorem \ref{Thm_smoothing_preliminaries}, which is our main tool, can be viewed as inducing a diffeomorphism (and automatically an isometry)
\begin{equation}\label{eq:phi3.1}
 \phi=\mathrm{id}:\, (\M,\A,g) \longrightarrow (\M,\A',g)
\end{equation}
of regularity $W^{2,p}_\text{loc}\bigl((\M,\A),(\M,\A')\bigr)$ between the $W^{1,p}_\text{loc}$-spacetime $(\M,\A,g)$ and the $W^{2,p}_\text{loc}$-spacetime $(\M,\A',g)$. We will often refer to $\phi$ as the \emph{RT-regularisation}
of the $W^{1,p}_\text{loc}$-spacetime $(\M,\A,g)$. Observe that again by Morrey's inequality $\phi$ is a $C^{1,\alpha}_\text{loc}$-diffeomorphism. Hence locally Lipschitz causal and timelike curves are preserved in both directions, as is their inextendibility. Thus causal relations, global hyperbolicity, and the Cauchy surface property are unchanged.

At the low regularity of $W^{1,p}_\text{loc}$-metrics it is not clear how to define geodesic curves, neither in a standard sense, nor in the weak sense introduced by Filippov for Lipschitz metrics \cite{PSSS:14, PSSS:16, LLS:21, CGHKS:25}. The RT-regularisation allows one to introduce the following weak notion of geodesic curves, first introduced and analyzed in \cite{ReintjesTemple_geod}, and referred to as {\it RT-geodesics} in \cite{KunReiSteVeg_Hawking}.

\begin{Def}[RT-geodesics] \label{Def_weak_geod}
Let $(\M,\A,g)$ be a $W^{1,p}_{\A,\text{loc}}$-spacetime, where $p>{\rm max}\{4,n\}$, $p<\infty$. We call a curve $\gamma \in C^0_\A(I,\M)$ an \emph{RT-geodesic} in $(\M,\A,g)$, if there exists a smooth atlas $\A'$ which is $W^{2,p}_\text{loc}$-compatible to $\A$ and with $g \in W^{2,p}_{\A',\text{loc}}$, such that $\gamma$ is a classical solution of the geodesic equation in $(\M,\A',g)$. We call an RT-geodesic \emph{complete} if its affine parameter defined in $(\M,\A',g)$ can be extended to $(-\infty,\infty)$, and we call it \emph{incomplete} otherwise.
\end{Def}

At the level of regularity we address here, RT-geodesics are in general non-unique. The following lemma, taken from \cite{KunReiSteVeg_Hawking}, establishes regularity of RT-geodesics and shows independence of the regularising atlas $\A'$.

\begin{Lemma}[Regularity for RT-geodesics]\label{Lem:reg-RT-geos}
Let $(\M,\A,g)$ be a $W^{1,p}_{\A,\text{loc}}$-spacetime with $\Riem[g]\in L^p_{\mathcal{A},\text{loc}}$, $p>{\rm max}\{4,n\}$, $p<\infty$, and let $\gamma$ be an RT-geodesic in $(\M,\A,g)$. Then the following holds:
\begin{itemize}
    \item[(i)] The RT-geodesic $\gamma$ has regularity $C^{2,\alpha}_{\A'}(I,\M)$ for $\alpha = 1 -n/p$, and regularity $C^{1,\alpha}_{\A}(I,\M)$ with respect to the original atlas $\A$.
    \item[(ii)] If $\A''$ is another $C^\infty$-atlas (or $W^{3,p}$-atlas), which is $W^{2,p}$-compatible to $\A$, such that  $g \in W^{2,p}_{\A''}$, then $\gamma$ is a classical solution of the geodesic equation in $(\M,\A'',g)$. Moreover, $\gamma$ is complete in $(\M,\A'',g)$ if and only if $\gamma$ is complete in $(\M,\A',g)$.
\end{itemize}
\end{Lemma}

By (ii), it follows directly that RT-geodesics in a smooth spacetime, (endowed with a Lipschitz continuous connections), are automatically geodesics in the classical sense.  We finally recall the notion of RT-completeness, as introduced in \cite{KunReiSteVeg_Hawking}, a notion independent of the chosen RT-regularisation as a consequence of Lemma \ref{Lem:reg-RT-geos}.

\begin{Def}[RT-completeness]\label{def:RT-completeness} Let $(\M,\A,g)$ be a $W^{1,p}_{\A,\text{loc}}$-spacetime and assume $\Riem[g]\in L^p_{\mathcal{A},\text{loc}}$, $p>{\rm max}\{4,n\}$, $p<\infty$. We call $(\M,\A,g)$ (timelike/causally/null) \emph{RT-complete} if every (timelike/causal/null) RT-geodesic $\gamma$ in $M$ is complete. Otherwise $(\M,\A,g)$ is called
(timelike/causally/null) \emph{RT-incomplete}.
\end{Def}

If $g$ is at least $C^2$, then RT-(in-)completeness coincides with the classical notion of (in-)completeness. Our notions of the null energy condition and of closed trapped surfaces are invariant under RT-regularization, as shown below.

\section{Closed trapped surfaces and Null Energy condition in rough geometries}\label{sec:rough}

In this section we formulate the trapped-surface and null energy conditions in the low-regularity setting.
We first smear-out the classical null expansions by extending them to a spacetime neighbourhood of the surface foliated by spacelike submanifolds of codimension two.
This construction then yields weak null expansions and a notion of closed future trapped surface for rough metrics, which agrees with classical strict trappedness for smooth data and is preserved under RT-regularisation. Finally, we formulate the null energy condition as almost-everywhere
nonnegativity of Ricci curvature on null directions and establish its
compatibility with RT-regularisation as well as its equivalence to the
classical condition for $C^2$-metrics.

\subsection{The smooth smeared-out null expansion}
\label{sec:smeared-smooth}

We first describe the geometric setup in the smooth case. Let $(\M,g)$ be a smooth spacetime and $T\in C^\infty(\M)$ a Cauchy temporal function. We consider the smooth spacelike Cauchy hypersurface
\begin{equation}\label{eq:Sigma-level}
\Sigma=T^{-1}(0),
\end{equation}
and a smooth spacelike submanifold $S\subset\Sigma$ of dimension $n-2$.
In the main text we assume that $S$ is cooriented in $\Sigma$.
As recalled in Remark~\ref{rem:smooth-penrose-comparison}(ii), this allows us
to choose a smooth defining function $f\in C^\infty(V)$ on a neighbourhood
$V\subset\Sigma$ of the whole surface $S$, with
\begin{equation}\label{eq:S-level}
S=f^{-1}(0),
\end{equation}
and $df\ne0$ on $V$. The coorientation assumption will be removed in
Appendix~\ref{app:coorientation}.

We now rewrite the extrinsic curvature $K$ of $\Sigma$ and the mean curvature $H_S$ of $S$ in $\Sigma$ and so the null expansions $\theta^\pm_S$ (for our conventions consult \Cref{sec:lor}) in terms of the Hessians of the defining functions.
To begin with we write for the future pointing unit normal to $\Sigma$
\begin{equation}\label{eq:nm-gradient-def}
n=-N^{-1}{\rm grad}^M T,
\qquad
N:={\textstyle\sqrt{-g({\rm grad}^M T,{\rm grad}^M T)}},
\end{equation}
and we fix the unit normal to $S$ in $\Sigma$
\begin{equation}\label{eq:N-mu-def}
m=\mu^{-1}{\rm grad}^\Sigma f,
\qquad
\mu:=\sqrt{g({\rm grad}^\Sigma f,{\rm grad}^\Sigma f)},
\end{equation}
to be the `outer' one.
Also choose a smooth extension $\widetilde f\in C^\infty(U)$ on a spacetime
neighbourhood $U$ of $S$, with $U\cap\Sigma\subset V$, such that
\begin{equation}\label{eq:extension-condition}
\widetilde f\vert_{U\cap\Sigma}=f\vert_{U\cap\Sigma},
\qquad
n(\widetilde f)\vert_{U\cap\Sigma}=0.
\end{equation}

\begin{Lemma}\label{prop:hessian-formulae}
With the above notations we have
\begin{align}
K(X,Y)&=-N^{-1}\Hess^M T(X,Y)
&& X,Y\in T\Sigma,
\label{eq:K-HessT}\\
H_S&=\mu^{-1}\tr_S(\Hess^\Sigma f),
\label{eq:HS-HessSigma}\\
\Hess^\Sigma f&=\Hess^M\widetilde f
&& \text{on }TS\times TS.
\label{eq:Hess-lift-restricted}
\end{align}
Consequently, by \eqref{eq:theta-trK-HS},
\begin{equation}\label{eq:theta-hessian-final}
\theta^\pm_S=-N^{-1}\tr_S(\Hess^M T)
\pm\mu^{-1}\tr_S(\Hess^M\widetilde f).
\end{equation}
\end{Lemma}

We now combine $T$ and the extension $\widetilde f$ (where, for the time being, we need not impose the normalisation in \eqref{eq:extension-condition}) to a single function
\begin{equation}
    F:=(T|_U,\widetilde f):U\longrightarrow\R^2.
\end{equation}
$F$ is a submersion on a spacetime neighbourhood $\Omega$ of $S$ with its fibres
\begin{equation}
    S_{t,s}:=\Omega\cap T^{-1}(t)\cap\widetilde f^{-1}(s)
\end{equation}
forming a foliation by spacelike codimension-two submanifolds, with $S_{0,0}=S$.
On $\Omega$, we denote the extensions of $n,N$ defined in \eqref{eq:nm-gradient-def} by $\nu,\sigma$, respectively. Thus $\nu$ is the future unit normal to the levels $\Sigma_t:=T^{-1}(t)$.
The tangential gradient
$\widehat m:={\rm grad}^M\widetilde f+g({\rm grad}^M\widetilde f,\nu)\nu$
is nonzero since $F$ is a submersion. Set
\begin{equation}\label{eq:r-m-smooth}
    \mathfrak m:=r^{-1}\widehat m,
    \qquad r:=\sqrt{g(\widehat m,\widehat m)}.
\end{equation}
Then $\mathfrak m$ is the unit normal to $S_{t,s}$ within $\Sigma_t$, and
\begin{equation}\label{eq:smooth-L-pm-leaves}
    L^\pm:=\nu\pm\mathfrak m
\end{equation}
are its future null normals and we have $L^\pm|_S=\ell^\pm$.
The geometric distribution
\begin{equation}
    \mathcal D:=\ker\dd F=\ker\dd T\cap\ker\dd\widetilde f
\end{equation}
is tangent to the leaves $S_{t,s}$. We choose a smooth local frame
$E_1,\ldots,E_{n-2}$ of $\mathcal D$ and write
\begin{equation}
    G_{AB}:=g(E_A,E_B),\qquad (G^{AB}):=(G_{AB})^{-1}.
\end{equation}

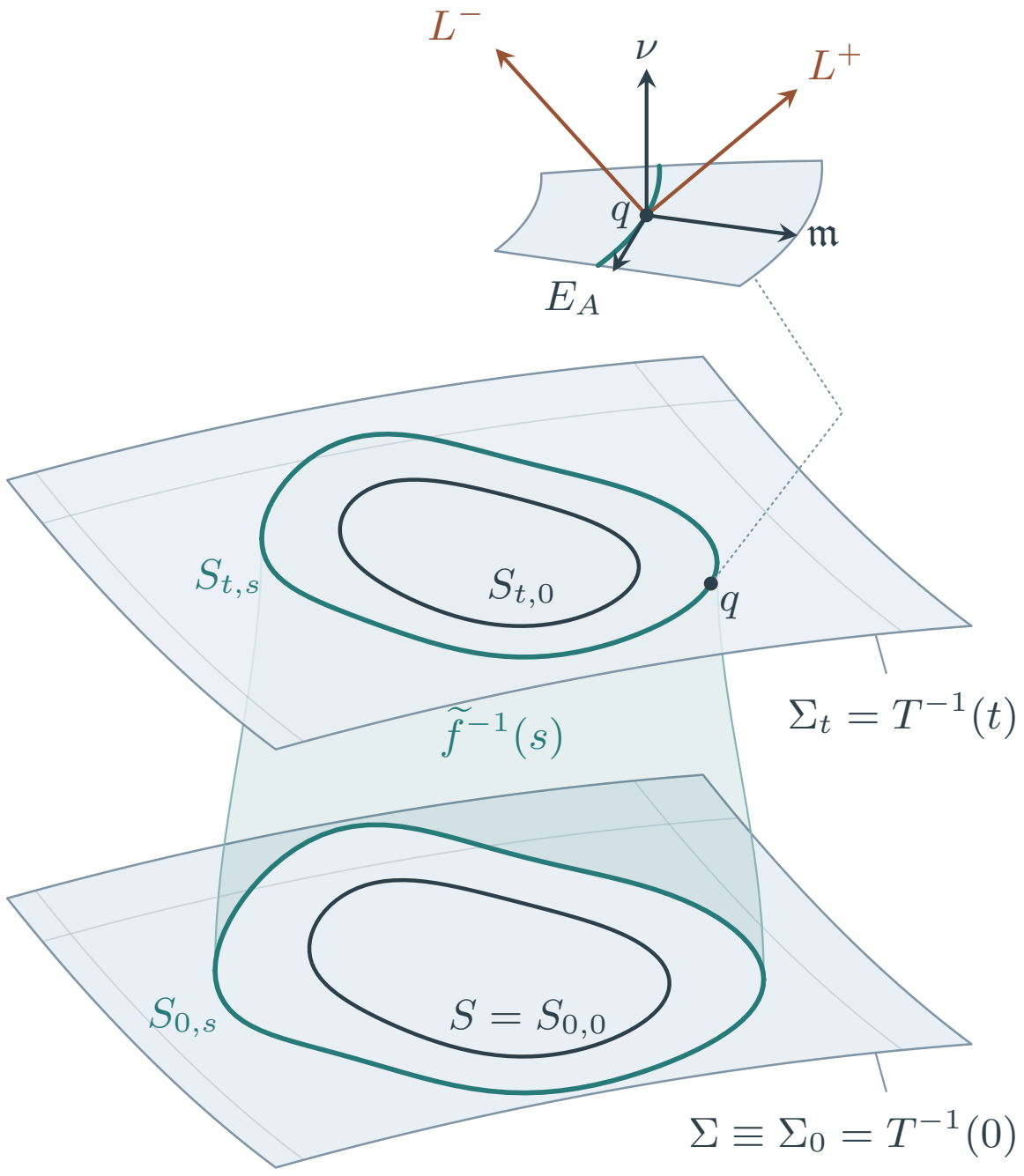
\begin{figure}[htbp]
\centering

\definecolor{snSheet}{HTML}{E8EFF5}
\definecolor{snEdge}{HTML}{8195A4}
\definecolor{snInk}{HTML}{2D404A}
\definecolor{snTeal}{HTML}{287A79}
\definecolor{snNull}{HTML}{975333}

\begin{tikzpicture}[
  x=1cm, y=1cm,
  line cap=round, line join=round,
  font=\fontsize{9}{11}\selectfont,
  text=snInk,
  every node/.style={inner sep=1.6pt},
  slice edge/.style={draw=snEdge, line width=.48pt},
  surface guide/.style={draw=snEdge, draw opacity=.30, line width=.32pt},
  zero leaf/.style={draw=snInk, line width=.84pt},
  outer leaf/.style={draw=snTeal, line width=1.05pt},
  pointer/.style={draw=snEdge, line width=.42pt},
  vector/.style={->, >=stealth, line width=.8pt},
  variable=\a, samples=49,
  declare function={
    sx(\u,\v)=3.67+.96*\u+.44*\v;
    sy(\u,\v,\h)=\h+.10*\u-.42*\v
                  +.025*(\v-.43)^2-.018*(\u-1.955)^2;
    absc(\r,\a)=\r*(.96*cos(\a)+.44*sin(\a));
    bend(\x)=.23*sin(95*\x+12)+.065*cos(140*\x+10);
    leafu(\r,\a)=\r*cos(\a)-.44*bend(absc(\r,\a));
    leafv(\r,\a)=\r*sin(\a)+.96*bend(absc(\r,\a));
    lx(\r,\a)=3.67+absc(\r,\a);
    ly(\r,\a,\h)=sy(leafu(\r,\a),leafv(\r,\a),\h);
  }
]

% Slice heights and leaf sizes.
\def\baseHeight{.89}
\def\upperHeight{4.03}
\def\baseOuterRadius{1.95}
\def\baseInnerRadius{1.28}
\def\upperScale{.83}
\pgfmathsetmacro{\upperOuterRadius}{\upperScale*\baseOuterRadius}
\pgfmathsetmacro{\upperInnerRadius}{\upperScale*\baseInnerRadius}
\def\qa{38} % Angular position of q on the upper teal leaf.

% Back and front arcs of a leaf at height #1 and radius #2.
\def\backarc#1#2{plot[domain=204.62:384.62]
  ({lx(#2,\a)},{ly(#2,\a,#1)})}
\def\frontarc#1#2{plot[domain=24.62:204.62]
  ({lx(#2,\a)},{ly(#2,\a,#1)})}

% Smooth taper of the ambient level surface between the slices.
\def\stripRadius{\baseOuterRadius*(1-(1-\upperScale)*(1-cos(180*\a))/2)}
\def\stripHeight{\baseHeight+(\upperHeight-\baseHeight)*\a}
\def\stripX#1{lx(\stripRadius,#1)}
\def\stripY#1{ly(\stripRadius,#1,\stripHeight)}

% A spacelike sheet and its three faint surface guides.
\def\sheet#1#2{%
  \path[slice edge,fill=snSheet,fill opacity=#2]
    plot[domain=-2.72:2.72] ({sx(\a,-2.29)},{sy(\a,-2.29,#1)})
    -- plot[domain=-2.29:2.29] ({sx(2.72,\a)},{sy(2.72,\a,#1)})
    -- plot[domain=2.72:-2.72] ({sx(\a,2.29)},{sy(\a,2.29,#1)})
    -- plot[domain=2.29:-2.29] ({sx(-2.72,\a)},{sy(-2.72,\a,#1)})
    -- cycle;
  \foreach \u in {-2.50,2.18}
    \draw[surface guide] plot[domain=-2.29:2.29]
      ({sx(\u,\a)},{sy(\u,\a,#1)});
  \draw[surface guide] plot[domain=-2.72:2.72]
    ({sx(\a,-1.69)},{sy(\a,-1.69,#1)});
}

% The two leaves on a sheet, with labels next to their curves.
\def\leaves#1#2#3#4#5{%
  \draw[zero leaf] plot[domain=0:360,samples=97]
    ({lx(#2,\a)},{ly(#2,\a,#1)}) -- cycle;
  \draw[outer leaf] \backarc{#1}{#3};
  \draw[outer leaf] \frontarc{#1}{#3};
  \node[above=2pt] at ({lx(#2,102)},{ly(#2,102,#1)}) {$#4$};
  \node[left=2pt,text=snTeal]
    at ({lx(#3,181)},{ly(#3,181,#1)}) {$#5$};
}

% Lower sheet and the translucent back half of the level surface.
\sheet{\baseHeight}{1}

\path[fill=snTeal,fill opacity=.12]
  \backarc{\baseHeight}{\baseOuterRadius}
  -- plot[domain=0:1] ({\stripX{384.62}},{\stripY{384.62}})
  -- plot[domain=384.62:204.62]
     ({lx(\upperOuterRadius,\a)},{ly(\upperOuterRadius,\a,\upperHeight)})
  -- plot[domain=1:0] ({\stripX{204.62}},{\stripY{204.62}})
  -- cycle;

\foreach \angle in {204.62,384.62}
  \draw[snTeal!55,line width=.42pt] plot[domain=0:1]
    ({\stripX{\angle}},{\stripY{\angle}});

\leaves{\baseHeight}{\baseInnerRadius}{\baseOuterRadius}
       {S=S_{0,0}}{S_{0,s}}

% Upper sheet and its smaller leaves.
\sheet{\upperHeight}{.83}
\leaves{\upperHeight}{\upperInnerRadius}{\upperOuterRadius}
       {S_{t,0}}{S_{t,s}}

% Labels for the two sheets and the ambient level surface.
\foreach \height in {\baseHeight,\upperHeight}{
  \draw[pointer]
    ({sx(1.97,2.29)},{sy(1.97,2.29,\height)}) -- ++(.08,-.29);
}
\node[anchor=north east] at (7.71,-.16)
  {$\Sigma\equiv\Sigma_0=T^{-1}(0)$};
\node[anchor=north east] at (7.71,2.98)
  {$\Sigma_t=T^{-1}(t)$};
\node[text=snTeal] at (3.77,2.61)
  {$\widetilde f^{-1}(s)$};

% Enlarged detail of the upper leaf at q.
\coordinate (Q) at
  ({lx(\upperOuterRadius,\qa)},{ly(\upperOuterRadius,\qa,\upperHeight)});

\def\ix{4.85}
\def\iy{6.50}
\def\zoom{2.1}
\def\dx#1#2{\ix+\zoom*(lx(#1,#2)-lx(\upperOuterRadius,\qa))}
\def\dy#1#2{\iy+\zoom*(ly(#1,#2,\upperHeight)
                       -ly(\upperOuterRadius,\qa,\upperHeight))}

\draw[pointer,densely dotted] (Q) -- (6.32,5.02) -- (5.66,6.03);

\pgfmathsetmacro{\patchInner}{\upperOuterRadius-.40}
\pgfmathsetmacro{\patchOuter}{\upperOuterRadius+.55}

\path[slice edge,fill=snSheet]
  plot[domain=23:54] ({\dx{\patchInner}{\a}},{\dy{\patchInner}{\a}})
  -- plot[domain=\patchInner:\patchOuter] ({\dx{\a}{54}},{\dy{\a}{54}})
  -- plot[domain=54:23] ({\dx{\patchOuter}{\a}},{\dy{\patchOuter}{\a}})
  -- plot[domain=\patchOuter:\patchInner] ({\dx{\a}{23}},{\dy{\a}{23}})
  -- cycle;

\draw[outer leaf] plot[domain=23:54]
  ({\dx{\upperOuterRadius}{\a}},{\dy{\upperOuterRadius}{\a}});

% Tangent and outward unit normal to the leaf in sheet coordinates.
\pgfmathsetmacro{\qu}{leafu(\upperOuterRadius,\qa)}
\pgfmathsetmacro{\qv}{leafv(\upperOuterRadius,\qa)}
\pgfmathsetmacro{\qx}{absc(\upperOuterRadius,\qa)}
\pgfmathsetmacro{\slope}{
  pi/180*(.23*95*cos(95*\qx+12)-.065*140*sin(140*\qx+10))}
\pgfmathsetmacro{\shear}{\slope*(-.96*sin(\qa)+.44*cos(\qa))}
\pgfmathsetmacro{\tu}{-sin(\qa)-.44*\shear}
\pgfmathsetmacro{\tv}{ cos(\qa)+.96*\shear}
\pgfmathsetmacro{\normt}{sqrt((\tu)^2+(\tv)^2)}

% Project the frame using the same view as the main diagram.
\pgfmathsetmacro{\zu}{.10-.036*(\qu-1.955)}
\pgfmathsetmacro{\zv}{-.42+.050*(\qv-.43)}
\def\vlength{1.10}
\pgfmathsetmacro{\mx}{\vlength*(.96*\tv-.44*\tu)/\normt}
\pgfmathsetmacro{\my}{\vlength*(\zu*\tv-\zv*\tu)/\normt}
\pgfmathsetmacro{\ex}{\vlength*(.96*\tu+.44*\tv)/\normt}
\pgfmathsetmacro{\ey}{\vlength*(\zu*\tu+\zv*\tv)/\normt}

\coordinate (O) at (\ix,\iy);
\coordinate (N) at (\ix,{\iy+\vlength});

% Both null arrows start at q and end at nu +/- m.
\draw[vector,snNull] (O) -- ([shift={(\mx,\my)}]N)
  node[above right,text=snNull] {$L^+$};
\draw[vector,snNull] (O) -- ([shift={({-\mx},{-\my})}]N)
  node[above left,text=snNull] {$L^-$};
\draw[vector,snInk] (O) -- (N) node[above] {$\nu$};
\draw[vector,snInk] (O) -- ++(\mx,\my) node[right] {$\mathfrak m$};
\draw[vector,snInk] (O) -- ++(\ex,\ey) node[below left] {$E_A$};

\foreach \p in {Q,O}
  \fill[snInk] (\p) circle[radius=1.5pt];
\node[below right] at (Q) {$q$};
\node[left=1.5pt] at (O) {$q$};

\end{tikzpicture}

\caption{The leaves $S_{t,s}$ are the intersections of the time slices
$\Sigma_t$ with the levels of $\widetilde f$. The reference leaf is
$S=S_{0,0}$. At $q\in S_{t,s}$, the two future null normals are
$L^\pm=\nu\pm\mathfrak m$. \\ \emph{\small TikZ code prepared with the assistance of ChatGPT.} }
\label{fig:smeared-null-expansion}
\end{figure}

\begin{Def}[Smooth smeared-out null expansion]\label{def:smooth-smeared-null}
The smeared-out null expansions associated with $(g,T,\widetilde f)$ are
\begin{equation}\label{eq:smooth-smeared-null}
        \Theta^\pm_{g,T,\widetilde f}
        :=\sum_{A,B=1}^{n-2}G^{AB}
          g(\nabla^M_{E_A}L^\pm,E_B).
\end{equation}
\end{Def}

Being tangential traces, $\Theta^\pm_{g,T,\widetilde f}$ are frame-independent smooth functions on $\Omega$. Their restrictions to each leaf are its classical null expansions with respect to $L^\pm$:
\begin{equation}\label{eq:restriction_theta}
    \left.\Theta^\pm_{g,T,\widetilde f}\right|_{S_{t,s}}
        =\theta^\pm_{S_{t,s}}
    \quad \mbox{and, in particular,} \quad
    \left.\Theta^\pm_{g,T,\widetilde f}\right|_S=\theta^\pm_S.
\end{equation}
To check compatibility of bounds on the expansions we set for $\eps,\eta>0$
\[
\Omega_{\eps,\eta}:=\Omega\cap F^{-1}((-\eps,\eps)\times(-\eta,\eta)).
\]

\begin{Lemma}(Compatibility)
\label{lem:smooth-expansion-compatibility}
Assume $S$ is compact.  Let $b\in\R$.  Then
\begin{equation}
    \theta^+_S>b \quad\text{on }S
\end{equation}
if and only if, after possibly shrinking the foliated neighbourhood, there are $\eps,\eta>0$ such that
\[
        \Theta^+_{g,T,\widetilde f}>b
        \quad\text{on }\Omega_{\eps,\eta}.
\]
The same statement holds with $>$ replaced by $<$, and the same statement
holds for $\theta^-$.  For the joint conditions $\theta^\pm_S<b$ or
$\theta^\pm_S>b$, one may choose one product neighbourhood that works for both signs.
\end{Lemma}

\begin{proof}
By continuity and \eqref{eq:restriction_theta}, any of the stated strict inequalities on $S$ persists on an open neighbourhood $U$ of $S$. Shrinking the foliated neighbourhood to lie in $U$ gives the required inequality on $\Omega_{\eps,\eta}$. For joint conditions, take the intersection of the corresponding neighbourhoods. The converse follows by restriction to $S$.

\end{proof}

\subsection{Trapped surfaces in rough geometries}
\label{subsec:rough-trapped-surfaces}

Let now $(\M,g)$ be a globally hyperbolic spacetime with $g\in W^{1,p}_{\loc}$ with $n<p<\infty$\footnote{Throughout this section it suffices to assume $p>n$. The stronger assumption $p>2n$ is only needed in the approximation arguments in Section~\ref{sec:mean-curvature-approximation}.} and recall that then $g\in C^{0,\alpha}$ ($\alpha:=1-n/p$).  Our goal is to extend \Cref{def:smooth-smeared-null}, and, in particular, the smeared-out null expansions \eqref{eq:smooth-smeared-null} to this regularity. Observe that no assumption on the Riemann tensor is needed here.

The first step is to embed the surface $S$ into a smooth spacelike
Cauchy hypersurface $\Sigma=T^{-1}(0)$ for a smooth Cauchy temporal
function $T$, that is, we need a low-regularity extension of
\cite[Theorems~1.1 and~1.2]{BS:06}. We obtain this from Minguzzi's results on Cauchy surfaces in cone structures (\cite[Theorems~2.17 and~2.14]{Min:20}), but we have to first meet the assumptions of these statements. This means that we have to thicken $S$ to a compact acausal spacelike hypersurface with boundary.

\begin{Lemma}
\label{lem:rough-Cauchy-through-S}
Let $S\subset\M$ be a closed smooth spacelike acausal submanifold of
codimension two. There are a smooth spacelike Cauchy hypersurface
$\Sigma\supset S$ and a smooth Cauchy temporal function
$T:\M\to\R$ with $\Sigma=T^{-1}(0)$.
\end{Lemma}

\begin{proof}
As announced, we first thicken $S$ to a
compact acausal spacelike hypersurface with boundary.

For each $x\in S$, choose smooth local coordinates
$(y^1,\ldots,y^{n-2},z^1,z^2)$ with $S=\{z^1=z^2=0\}$.
Since $S$ is spacelike, there is a timelike covector
$\ell_x=c_1\,dz^1|_x+c_2\,dz^2|_x$ with $\ell_x(v)$ positive for all future directed
causal $v$. Set $\tau_x:=c_1z^1+c_2z^2$.
Then $\tau_x|_S=0$ and $d\tau_x|_x=\ell_x$, so by continuity of $g$,
$\tau_x$ is temporal on a small neighbourhood $U_x$ of $x$.
Choose a finite cover of $S$ by such $U_x$ and a subordinate smooth partition of unity
$(\chi_i)$ and define $\tau:=\sum_i\chi_i\tau_i$.
Since $\tau_i|_S=0$, we have $d\tau|_S=\sum_i\chi_i\,d\tau_i|_S$ which is timelike and positive on future directed causal vectors by convexity. After shrinking the neighbourhood if necessary, $\tau$ is temporal and $H:=\{\tau=0\}$ is a smooth spacelike
hypersurface containing $S$.

Fix an auxiliary Riemannian metric on $H$ and a tubular map $\kappa$
for $S\subset H$. For small $\delta>0$, the sets
$H_\delta:=\kappa(\{v\in N_HS:|v|\le\delta\})$ are compact smooth
hypersurfaces with boundary, which shrink to $S$, and satisfy
$H_\delta\subset\operatorname{int}_H H_{2\delta}$.
We claim that $H_\delta$ is acausal for all sufficiently small $\delta$.
Indeed, otherwise, there would be $\delta_j\downarrow0$ and distinct points
$x_j,y_j\in H_{\delta_j}$ with $x_j\le y_j$. Passing to a subsequence,
$x_j\to x\in S$ and $y_j\to y\in S$. Global hyperbolicity implies
closedness of the causal relation (\cite[Theorem~2.39]{Min:19}).
Hence $x\le y$, so by acausality of $S$ we have $x=y$.
By strong causality, choose a causally convex neighbourhood of $x$ in the domain of $\tau$.
For large $j$, every causal curve from $x_j$ to $y_j$ stays in it,
contradicting strict increase of $\tau$ along future directed causal curves since
$\tau(x_j)=\tau(y_j)=0$.

Choose $\delta>0$ such that $H_{2\delta}$ is acausal. Then $H_\delta$
has the acausal spacelike extension $\operatorname{int}_H H_{2\delta}$
across its boundary required in \cite[Theorem~2.17]{Min:20}.
That theorem supplies a smooth spacelike Cauchy hypersurface
$\Sigma\supset H_\delta\supset S$, and
\cite[Theorem~2.14]{Min:20} gives a smooth Cauchy temporal function
$T$ with $T^{-1}(0)=\Sigma$.
\end{proof}

As in \Cref{sec:smeared-smooth}, we now construct a defining
function $f\in C^\infty(V)$ for the cooriented surface $S\subset\Sigma$
on a neighbourhood $V\subset\Sigma$ of $S$, together with an extension
$\widetilde f$ of $f$, so that $(T,\widetilde f)$ gives a product
neighbourhood of $S$ with compact leaves.
Observe that we neither need nor impose the normalisation
$n(\widetilde f)|_\Sigma=0$ from \eqref{eq:extension-condition}.
As in the foliation construction of Section~\ref{sec:smeared-smooth}, the smeared-out
expansions will be defined using the projected and normalised
gradient of $\widetilde f$.

\begin{Lemma}
\label{lem:rough-defining-neighbourhood}
Assume $S$ is cooriented in $\Sigma$. There are a smooth defining
function $f$ near $S$ in $\Sigma$, $\delta,\eta>0$, a relatively compact
open neighbourhood $\U$ of $S$ in $\M$, a smooth extension
$\widetilde f$ of $f$ to $\U$, and a diffeomorphism
\begin{equation}\label{eq:rough-product-neighbourhood}
 \begin{gathered}
 \Psi:S\times(-\delta,\delta)\times(-\eta,\eta)\rightarrow\U
       \quad\hbox{such that}\\
 T(\Psi(x,t,s))=t,\qquad
 \widetilde f(\Psi(x,t,s))=s.
 \end{gathered}
\end{equation}
In particular, $(T,\widetilde f)$ is a submersion on $\U$, and its
leaves $S_{t,s}\subset\U$ are closed smooth spacelike acausal
codimension-two submanifolds diffeomorphic to $S$.
\end{Lemma}

\begin{proof}
Fixing an auxiliary smooth Riemannian metric $h_\Sigma$ on $\Sigma$, the chosen coorientation determines a smooth unit normal $N$ along $S$, trivialising its normal line bundle via $(x,s)\mapsto sN_x$. By the tubular neighbourhood theorem and compactness of $S$, for sufficiently small $\eta_0>0$ the map
\[
\kappa:S\times(-\eta_0,\eta_0)\longrightarrow V_0,
\qquad \kappa(x,s)=\exp_x(sN_x),
\]
(where $\exp_x(\cdot) \equiv \exp_x^{h_\Sigma}(\cdot)$ is the exponential with respect to $h_\Sigma$), is a diffeomorphism onto an open neighbourhood $V_0$ of $S$ in $\Sigma$, and we define $f(\kappa(x,s))=s$.

Choose a smooth future directed timelike vector field $Y$,
put $X:=Y/dT(Y)$, so $X$ is smooth and $X(T)=1$.
Compactness of $S$ gives $\delta>0$ and $0<\eta<\eta_0$ such that
$\Psi(x,t,s):=\Fl^X_t(\kappa(x,s))$ is defined on a neighbourhood
of $S\times[-\delta,\delta]\times[-\eta,\eta]$.
Transversality of $X$ and $T\circ\Psi=t$ make $\Psi$ a diffeomorphism onto
its open image $\U:=\Psi(S\times(-\delta,\delta)\times(-\eta,\eta))$.
Indeed, equality of images fixes $t$, and the inverse
flow then fixes $(x,s)$. Existence on the closed parameter box
makes $\U$ relatively compact. Restrict $f$ to
$V:=\U\cap\Sigma=\kappa(S\times(-\eta,\eta))$ and define
$\widetilde f:=\operatorname{pr}_s\circ\Psi^{-1}$, where
$\operatorname{pr}_s(x,t,s)=s$. Then $\widetilde f$ is smooth and extends $f$, since
$\Psi(x,0,s)=\kappa(x,s)$ and $f(\kappa(x,s))=s$.
This proves \eqref{eq:rough-product-neighbourhood}.
The leaves $S_{t,s}:=\Psi(S\times\{t\}\times\{s\})$ are diffeomorphic to $S$ and lie
in the spacelike acausal levels of $T$.
\end{proof}

To also cover the situation after an RT-change of atlas, we now
envisage the same construction but allow for the following regularities\footnote{Observe that after RT-regularisation the metric even satisfies $g\in W^{2,p}_{\loc}$. But since we do not need this added regularity here we work with the regularities as specified in \eqref{eq:rough-defining-regularity}.} of the defining functions on the neighbourhood $\U$,
\begin{equation}\label{eq:rough-defining-regularity}
 g\in W^{1,p}_{\loc},\qquad T,\widetilde f\in W^{2,p}_{\loc},
 \qquad n<p<\infty.
\end{equation}
We keep  all the above definitions, in particular, \eqref{eq:nm-gradient-def}, \eqref{eq:r-m-smooth}--\eqref{eq:smooth-L-pm-leaves}, and we set
\begin{equation}\label{eq:rough-beta-projector}
 \beta:=d\widetilde f(\nu),\quad
 \mathcal D:=\ker dT\cap\ker d\widetilde f,\quad
 P:=g^{-1}+\nu\otimes\nu-\mathfrak m\otimes\mathfrak m.
\end{equation}
Then, since $W^{1,p}_{\loc}$ is an algebra embedded in $C^0$, we obtain the following regularities for the building blocks of our construction:

\begin{Lemma}[Regularity of the normal data]
\label{lem:rough-normal-data}
The normal fields and normalising factors, including
$\sigma^{-1},r^{-1}$, belong to $W^{1,p}_{\loc}$, with $\sigma,r$
bounded away from zero on compact subsets of $\U$.
The spacelike distribution $\mathcal D$ has rank $n-2$ and admits
local $W^{1,p}_{\loc}$ frames $(E_A)$.
For any such frame, $G_{AB}:=g(E_A,E_B)$,
$(G^{AB}):=(G_{AB})^{-1}$, and $P$ have $W^{1,p}_{\loc}$
regularity, and
\begin{equation}\label{eq:rough-projector-frame}
 P^{ab}=\sum_{A,B=1}^{n-2}G^{AB}E_A^aE_B^b.
\end{equation}
\end{Lemma}

Further, since the Christoffel symbols of $g$ are in $L^p_{\loc}$ we have that the covariant derivative of $W^{1,p}_{\loc}$ vector fields is in $L^p_{\loc}$ and so, in particular is $\nabla^gL^\pm$. Therefore we may define:

\begin{Def}[Smeared-out null expansions]\label{Def_expansion_smeared}
For $g$, $T$ and $\tilde{f}$ satisfying \eqref{eq:rough-defining-regularity},
the smeared-out null expansions are
\begin{equation}\label{expansion_smeared}
 \Theta^\pm_{g,T,\widetilde f}
 :=P^{ab}g_{bc}(\nabla^g_aL^\pm)^c.
\end{equation}
\end{Def}

In this definition and from now on we write $\nabla^g$ for the covariant derivative in $(\M,g)$ to make it easier to trace regularity issues for quantities depending on $g$. The expansions \eqref{expansion_smeared} are equivalently given by \eqref{eq:smooth-smeared-null} using weak derivatives and a local $W^{1,p}$ frame of $\mathcal D$. We quickly check that the above definition indeed works.

\begin{Prop}[Well-definedness and smooth compatibility]
\label{prop:rough-expansions-well-defined}
The functions in \eqref{expansion_smeared} belong to $L^p_{\loc}(\U)$
and are independent of the tangent frame.
When $g$, $T$ and $\tilde{f}$ are smooth, they restrict on every regular leaf
$S_{t,s}$ to its classical null expansions with respect to $L^\pm$,
in particular,  \eqref{eq:restriction_theta} holds on $S$.
\end{Prop}

\begin{proof}
Since $P,g$ are locally bounded and $\nabla^gL^\pm\in L^p_{\loc}$,
the contraction \eqref{expansion_smeared} lies in $L^p_{\loc}$.
By \eqref{eq:rough-projector-frame}, it equals
\eqref{eq:smooth-smeared-null} for every local $W^{1,p}$ frame of
$\mathcal D$, and is therefore frame-independent.
For smooth data $g$, $T$ and $\tilde{f}$, we have $\mathcal D|_{S_{t,s}}=TS_{t,s}$ and $L^\pm$ are
future null normals, so this tangential trace is the classical null
expansion of each leaf, including $S$.
\end{proof}

Next we record a Hessian representation for the smeared-out expansions analogous to \eqref{eq:theta-hessian-final}, assuming now condition $n(\widetilde f)|_\Sigma=0$ in \eqref{eq:extension-condition}.

Recall that for any function  $u\in W^{2,p}_{\loc}$ the Hessian  defined via $(\Hess^g u)_{ab}=\partial_a\partial_bu-
\Gamma^c{}_{ab}\partial_cu$ is in $L^p_{\loc}$ due to the fact that $g\in W^{1,p}_{\loc}$.

\begin{Prop}[Hessian representation]\label{prop:rough-Hessian-form}
We have almost everywhere on $\U$,
\begin{equation}\label{eq:rough-expansion-Hessian}
 \Theta^\pm_{g,T,\widetilde f}
 =\left(-\frac1\sigma\mp\frac{\beta}{\sigma r}\right)
       P^{ab}(\Hess^gT)_{ab}
   \ \pm\frac1rP^{ab}(\Hess^g\widetilde f)_{ab}.
\end{equation}
\end{Prop}

\begin{proof}
Observe first that coordinate calculations give metric compatibility in $L^p_{\loc}$ and hence we may calculate with $X,Y$ local $W^{1,p}$-fields in $\mathcal D$:
\[
 \begin{aligned}
 g(\nabla^g_X\nu,Y)
 &=-X(\sigma^{-1})dT(Y)
     -\sigma^{-1}\Hess^gT(X,Y)
   =-\sigma^{-1}\Hess^gT(X,Y),\\
 g(\nabla^g_X\mathfrak m,Y)
 &=X(r^{-1})g(\widehat m,Y)
     +r^{-1}g(\nabla^g_X(\operatorname{grad}_g\widetilde f
                        +\beta\nu),Y)\\
 &=r^{-1}\Hess^g\widetilde f(X,Y)
     +r^{-1}X(\beta)g(\nu,Y)
     +\frac{\beta}{r}g(\nabla^g_X\nu,Y)\\
 &=r^{-1}\Hess^g\widetilde f(X,Y)
     -\frac{\beta}{\sigma r}\Hess^gT(X,Y).
 \end{aligned}
\]
Taking the trace of the sum or difference of these identities proves
\eqref{eq:rough-expansion-Hessian}.
\end{proof}

Next we extend the trappedness definition from the smooth to the present low regularity configuration.

\begin{Def}[Closed trapped surface]\label{Def_CTS_smeared}
Let $(T,\widetilde f)$ be defining data as above on an open
neighbourhood $\U$ of $S$ in $\M$. We say that $S$ is
\emph{future trapped} relative to these data if there
exists an open neighbourhood $\mathcal V$ of $S$ in $\M$, with $\mathcal V\Subset\U$,
such that
\begin{equation}\label{eq:rough-trapped-bound}
 \esssup_{\mathcal V} \Theta^+_{g,T,\widetilde f}<0,
 \qquad
 \esssup_{\mathcal V} \Theta^-_{g,T,\widetilde f}<0.
\end{equation}
We call $S$ a \emph{closed future trapped surface} if such defining data and such a neighbourhood $\mathcal V$
exist.
\end{Def}

\begin{Prop}[Equivalence with classical strict trappedness]
\label{prop:rough-classical-trapped-equivalence}
If $g$ and the defining data are smooth, then $S$ is classically
future trapped if and only if \eqref{eq:rough-trapped-bound}
holds for some open neighbourhood $\mathcal V$ of $S$ in $\M$ with $\mathcal V\Subset\U$.
\end{Prop}

\begin{proof}
By compactness, classical trappedness gives $b<0$ with
$\theta^\pm_S<b$ on $S$.
The continuity argument of Lemma~\ref{lem:smooth-expansion-compatibility}
extends these bounds to a common spacetime neighbourhood. Then choosing an open neighbourhood $\mathcal V\Subset\U$ of $S$ inside it gives $\esssup_{\mathcal V}\Theta^\pm_{g,T,\widetilde f}\le b<0$.

Conversely, \eqref{eq:rough-trapped-bound} and continuity imply
pointwise negativity on $\mathcal V$. Then restriction to $S$ and
\eqref{eq:restriction_theta} give classical trappedness.
\end{proof}

We next study the behaviour of trappedness under RT-regularisation.
For this, we consider a time-orientation-preserving isometry
$\phi:(\M,g)\to(\M',g')$, with $g,g'\in W^{1,p}_{\loc}$ and
$\phi,\phi^{-1}\in W^{2,p}_{\loc}$, where $p>n$. Note that this
is slightly more general than the actual RT-map $\phi$ of \eqref{eq:phi3.1}, viewed as an isometry between the original and regularised smooth structures.

For defining data $(T,\widetilde f)$ for $S$ on $\U$, we set
\[
 \U':=\phi(\U),\qquad S':=\phi(S),\qquad
 T':=T\circ\phi^{-1},\qquad
 \widetilde f':=\widetilde f\circ\phi^{-1}.
\]
Primed normal data and expansions are defined from
$(g',T',\widetilde f')$ by the same formulas as above.
Regularity on $\M$ and $\M'$ as well as of $\phi$, $\phi^{-1}$ is understood with respect to the respective differentiable structures.

\begin{Prop}
\label{prop:rough-expansion-RT-invariance}
Let $\phi:(\M,g)\to(\M',g')$ be a time-orientation-preserving
isometry such that $\phi,\phi^{-1}\in W^{2,p}_{\loc}$ and
$g,g'\in W^{1,p}_{\loc}$, where $p>n$.
Let $(T,\widetilde f)$ be data for $S$ on $\U$ as in  \eqref{eq:rough-defining-regularity}.
Then
$T', \widetilde f'$ form data for $S'$ on $\U'$ as in \eqref{eq:rough-defining-regularity}, and
\begin{equation}\label{eq:rough-RT-expansion-invariance}
 \Theta^\pm_{g',T',\widetilde f'}\circ\phi
 =\Theta^\pm_{g,T,\widetilde f}
 \quad\hbox{almost everywhere on }\U.
\end{equation}
Consequently, for every open neighbourhood $\mathcal V$ of $S$ in $\M$
with $\mathcal V\Subset\U$,
\[
 \esssup_{\phi(\mathcal V)}\Theta^\pm_{g',T',\widetilde f'}
 =
 \esssup_{\mathcal V}\Theta^\pm_{g,T,\widetilde f}.
\]
In particular, if $(T,\widetilde f)$ satisfy
\eqref{eq:rough-trapped-bound} on $\mathcal V$, then
$(T',\widetilde f')$ satisfy the corresponding bounds on
$\phi(\mathcal V)\Subset\U'$.
\end{Prop}

\begin{proof}
Morrey's embedding makes $\phi$ a $C^1$-diffeomorphism, and the
weak chain rules give $T',\widetilde f'\in W^{2,p}_{\loc}$.
Since $\phi$ preserves causality and scalar products, these are admissible defining data.

The usual weak transformation law for the Levi--Civita connection, together with the weak chain rule, gives
\[
 \Hess^g(u'\circ\phi)=\phi^*(\Hess^{g'}u')
 \quad\hbox{almost everywhere}
\]
for $u'\in W^{2,p}_{\loc}(\U')$.

Again the chain rule and the isometry property give
$\phi_*P=P'$ and $(\sigma',r',\beta')\circ\phi=(\sigma,r,\beta)$.
Applying Proposition~\ref{prop:rough-Hessian-form} to the original
and transported data therefore gives
\eqref{eq:rough-RT-expansion-invariance}.
Finally, $\phi$ and $\phi^{-1}$ are locally Lipschitz and hence
preserve sets of measure zero. Thus the essential suprema agree,
and Definition~\ref{Def_CTS_smeared} yields preservation of trappedness.
\end{proof}

Summing up, the trappedness condition of Definition~\ref{Def_CTS_smeared}
agrees with classical strict trappedness for smooth data by
Proposition~\ref{prop:rough-classical-trapped-equivalence}.
Under the curvature hypothesis of Theorem~\ref{Thm_smoothing_preliminaries},
RT-regularisation preserves this condition by
Proposition~\ref{prop:rough-expansion-RT-invariance}.
In the regularised atlas, the metric and the defining functions belong to
$W^{2,p}_{\loc}$. This is exactly the regularity we will need to set up the approximation argument in Section~\ref{sec:mean-curvature-approximation}.

\subsection{Null energy condition in rough geometries}
\label{subsec:rough-null-energy}

In this subsection we continue to assume that $g\in W^{1,p}_{\loc}(\M)$ ($n<p<\infty$) and support it with the curvature assumption $\Riem[g]\in L^p_{\loc}(\M)$. However, for the following definition we follow  \cite[Section~7.1]{KunReiSteVeg_Hawking} and only ask for $g$ to be continuous.
\begin{Def}[Null energy condition]\label{Def_NEC}
A $C^0$ spacetime $(\M,g)$ with $\Ric[g]\in L^p_{\loc}(\M)$ satisfies the
\emph{null energy condition} if, for almost every $x\in\M$,
\begin{equation}\label{eq:rough-NEC-ae}
 \Ric[g]_x(v,v)\ge0 \qquad\text{for every }g_x\text{-null }v\in T_x\M.
\end{equation}
\end{Def}

Definition \ref{Def_NEC} is equivalent to the following two conditions, cf.\ the discussion of the strong energy condition at the beginning of Sec.\ 7.1. in \cite{KunReiSteVeg_Hawking}:
\begin{itemize}
\item For every continuous (or merely
measurable) local null vector field $X$,
we have $\Ric[g](X,X)\ge0$ almost everywhere.
\item For every continuous local null vector field $X$,
$\Ric[g](X,X)\ge0$ in the sense of distributions.
\end{itemize}

It is easy to see that RT-regularisation preserves the null energy condition. Indeed a $C^1$-change of atlas preserves
\eqref{eq:rough-NEC-ae}, since null sets are preserved, and the null cones are mapped onto each other.

Similarly, the above NEC faithfully extends the classical condition beyond the $C^2$-level, to which it obviously reduces in the regular case.
Indeed, for $g\in C^2(\M)$ every null vector extends locally to a continuous null field $X$, and $\Ric[g](X,X)$ is continuous, so its almost-everywhere nonnegativity implies nonnegativity everywhere.
\par

\begingroup\emergencystretch=1em
In Section~\ref{sec:nec-approximation}, we combine this null energy
condition with the $L^p_{\loc}$ control of Ricci curvature and the
approximation results of Lemma~\ref{Le:approximating metrics} to
obtain arbitrarily small negative null-Ricci bounds for the smooth
approximating metrics on compact subsets of $T\M\setminus0$.
\par\endgroup

\begingroup\emergencystretch=1em
\begin{Remark}\label{rem:rough-NEC-graf}
Unlike in the general $C^1$-setting of \cite{G:20}, our
$L^p_{\loc}$ curvature assumption allows us to formulate the NEC
pointwise almost everywhere. On the common class of $C^1$ metrics with
$\Ric[g]\in L^p_{\loc}$, Definition~\ref{Def_NEC} is strictly weaker than
Graf's distributional NEC \cite[Definition~5.1]{G:20}, which imposes
uniform lower bounds on sufficiently nearly null smooth $h$-unit fields.
Nevertheless, on the RT-regularised side our condition yields an approximate NEC
naturally associated with Graf's $C^1$ condition \cite[Lemma~5.5]{G:20}, see Proposition \ref{prop:nec-Ricci-compact} below.
\end{Remark}
\par\endgroup

\section{Mean curvature bounds for approximating metrics}
\label{sec:mean-curvature-approximation}

In this section, we show that strict bounds on the smeared-out null expansions pass to the smooth  null expansions of the mollified spacetime.
Throughout, we work in the RT-atlas and assume
\begin{equation}
   g,T,\widetilde f\in W^{2,p}_{\loc},\qquad 2n<p<\infty,
\qquad \alpha:=1-\frac np\in\left(\frac{1}{2},1\right).
\end{equation}
The key step is to compare the convolution smoothing of the smeared-out null expansion constructed from rough data $\Theta^\pm_{g,T,\widetilde f}\,\star_\M\rho_\eps$,  (cf.\ \eqref{eq:rough-defining-regularity} and \Cref{Def_expansion_smeared}), with the smeared-out expansion $\Theta^\pm_{\check g_\eps,T_\eps,\widetilde f_\eps}$ constructed from $\check g_\eps$ of Lemma~\ref{Le:approximating metrics} and
\begin{equation}\label{eq:mc-defining-regularisations}
 T_\eps=T\star_\M\rho_\eps,\qquad
 \widetilde f_\eps=\widetilde f\star_\M\rho_\eps.
\end{equation}

We will work on an open defining neighbourhood $\U$ (cf.\ \Cref{lem:rough-defining-neighbourhood}) where we may assume that $\operatorname{grad}_gT$ is past-directed timelike and that
$dT,d\widetilde f$ are linearly independent. We use the normal fields $\nu$, $\mathfrak m$ (which are in $W^{1,p}_{\loc}\subset C^{0,\alpha}_{\loc}$) and their normalising factors $\sigma$, $r$ (which have positive lower bounds on all $K\Subset\U$), see \eqref{eq:nm-gradient-def} and \eqref{eq:r-m-smooth}.

We collect the convolution estimates from
\cite[Lems.~6.1--6.3]{KunReiSteVeg_Hawking} in the forms needed below.

\begin{Lemma} \label{lem:mc-convolution}
Let $K\Subset\U$, then the following estimates hold:
\begin{enumerate}[(i)]
\item If $A$ is a $C^1_{\loc}$ tensor field, then
\begin{equation}\label{eq:mc-first-commutator}
 \|\nabla_h(A\star_\M\rho_\eps)
       -(\nabla_h A)\star_\M\rho_\eps\|_{\infty,K}
 =O(\eps).
\end{equation}
\item If $u\in W^{2,p}_{\loc}$ with $n<p<\infty$ and
$\alpha:=1-n/p$, then
\begin{equation}\label{eq:mc-hessian-commutator}
 \|\nabla_h^2(u\star_\M\rho_\eps)
       -(\nabla_h^2u)\star_\M\rho_\eps\|_{\infty,K}
 =O(\eps^\alpha).
\end{equation}
\item For $0<\alpha<1$, if $V$ is a locally $C^{0,\alpha}$ section of a tensor bundle
or a finite direct sum of tensor bundles, and $\Phi$ is a $C^2$
fibre-preserving map defined on an open neighbourhood of the image of $V$, then
\begin{equation}\label{eq:mc-nonlinear-commutator}
 \|\Phi(V\star_\M\rho_\eps)
       -\Phi(V)\star_\M\rho_\eps\|_{\infty,K}
 =O(\eps^{2\alpha}).
\end{equation}
\item If $a\in W^{1,p}_{\loc}(E)$, $w\in L^p_{\loc}(F)$ with $2n<p<\infty$, and
$\mathcal B:E\times F\to\R$ is a smooth fibrewise bilinear pairing, then
\begin{equation}\label{eq:mc-friedrichs}
 \|\mathcal B(a\star_\M\rho_\eps,w\star_\M\rho_\eps)
       -\mathcal B(a,w)\star_\M\rho_\eps\|_{\infty,K}
 =O(\eps^{1-2n/p}).
\end{equation}
\item For any $L^p_{\loc}$ tensor field $w$ with $1\le p\le\infty$,
\begin{equation}\label{eq:mc-young}
 \|w\star_\M\rho_\eps\|_{\infty,K}
 =O(\eps^{-n/p}).
\end{equation}
\end{enumerate}
\end{Lemma}

As noted in \cite[discussion preceding Lem.~6.2]{KunReiSteVeg_Hawking},
the Friedrichs estimate (iv) is the only one that requires $p>2n$ to yield decay as $\eps\to0$.

\begin{proof}
Item (i) is the $C^1_{\loc}$ special case of
\cite[Lem.~6.3(i)]{KunReiSteVeg_Hawking}, using the $p=\infty$
conclusion of that lemma. Item (ii) is
\cite[Lem.~6.3(ii)]{KunReiSteVeg_Hawking}.
Item (iii) follows from the proof of \cite[Lem.~6.1]{KunReiSteVeg_Hawking}, which applies unchanged to finite direct sums of tensor bundles, with convolution acting componentwise and transition matrices given by the corresponding block diagonal matrices.
Item (iv) is
\cite[Lem.~6.2]{KunReiSteVeg_Hawking}.
Finally, (v) is the standard Young estimate recorded here for convenience.
\end{proof}

We next want to apply these estimates to the building blocks of the smeared-out null expansion. To this end we separate the $L^p$-Hessians from their more regular coefficients.
With the normal fields as in
\eqref{eq:nm-gradient-def} and \eqref{eq:r-m-smooth}--\eqref{eq:smooth-L-pm-leaves}, recall
\begin{equation}\label{eq:mc-normal-data}
 \beta:=d\widetilde f(\nu),\qquad
 P:=g^{-1}+\nu\otimes\nu-\mathfrak m\otimes\mathfrak m.
\end{equation}

Let $C:=\nabla^g-\nabla^h$ be the difference tensor of the connections.
We write the Hessian of a function $u$ in components as
\begin{equation}\label{eq:mc-connection-difference}
 (\Hess^gu)_{ab}=(\nabla_h^2u)_{ab}-C^c{}_{ab}(du)_c,
\end{equation}
where $2C^c{}_{ab}=g^{cd}
 \bigl((\nabla_hg)_{abd}+(\nabla_hg)_{bad}-(\nabla_hg)_{dab}\bigr)$ and we follow the convention that the first index of $\nabla_hg$ is the one of the covariant differentiation. Set
\begin{equation}\label{eq:mc-input-data}
 V=(g,\nabla_hg,dT,d\widetilde f),\qquad
 w^T=\nabla_h^2T,\qquad w^{\widetilde f}=\nabla_h^2\widetilde f,
\end{equation}
and define 
\begin{equation}\label{eq:mc-coefficients}
\begin{aligned}
 \Phi_T^\pm(V)^{ab}&:=    \left(-\frac1\sigma\mp\frac{\beta}{\sigma r}\right)   P^{ab},
 \quad \Phi_{\widetilde f}^\pm(V)^{ab}:=\pm\frac{1}{r} P^{ab},\\
 \Phi_0^\pm(V)&:=-\Phi_T^\pm(V)^{ab}C^c{}_{ab}(dT)_c
                 -\Phi_{\widetilde f}^\pm(V)^{ab}C^c{}_{ab}(d\widetilde f)_c.
\end{aligned}
\end{equation}
With these definitions we may rewrite the smeared-out null expansions of  \eqref{eq:rough-expansion-Hessian} in the form
\begin{equation}\label{eq:mc-splitting}
 \Theta^\pm_{g,T,\widetilde f}=\Phi_0^\pm(V)
             +\mathcal{C}\left(\Phi_T^\pm(V), w^T\right)
             +\mathcal{C}\left(\Phi_{\widetilde f}^\pm(V), w^{\widetilde f}\right),
\end{equation}
where $\mathcal{C}$ denotes complete contraction.

We next record the regularity of the coefficients and Hessians
in this decomposition. The maps $\Phi_j^\pm$ are smooth fibre maps
which involve only inversion, contraction and smooth functions of positive
quantities. Morrey's inequality gives
\begin{equation}\label{eq:mc-coefficient-regularity}
 \Phi_j^\pm(V)\in W^{1,p}_{\loc}\subset C^{0,\alpha}_{\loc}
 \quad(j\in\{0,T,\widetilde f\}),\qquad w^T,w^{\widetilde f}\in L^p_{\loc}.
\end{equation}
Thus the two Hessians $w^T$ and $w^{\tilde f}$ are the only factors whose convolutions may be
unbounded in the supremum norm.

\begin{Thm}[Friedrichs-type Lemma]
\label{Prop:Mean-curvature-convergence}
\label{thm:mollification-null}
Let $\U$ be an open neighbourhood on which,
$g,T,\widetilde f\in W^{2,p}_{\loc}(\U)$ ($2n<p<\infty$) with
$\operatorname{grad}_gT$ past-directed timelike and
$dT,d\widetilde f$ linearly independent. Let $\check g_\eps$ as in Lemma~\ref{Le:approximating metrics}, and $T_\eps=T\star_\M\rho_\eps$,
$\widetilde f_\eps=\widetilde f\star_\M\rho_\eps$. Then, for every compact $K\Subset\U$, there is $C_K>0$ such that,
for sufficiently small $\eps>0$,
\begin{equation}\label{eq:mc-main-estimate}
 \|\Theta^\pm_{\check g_\eps,T_\eps,\widetilde f_\eps}
       -\Theta^\pm_{g,T,\widetilde f}\star_\M\rho_\eps\|_{\infty,K}
 \leq C_K\eps^{1-2n/p}.
\end{equation}
In particular, this difference tends to zero in $L^\infty_{\loc}(\U)$.
\end{Thm}

\begin{proof}
Fix $K\Subset\U$, and restrict to $\eps$ for which all convolutions on $K$ use only arguments from some compact neighbourhood of $K$ inside $\U$. We treat either sign but suppress it from the coefficients. Besides the rough input $V$ of \eqref{eq:mc-input-data}, we need two sets of regular input, namely
\begin{equation}\label{eq:mc-two-inputs}
\begin{aligned}
 V_\eps&=V\star_\M\rho_\eps
   =(g_\eps,(\nabla_hg)\star_\M\rho_\eps,
                  (dT)\star_\M\rho_\eps,(d\widetilde f)\star_\M\rho_\eps),
                  \quad{\mbox{and}}\\
 \check V_\eps&=(\check g_\eps,\nabla_h\check g_\eps,dT_\eps,d\widetilde f_\eps).
\end{aligned}
\end{equation}
Since $g,T,\widetilde f\in W^{2,p}_{\loc}\subset C^{1,\alpha}_{\loc}$, they satisfy
the hypothesis of Lemma~\ref{lem:mc-convolution}(i). Combining this
estimate with \eqref{eq:metric_diff} for $k=0,1$ of Lemma \ref{Le:approximating metrics}(iv), we obtain
\begin{equation}\label{eq:mc-input-comparison}
 \|\check V_\eps-V_\eps\|_{\infty,K}=O(\eps).
\end{equation}
Indeed this is straightforward for components $1$, $3$, and $4$, while for the second component we write
\begin{equation}\label{eq:mc-metric-derivative-comparison}
 \nabla_h\check g_\eps-(\nabla_hg)\star_\M\rho_\eps
 =\nabla_h(\check g_\eps-g_\eps)
   +\nabla_hg_\eps-(\nabla_hg)\star_\M\rho_\eps=O(\eps).
\end{equation}

Since both tuples $V_\eps$ and $\check V_\eps$ converge uniformly to $V$, all three inputs remain in a common compact subset for small $\eps$.     Hence the coefficients $\Phi_j$, as well as any of their derivatives are uniformly bounded there.
Next, let
\begin{equation}\label{eq:mc-convolved-hessians}
 w^T_\eps:=w^T\star_\M\rho_\eps,\qquad
 w^{\widetilde f}_\eps:=w^{\widetilde f}\star_\M\rho_\eps.
\end{equation}
Lemma~\ref{lem:mc-convolution} (v) and (ii) give, for $j\in\{T,\widetilde f\}$,
\begin{equation}\label{eq:mc-hessian-errors}
 \|w^j_\eps\|_{\infty,K}=O(\eps^{\alpha-1}),\quad
 \nabla_h^2T_\eps=w^T_\eps+O(\eps^\alpha), \quad \nabla_h^2{\widetilde f}_\eps=w^{\widetilde f}_\eps+O(\eps^\alpha)
\end{equation}
in $L^\infty(K)$.
Using \eqref{eq:mc-splitting} to build $\Theta^\pm_{\check g_\eps,T_\eps,\widetilde f_\eps}$ from $\check V_\eps$ and applying \eqref{eq:mc-hessian-errors} we obtain
\begin{equation}\label{eq:mc-smooth-splitting}
 \Theta^\pm_{\check g_\eps,T_\eps,\widetilde f_\eps}=\Phi_0(\check V_\eps)
          +\sum_{j\in\{T,\widetilde f\}}\mathcal{C}\left(\Phi_j(\check V_\eps),w^j_\eps\right)
          +O(\eps^\alpha).
\end{equation}

Using \eqref{eq:mc-splitting} and \eqref{eq:mc-smooth-splitting}, the triangle
inequality gives
\begin{equation}\label{eq:mc-triangle-estimate}
\begin{aligned}
 &\bigl\|\Theta^\pm_{\check g_\eps,T_\eps,\widetilde f_\eps}
       -\Theta^\pm_{g,T,\widetilde f}\star_\M\rho_\eps\bigr\|_{\infty,K}\\
 &\le C_K\eps^\alpha
       +\|\Phi_0(\check V_\eps)-\Phi_0(V_\eps)\|_{\infty,K}
       +\|\Phi_0(V_\eps)-\Phi_0(V)\star_\M\rho_\eps\|_{\infty,K}\\
 &\quad+\sum_{j\in\{T,\widetilde f\}}\Bigl[
       \bigl\|\mathcal{C}\bigl(\Phi_j(\check V_\eps)-\Phi_j(V_\eps),
                                  w^j_\eps\bigr)\bigr\|_{\infty,K}\\
 &\qquad\qquad+
       \bigl\|\mathcal{C}\bigl(\Phi_j(V_\eps)-\Phi_j(V)\star_\M\rho_\eps,
                                  w^j_\eps\bigr)\bigr\|_{\infty,K}\\
 &\qquad\qquad+
       \bigl\|\mathcal{C}\bigl(\Phi_j(V)\star_\M\rho_\eps,w^j_\eps\bigr)
          -\mathcal{C}\bigl(\Phi_j(V),w^j\bigr)\star_\M\rho_\eps
       \bigr\|_{\infty,K}\Bigr].
\end{aligned}
\end{equation}
Smoothness of the maps $\Phi_j$, the uniform bounds on their derivatives,
and \eqref{eq:mc-input-comparison} give
\begin{equation}\label{eq:mc-coefficient-input-error}
 \|\Phi_j(\check V_\eps)-\Phi_j(V_\eps)\|_{\infty,K}
 =O(\eps),\qquad j\in\{0,T,\widetilde f\}.
\end{equation}
Lemma~\ref{lem:mc-convolution}(iii) gives
\begin{equation}\label{eq:mc-coefficient-convolution-error}
 \|\Phi_j(V_\eps)-\Phi_j(V)\star_\M\rho_\eps\|_{\infty,K}
 =O(\eps^{2\alpha}),\qquad j\in\{0,T,\widetilde f\}.
\end{equation}
So the two scalar terms in \eqref{eq:mc-triangle-estimate}
are $O(\eps)$ and $O(\eps^{2\alpha})$ by \eqref{eq:mc-input-comparison}
and Lemma~\ref{lem:mc-convolution} (iii), respectively.
Combining \eqref{eq:mc-input-comparison} with the first estimate in
\eqref{eq:mc-hessian-errors} bounds the first term inside the sum by
$O(\eps^\alpha)$. For the second combining this Hessian bound with \eqref{eq:mc-coefficient-convolution-error} gives $O(\eps^{3\alpha-1})$.
For the last term
Lemma~\ref{lem:mc-convolution}(iv) gives for $j\in\{T,\widetilde f\}$
\begin{equation}\label{eq:mc-product-commutators}
 \bigl\|\mathcal{C}\bigl(\Phi_j(V)\star_\M\rho_\eps,w^j_\eps\bigr)
       -\mathcal{C}\bigl(\Phi_j(V),w^j\bigr)\star_\M\rho_\eps
       \bigr\|_{\infty,K} =O(\eps^{1-2n/p}).
\end{equation}
Combining these bounds and absorbing $O(\eps)$ into $O(\eps^\alpha)$, we obtain
\begin{equation}\label{eq:mc-total-error}
 \|\Theta^\pm_{\check g_\eps,T_\eps,\widetilde f_\eps}
       -\Theta^\pm_{g,T,\widetilde f}\star_\M\rho_\eps\|_{\infty,K}
 \leq C_K\bigl(\eps^\alpha+\eps^{2\alpha}
                   +\eps^{3\alpha-1}+\eps^{2\alpha-1}\bigr).
\end{equation}
Since $1/2<\alpha<1$, every exponent on the right is at least
$2\alpha-1=1-2n/p>0$. This proves \eqref{eq:mc-main-estimate}.
\end{proof}

\begin{Corollary}[Uniform trapping of the approximating leaves]
\label{cor:mc-uniform-trapping}
Assume that for some $c>0$
\begin{equation}
\Theta^\pm_{g,T,\widetilde f}\leq-2c \quad\mbox{almost everywhere on $\U$.}
\end{equation}
Let $S_\eps$ be smooth regular leaves of $(T_\eps,\widetilde f_\eps)$
contained in a compact set $K\Subset\U$.  Then
for sufficiently small $\eps$, the classical null expansions of $S_\eps$ with respect to
$L^\pm_\eps$ from \eqref{eq:smooth-L-pm-leaves} 
satisfy
\begin{equation}\label{eq:mc-approximating-trapping}
 \Theta^\pm_{\check g_\eps,T_\eps,\widetilde f_\eps}|_{S_\eps}\leq-c.
\end{equation}
In particular, any such compact leaf is a smooth future trapped surface
for $\check g_\eps$.
\end{Corollary}

\begin{proof}
For sufficiently small $\eps$ the assumed bound gives
\begin{equation}\label{eq:mc-smoothed-trapping-bound}
 \Theta^\pm_{g,T,\widetilde f}\star_\M\rho_\eps
 \leq-2c(1\star_\M\rho_\eps)\leq-\frac32c
 \quad\hbox{on }K,
\end{equation}
where the second inequality follows from
$1\star_\M\rho_\eps\to1$ uniformly on $K$.
Again for $\eps$ small enough, Theorem~\ref{Prop:Mean-curvature-convergence} gives
\begin{equation}\label{eq:mc-trapping-approximation-error}
 \bigl\|\Theta^\pm_{\check g_\eps,T_\eps,\widetilde f_\eps}
       -\Theta^\pm_{g,T,\widetilde f}\star_\M\rho_\eps\bigr\|_{\infty,K}
 \leq\frac c2,
\end{equation}
which proves \eqref{eq:mc-approximating-trapping}.
Furthermore, by \eqref{eq:restriction_theta} the restriction of the smooth smeared-out expansions $\Theta^\pm_{\check g_\eps,T_\eps,\widetilde f_\eps}$ to $S_\eps$ coincides with the classical ones, which proves the final assertion.
\end{proof}

\section{Null energy condition and horismos}
\label{sec:nec-approximation}
The aim of the present section is to show that the null energy
condition of Definition~\ref{Def_NEC} yields arbitrarily small negative
null-Ricci bounds for the approximating metrics $\check g_\eps$
on compact subsets of $T\M\setminus0$.
Together with the mean curvature
estimates from the previous section, this will
then be used to derive suitable uniform compactness results for the horismos of
$\check{g}_\eps$. Throughout this section, we work in a fixed RT atlas, and assume that
\[
 g\in W^{2,p}_{\loc}\subset C^{1,\alpha}_{\loc},
 \qquad 2n<p<\infty,\qquad \alpha=1-\frac np.
\]
Furthermore, let $(M,g)$ be globally hyperbolic and satisfy
Definition~\ref{Def_NEC}. The nonempty compact spacelike acausal
surface $S$ is cooriented in the Cauchy hypersurface
$\Sigma=T^{-1}(0)$, as in Subsection~\ref{subsec:rough-trapped-surfaces},
and we impose the assumptions on its defining data from
Section~\ref{sec:mean-curvature-approximation}. In particular, $T,\widetilde f\in W^{2,p}_{\loc}$ in
the RT atlas. Choose $\mathcal V\Subset\U$ as in Definition~\ref{Def_CTS_smeared}
and fix $c>0$ with
\begin{equation}\label{eq:c}
2c<
 -\max\left\{
   \esssup_{\mathcal V}\Theta^+_{g,T,\widetilde f},
   \esssup_{\mathcal V}\Theta^-_{g,T,\widetilde f}
 \right\},
\end{equation}
so $\Theta^\pm_{g,T,\widetilde f}\leq-2c$ almost everywhere on $\mathcal V$.
For the remainder of this section, denote this smaller
neighbourhood $\mathcal V$ by $\U$.
Note that the above hypotheses are preserved under RT-regularisation, cf.\
Proposition~\ref{prop:rough-expansion-RT-invariance}
and the discussion following Definition~\ref{Def_NEC}.

We are going to use the narrower metrics $\check g_\eps\prec g$ from
Lemma~\ref{Le:approximating metrics}, with compatible time orientations,
as well as the local regularisations \eqref{eq:mc-defining-regularisations}.
Since every Cauchy surface for $g$ automatically also is a Cauchy surface of $\check{g}_\eps \prec g$,
every $(\M,\check g_\eps)$ is itself globally hyperbolic.

\subsection{Moving surfaces and their null initial data}
\label{subsec:nec-moving-surfaces}

\begin{Prop}[Moving trapped surfaces]
\label{prop:nec-moving-surfaces}
There are open neighbourhoods
$S\subset\Omega_0\Subset\Omega\Subset\U$ such that, for all sufficiently
small $\eps$,
\begin{equation}\label{eq:nec-moving-surface}
 S_\eps:=\{T_\eps=0,\ \widetilde f_\eps=0\}\cap\Omega
 \subset\Omega_0
\end{equation}
is a nonempty compact smooth spacelike codimension-two submanifold
without boundary. Moreover, there are $C^1$-diffeomorphisms
$\Phi_\eps:S\to S_\eps$ converging in $C^1(S,M)$ to the inclusion $S\hookrightarrow M$.
The surfaces $S_\eps$ are acausal for $g$, hence also for
$\check g_\eps$, and their classical expansions satisfy
\begin{equation}\label{eq:nec-moving-expansions}
 \theta_{L_\eps^\pm}
 \equiv\left.\Theta^\pm_{\check g_\eps,T_\eps,\widetilde f_\eps}
   \right|_{S_\eps}
 \le -c.
\end{equation}Here $L_\eps^\pm$ are defined by
\eqref{eq:nm-gradient-def} and \eqref{eq:r-m-smooth}--\eqref{eq:smooth-L-pm-leaves}
for $(\check g_\eps,T_\eps,\widetilde f_\eps)$.
\end{Prop}
\begin{proof}
Denote by $\Psi$ the map from
\eqref{eq:rough-product-neighbourhood} corresponding to our defining data.
In the RT atlas, both this map and its
inverse are $C^1$. Choose $\rho>0$ so that
$\Psi$ is defined on a neighbourhood of
$S\times\overline{B_{2\rho}(0)}$, where $B_{2\rho}(0)\subset\R^2$,
and its image is contained in $\U$. Set
\[
 \Omega=\Psi(S\times B_\rho(0)),\qquad
 \Omega_0=\Psi(S\times B_{\rho/2}(0)).
\]
For $F=(T,\widetilde f)$ and $F_\eps=(T_\eps,\widetilde f_\eps)$, let
$G_\eps:=F_\eps\circ\Psi$. Then by \eqref{eq:rough-product-neighbourhood} and
the $C^1$
convergence of the $F_\eps$ we have
\[
 F(\Psi(x,z))=z,\qquad
 G_\eps(x,z)\longrightarrow z
 \quad\hbox{in }C^1(S\times\overline{B_\rho(0)}).
\]
Consequently, for small $\eps$,
\begin{equation} \label{G_Lip-bound}
 \|D_zG_\eps-I\|<\tfrac12,\qquad
 \sup_{x\in S}|G_\eps(x,0)|<\rho/8.
\end{equation}
For each $x$, the map $z\mapsto z-G_\eps(x,z)$ is a contraction of
$\overline{B_{\rho/2}(0)}$ into itself. It therefore has a unique fixed point
$z_\eps(x)$, and
\[
 |z_\eps(x)|\le2|G_\eps(x,0)|<\rho/4.
\]
Since \eqref{G_Lip-bound} holds on all of $B_\rho(0)$, this estimate in fact applies to any zero of $G_\eps(x,\cdot)$ in $B_\rho(0)$, so there are no further zeros of $G_\eps(x,\cdot)$ in $B_\rho(0)$. The implicit function
theorem gives a $C^1$ map $z_\eps:S\to B_{\rho/2}(0)$ such that $G_\eps(x,z_\eps(x))=0$ for all $x\in S$, and
\[
 Dz_\eps
 =-(D_zG_\eps)^{-1}D_xG_\eps.
\]
along its graph. Here, $(D_zG_\eps)^{-1}$ remains uniformly bounded and $D_xG_\eps\to0$ uniformly.
Consequently $z_\eps\to0$ in $C^1$, and we may set
\begin{equation} \label{Phi-eps}
 \Phi_\eps(x):=\Psi(x,z_\eps(x))
\end{equation}
to obtain the claimed $C^1$-diffeomorphism, with inverse $\Phi_\eps^{-1} = {\rm pr}_1\circ \Psi^{-1} $. Its image is a compact subset of $\Omega_0$. Since $D_zG_\eps$ is invertible,
$F_\eps$ has rank two there, which entails that $S_\eps$ is a smooth codimension $2$ submanifold without boundary. Since $dT_\eps \to dT$ uniformly on $\overline \Omega$, it follows that
$dT_\eps$ is $\check g_\eps$-timelike on $\overline{\Omega}$ for $\eps$ small, implying
that $\ker dT_\eps$, and hence $TS_\eps$ is spacelike for $\check{g}_\eps$ (as well as for
$g$).

To prove acausality, indirectly suppose that for some sequence $\eps_j\to0$ there are
distinct $x_j,y_j\in S_{\eps_j}$ satisfying $x_j\le_g y_j$.
By compactness and convergence of the graphs, up to picking a subsequence
we may suppose that
$x_j\to x\in S$ and $y_j\to y\in S$. Then closedness of $J_g^+$ and
acausality of $S$ force $x=y$. Now choose a causally convex neighbourhood
$V\subset \Omega$ of $x$. For large $j$, both endpoints
belong to $V$, so a connecting causal curve stays within a region where $T_{\eps_j}$
is  $g$-temporal by $C^1$-convergence. Such a nonconstant curve cannot have both endpoints
on $\{T_{\eps_j}=0\}$, a contradiction.  Finally, applying
Corollary~\ref{cor:mc-uniform-trapping} on the common compact set
$\overline{\Omega_0}$ establishes \eqref{eq:nec-moving-expansions}.
\end{proof}
The normalised initial sets for the approximating metrics $\check{g}_\eps$ resp.\ for $g$ are given by
\begin{equation}\label{eq:nec-null-initial-sets}
 K_\eps:=\{L_\eps^+(x),L_\eps^-(x):x\in S_\eps\},
 \qquad
 K_0:=\{L^+(x),L^-(x):x\in S\}.
\end{equation}
We will use the normalisation
$L^\pm=\nu\pm\mathfrak m$ throughout, so in what follows, affine parameters will
refer to these initial vectors.

\begin{Lemma} \label{lem:nec-initial-data}
The sets $K_\eps$ are compact and lie in a common compact subset of
$T\M$. Moreover, there are constants $0<a\le A$
such that
\begin{equation}\label{eq:v_K_eps-norm}
 a\le |v|_h\le A\qquad(v\in K_\eps)
\end{equation}
for all sufficiently small $\eps$. Every sequence $v_j\in K_{\eps_j}$ with $\eps_j \to 0$  has a subsequence converging to a vector in $K_0$.
\end{Lemma}

\begin{proof} Using the maps $\Phi_\eps$ from Proposition \ref{prop:nec-moving-surfaces},
$C^1$ convergence of $T_\eps,\widetilde f_\eps$ and uniform convergence of the
metrics and their inverses give
\begin{equation}\label{eq:LPhi-convergence}
 L_\eps^\pm\circ\Phi_\eps\longrightarrow L^\pm|_S
\end{equation}
locally uniformly. Since the $L^\pm$ never vanish, this proves
\eqref{eq:v_K_eps-norm}. Using \eqref{eq:nec-moving-surface} it in particular establishes the existence of a compact subset
of $T\M$ containing all $K_\eps$ ($\eps$ small). Finally, given $v_j\in K_{\eps_j}$, pass to a subsequence with a fixed sign (either $v_j=L_{\eps_j}^+(\pi(v_j))$ for all $j$ or
$v_j=L_{\eps_j}^-(\pi(v_j))$ for all $j$) and such that
$\Phi_{\eps_j}^{-1}(\pi(v_j))$ converges in $S$. Then the claim follows from
\eqref{eq:LPhi-convergence}.
\end{proof}

\subsection{Uniform null Ricci bounds and geodesic compactness}
\label{subsec:nec-Ricci-bounds}

The following result gives the uniform null-Ricci lower bounds
for $\check g_\eps$ that follow from the almost-everywhere null energy
condition of Definition~\ref{Def_NEC}.

\begin{Prop}
\label{prop:nec-Ricci-compact}
Let $\mathcal K\subset T\M$ be compact and disjoint from the zero
section. Then for every $\delta>0$, there exists $\eps_0>0$ such that
\begin{equation}\label{eq:nec-Ricci-compact}
 \Ric[\check g_\eps](v,v)\ge-\delta
\end{equation}
for all $0<\eps<\eps_0$ and all $v\in\mathcal K$  with
$\check g_\eps(v,v)=0$.
\end{Prop}

\begin{proof}
By compactness, we work w.l.o.g.\ in a single chart and denote the cutoffs in \eqref{eq:M-convolution} by $\chi,\xi$. We choose a compact neighbourhood $D$ of $\pi(\mathcal K)\cap\operatorname{supp}\chi$ inside the chart. We fix $v\in\mathcal K$ with $x=\pi(v)\in\operatorname{supp}\chi$ and $\check g_{\eps,x}(v,v)=0$. Now we extend $v$ to a field $V$ with constant coordinate components. Since $g\in C^1$, Lemma~\ref{Le:approximating metrics}\,(iv) gives
$\|\check g_\eps-g\|_{\infty,D}=O(\eps)$. Hence, while $V$ will not be $g$-null we can control $q(y):=g_y(V,V)$ for $y\in B^h_{2\eps}(x)$ and small $\eps$ by
\begin{equation}
 |q(y)|\le |(g_y-g_x)(V,V)|_h+|(g_x-\check g_{\eps,x})(v,v)|_h
 \le C\eps,
 \end{equation}
uniformly in $v$ and $y$. Since $\mathcal K$ is compact and disjoint from the zero section, there are $m,M>0$ such that $m\le |w|_{h_{\pi(w)}}\le M$ for each $w\in\mathcal K$. On $D$, the $h$-norm is uniformly equivalent to the Euclidean coordinate norm. Since $V_y$ has the same coordinate components as $v$, it follows that $|V_y|_{h_y}$ is bounded above and away from zero, uniformly in $v$ and $y\in D$.

We now construct a $g$-null field $N$ close to $V$.
Choose a $C^1$-unit timelike (w.r.t.\ $g$) vector field $Y$ near $D$, obtained by normalising a smooth timelike field, and set
\begin{equation}\label{eq:nec-null-decomposition}
 a=-g(V,Y),\qquad Z=V-aY,\qquad
 b=\sqrt{g(Z,Z)}=\sqrt{a^2+q}.
\end{equation}
Then $V=aY+Z$ and $g(Z,Y)=0$. We define the metric $H:=g+2Y^\flat\otimes Y^\flat$, which is positive definite. By compactness and the
lower bound for $|V|_h$, there is a constant $c_0>0$ such that
$H(V,V)\ge c_0$. Since
\begin{equation}\label{eq:nec-null-coefficients}
 a^2=\frac{H(V,V)-q}{2},\qquad
 b^2=\frac{H(V,V)+q}{2},
\end{equation}
we obtain $|a|,b\ge\sqrt{c_0}/2$ once $\eps$ is small enough that
$|q|\le c_0/2$ on the convolution neighbourhood. We can therefore define
\begin{equation}\label{eq:nec-null-correction}
 N:=Z+\operatorname{sgn}(a)bY,\qquad
 g(N,N)=g(Z,Z)-b^2=0.
\end{equation}
Moreover, $b^2-a^2=q$ and
$|\operatorname{sgn}(a)b+a|=b+|a|\ge\sqrt{c_0}$, so
\begin{equation}\label{eq:nec-null-correction-estimates}
 \begin{aligned}
 N-V&=(\operatorname{sgn}(a)b-a)Y
     =\frac{q}{\operatorname{sgn}(a)b+a}\,Y,\\
 |N-V|_h&\le C\eps,\qquad |N|_h+|V|_h\le C.
 \end{aligned}
\end{equation}
Since $a$ does not vanish and $b>0$, the field $N$ is $C^1$.
Definition~\ref{Def_NEC} gives (a.e.)
\begin{equation}\label{eq:nec-near-null-Ricci}
 \begin{aligned}
 \Ric[g](V,V)
 &=\Ric[g](N,N)+\Ric[g](V-N,V)+\Ric[g](N,V-N) \\
 &\ge-|\Ric[g]|_h\,|V-N|_h\bigl(|V|_h+|N|_h\bigr)
 \ge-C\eps|\Ric[g]|_h
 \end{aligned}
\end{equation}
The cutoffs are nonnegative, so H\"older's inequality, with $p'=p/(p-1)$,
yields
\begin{equation}\label{eq:nec-Ricci-convolution-bound}
 \begin{aligned}
 \chi(x)\int \xi(y)\Ric[g]_y(V,V)\rho_\eps(x-y)\,dy
 &\ge -C\eps\|\Ric[g]\|_{L^p(D)}\|\rho_\eps\|_{L^{p'}}\\
 &\ge -C\eps^{1-n/p}.
 \end{aligned}
\end{equation}
Applying Lemma~\ref{Le:approximating metrics}\,(v), using $p>n$, and noting that contraction with $V$ commutes with convolution since the  coordinate components of $V$ are constant,
we obtain, for all sufficiently small $\eps$,
\begin{equation}\label{eq:nec-Ricci-approximation-error}
 \Ric[\check g_\eps]_x(v,v)
\ge \Big(\Ric[g]\star_\M \rho_\eps\Big)(v,v) -\frac{\delta}{2}
 \ge -C_{\mathcal K}\eps^{1-n/p}-\frac{\delta}{2}
 \ge-\delta,
\end{equation}
uniformly for $v\in\mathcal K$ with $\check g_\eps(v,v)=0$.
This proves \eqref{eq:nec-Ricci-compact}.
\end{proof}

For a $C^1$ metric $g_0$, the lifted geodesic equation on $T\M$ generates the
continuous spray
\[
 \mathcal G_{g_0}(x,v)
 =\bigl(v^i,-\Gamma^i{}_{jk}[g_0](x)v^jv^k\bigr).
\]
Hence $g_j\to g_0$ in $C^1_{\loc}$ implies local uniform convergence
of the corresponding sprays. The following compactness result serves as
a replacement for continuous dependence on initial data when the limiting geodesics
need not be unique.

\begin{Lemma}\label{lem:nec-geodesic-escape}
Let $g_j\to g_0$ in $C^1_{\loc}$, let $v_j\to v$ in $T\M$, and
fix $B>0$. Suppose that $g_j$-geodesics $\gamma_j$ with initial
velocities $v_j$ satisfy either of the following conditions:
\begin{enumerate}[(i)]
\item their maximal future affine domains are $[0,b_j)$ with
      $b_j\le B$, or
\item they are defined on $[0,B]$, but
      $\dot\gamma_j(t_j)$ leaves every compact subset of $T\M$
      for some $t_j\in[0,B]$.
\end{enumerate}
Then a subsequence converges in $T\M$ uniformly on compact time
intervals to a $g_0$-geodesic with initial velocity $v$ which is only defined up to at most $b\le B$.
\end{Lemma}
\begin{proof}
Set $z_j:=\dot\gamma_j$ and extend the geodesics maximally if
necessary. As seen above, the continuous sprays $\mathcal G_{g_j}$ converge to
$\mathcal G_{g_0}$ locally uniformly on $T\M$. We now apply Hartman's compactness
theorem \cite[Chapter~II, Theorem~3.2]{Har:02}, noting that it also
applies to continuous vector fields on manifolds: its proof
uses local existence and the Arzel\`a--Ascoli theorem in charts, followed by a
diagonal argument over a compact exhaustion. Consequently, after passing
to a subsequence and relabelling, $z_j$ converges uniformly on
compact subintervals of $[0,b)$ to a maximal integral curve
$z=\dot\gamma$ of $\mathcal G_{g_0}$, with $z(0)=v$ and
$b\in(0,\infty]$.

In case (i), Hartman's theorem gives
\[
 b\le\liminf_{j\to\infty}b_j\le B.
\]
In case~(ii), suppose that $b>B$. Then passing to a further subsequence,
we may assume $t_j\to t\in[0,B]$. Uniform convergence on $[0,B]$
now shows that $z_j(t_j)\to z(t)$, contradicting the assumed escape
from every compact subset of $T\M$. Hence $b\le B$ in this case
as well.
\end{proof}

This general result can now be employed to show that, for $g$ future RT-complete, the $\check{g}_\eps$-geodesics with initial velocities in the sets $K_\eps$ from \eqref{eq:nec-null-initial-sets}
are uniformly relatively compact in $T\M$:

\begin{Prop}
\label{prop:nec-moving-flow}
Assume that $g$ is future null RT-complete. Then for every $B>0$, there
exists $\eps_B>0$ such that every $\check g_\eps$-geodesic with
initial velocity in $K_\eps$ is defined on $[0,B]$ for
$0<\eps<\eps_B$, and
\begin{equation}\label{eq:nec-compact-flow}
 \mathcal C_B:=
 \overline{\bigcup_{0<\eps<\eps_B}
 \{\dot\gamma(t):0\le t\le B,\
   \gamma\text{ a }\check g_\eps\text{-geodesic},\
   \dot\gamma(0)\in K_\eps\}}
\end{equation}
is a compact subset of $T\M$ disjoint from the zero section.
\end{Prop}

\begin{proof}
If the uniform existence assertion failed, there would be
$\eps_j\to0$ and maximal $\check g_{\eps_j}$-geodesics with initial
velocity $v_j\in K_{\eps_j}$ defined only up to $b_j<  B$. By
Lemma~\ref{lem:nec-initial-data} we can extract a subsequence with
$v_j\to v\in K_0$. Lemma~\ref{lem:nec-geodesic-escape}(i)
then gives a $g$-geodesic with initial velocity $v$ (hence $g$-null) that is defined only up
to at most $B$, contradicting future null RT-completeness of $g$.

Next, suppose that for no $\eps_B>0$ the
union in \eqref{eq:nec-compact-flow} is relatively compact. Then there exist  $\eps_j\to0$, $v_j\in K_{\eps_j}$, and $t_j\in[0,B]$ so that for the corresponding geodesics $\gamma_j$, the points $\dot\gamma_j(t_j)$ leave every compact set.
After taking a subsequence of the initial data,
Lemma~\ref{lem:nec-geodesic-escape}(ii) again leads to a contradiction.

It remains to show that $\mathcal C_B$ is disjoint from the zero section. On
$D:=\pi(\mathcal C_B)$, the tensors
$\nabla^{\check g_\eps}-\nabla^h$ have a uniform bound $C$,
since $\check g_\eps\to g$ in $C^1_{\loc}$. Along every geodesic
in the union, $u=|\dot\gamma|_h$ therefore satisfies
$|u'|\le C u^2$. Moreover, $u(0)\ge a$ due to Lemma~\ref{lem:nec-initial-data}, so
\begin{equation}\label{eq:nec-speed-lower-bound}
 |\dot\gamma(t)|_h\ge\frac{a}{1+CaB}>0
 \qquad(0\le t\le B).
\end{equation}
\end{proof}

\begin{Corollary}[Ricci bounds]
\label{cor:nec-flow-Ricci}
Under the hypotheses of Proposition~\ref{prop:nec-moving-flow},
for every $B>0$ and $\delta>0$, and every sufficiently small $\eps$
we have
\[
 \Ric[\check g_\eps](\dot\gamma(t),\dot\gamma(t))\ge-\delta
 \qquad(0\le t\le B)
\]
for every $\check g_\eps$-geodesic $\gamma$ with initial velocity in $K_\eps$.
\end{Corollary}

\begin{proof}
Apply Proposition~\ref{prop:nec-Ricci-compact} to the compact
set $\mathcal C_B$, and note that $\mathcal C_B$ is disjoint from the zero section by
\eqref{eq:nec-speed-lower-bound}.
\end{proof}

\subsection{Bounds on the horismos}
\label{subsec:nec-focusing}

In this subsection we study the topological properties of the horismos of $g$ and its relation
to the horismos of the approximating metrics $\check{g}_\eps$. We begin by establishing uniform
bounds on the future horismos of $\check{g}_\eps$.

\begin{Prop}[Uniform bound for the smooth future horismos]
\label{prop:nec-uniform-horismos}
Assume that $g$ is future null RT-complete. With the constant $c$ from
\eqref{eq:c} which bounds the null expansions, let
\begin{equation}\label{eq:nec-focal-constants}
 m=n-2,\qquad B_0=\frac{2m}{c}.
\end{equation}
Then for all sufficiently small $\eps$, every null geodesic from $S_\eps$
with initial velocity in $K_\eps$ that maximises the $\check g_\eps$-distance
from $S_\eps$ has affine parameter length less than $B_0$.
Moreover, there is a compact set $L\subset\M$, independent of $\eps$,
such that
\begin{equation}\label{eq:nec-uniform-horismos}
 E_{\check g_\eps}^+(S_\eps)\subset L.
\end{equation}
In particular, each of these smooth future horismos is compact.
\end{Prop}

\begin{proof}
We apply Proposition~\ref{prop:nec-moving-flow} with $B=B_0$, followed by
Corollary~\ref{cor:nec-flow-Ricci} with $\delta=\delta_0$, where
\[
 \delta_0:=\frac{3c}{4B_0}.
\]
For small $\eps$, all relevant geodesics $\gamma$ exist on $[0,B_0]$,
their lifts lie in $\mathcal C_{B_0}$, and
$ \Ric[\check g_\eps](\dot\gamma(t),\dot\gamma(t))\ge-\delta_0$
for $t\in [0,B_0]$.

Suppose that such a $\check g_\eps$-geodesic $\gamma$ were maximising from $S_\eps$ up to some $b\ge B_0$.
By \eqref{eq:nec-moving-expansions}, its initial expansion is at most $-c$, so
\eqref{eq:focal-basic-ineq}, applied to $\gamma|_{[0,B_0]}$, implies
\[
 0\le\frac{m}{B_0}+\frac{\delta_0B_0}{3}-c
   =\frac c2+\frac c4-c=-\frac c4,
\]
a contradiction.

Let $q\in E_{\check g_\eps}^+(S_\eps)\setminus S_\eps$.
Since $\check{g}_\eps$ is globally hyperbolic, there exists a maximiser from some point of
$S_\eps$ to $q$. Because $q\notin I_{\check g_\eps}^+(S_\eps)$,
this curve is a null geodesic maximising the distance from $S_\eps$, from which it emanates orthogonally. After an affine rescaling,  its initial velocity is an element of $K_\eps$. The bound on its affine parameter interval we just showed then implies that $q\in\pi(\mathcal C_{B_0})$.

Since also $S_\eps \subset \pi(\mathcal C_{B_0})$, taking $L:=\pi(\mathcal C_{B_0})$ proves \eqref{eq:nec-uniform-horismos}. Finally, again by global hyperbolicity of $\check{g}_\eps$ and compactness of $S_\eps$, $J_{\check g_\eps}^+(S_\eps)$ is closed, so $E_{\check g_\eps}^+(S_\eps) =J_{\check g_\eps}^+(S_\eps)\setminus I_{\check g_\eps}^+(S_\eps) \subset L$ is closed, hence compact as well.
\end{proof}

The following result collects the main properties of the horismos of the rough
metric $g$ itself.

\begin{Lemma}
\label{lem:nec-horismos-boundary}
The set
\[
 E_g^+(S)=J_g^+(S)\setminus I_g^+(S)
\]
is a closed achronal topological hypersurface without boundary,
contains $S$, and equals $\partial I_g^+(S)$.
\end{Lemma}

\begin{proof}
In the RT atlas, $g$ is $C^1$, so its future causal cones form
a locally Lipschitz proper cone structure
\cite[Prop.~2.4]{Min:19}.
Global hyperbolicity implies causal simplicity
\cite[Thm.~2.47]{Min:19}. Hence compactness of $S$ and
\cite[Thm.~2.37]{Min:19} imply that $J_g^+(S)$ is closed.
By \cite[Thm.~2.7]{Min:19},
\[
 \overline{I_g^+(S)}=J_g^+(S),
 \qquad
 \operatorname{int}J_g^+(S)=I_g^+(S),
\]
and therefore
\[
 E_g^+(S)=\partial I_g^+(S).
\]
This boundary is closed and, by
\cite[Prop.~2.13 and Thm.~2.19]{Min:19},
is an achronal topological hypersurface without boundary.
Finally, acausality of $S$ gives $S\subset E_g^+(S)$.
\end{proof}

\begin{Lemma}[Approximation of rough horismos points]
\label{lem:nec-inner-horismos-limit}
For every $q\in E_g^+(S)$, there are $\eps_j\to0$ and
$q_j\in E_{\check g_{\eps_j}}^+(S_{\eps_j})$ such that $q_j\to q$.
\end{Lemma}

\begin{proof}
To begin with, let $r\in I_g^+(S)$ and choose
$s\in S$ with $s\ll_g r$. Then we claim that, with
$\Phi_\eps:S\to S_\eps$ from \eqref{Phi-eps},
\begin{equation}\label{eq:nec-timelike-stability}
 \Phi_\eps(s)\ll_{\check g_\eps}r
 \quad\hbox{for all sufficiently small }\eps.
\end{equation}
To see this, first pick a relatively compact neighbourhood $W\subset \overline{W} \subset I^-_g(r)$ of $s$.
Then there exists some $\eps_0>0$ such that
\[
 p\ll_{\check g_\eps}r
 \qquad\hbox{for every }p\in W
 \hbox{ and every }0<\eps<\eps_0.
\]
Since $\Phi_\eps(s)\to s$ we may suppose that $\Phi_\eps(s)\in W$ whenever $0<\eps<\eps_0$, which
gives \eqref{eq:nec-timelike-stability}.

Next, for any $r\notin J_g^+(S)$, we claim that
\begin{equation}\label{eq:nec-causal-exclusion}
 r\notin J_{\check g_\eps}^+(S_\eps)
 \quad\hbox{for all sufficiently small }\eps.
\end{equation}
Indeed, otherwise there would be $\eps_j\to0$ and $s_j\in S_{\eps_j}$
with $s_j\le_{\check g_{\eps_j}}r$. Set $x_j:=\Phi_{\eps_j}^{-1}(s_j) \in S$. Since $\Phi_{\eps_j}\to \mathrm{id}_S$
uniformly and since we can extract a convergent subsequence of $x_j$, the corresponding subsequence $s_{j_k}$
of $s_j$ converges to some $s\in S$. Then
$s_{j_k}\le_g r$, and since $J_g^+$ is closed we conclude that $r\in J^+_g(S)$, a contradiction.

For $q\in S$, choose any sequence $\eps_j\downarrow0$ of sufficiently
small parameters. Since $S_{\eps_j}$ is acausal,
 $q_j:=\Phi_{\eps_j}(q)\in S_{\eps_j}
 \subset E^+_{\check g_{\eps_j}}(S_{\eps_j})$,
and $q_j\to q$.
For $q\in E_g^+(S)\setminus S$, choose any smooth future directed
$g$-timelike curve $\beta$, defined on some interval around $0$ and such that $q=\beta(0)$, and parameter values $a_j\downarrow0$ (cf.\ figure \ref{fig:horismos-first-entry}).
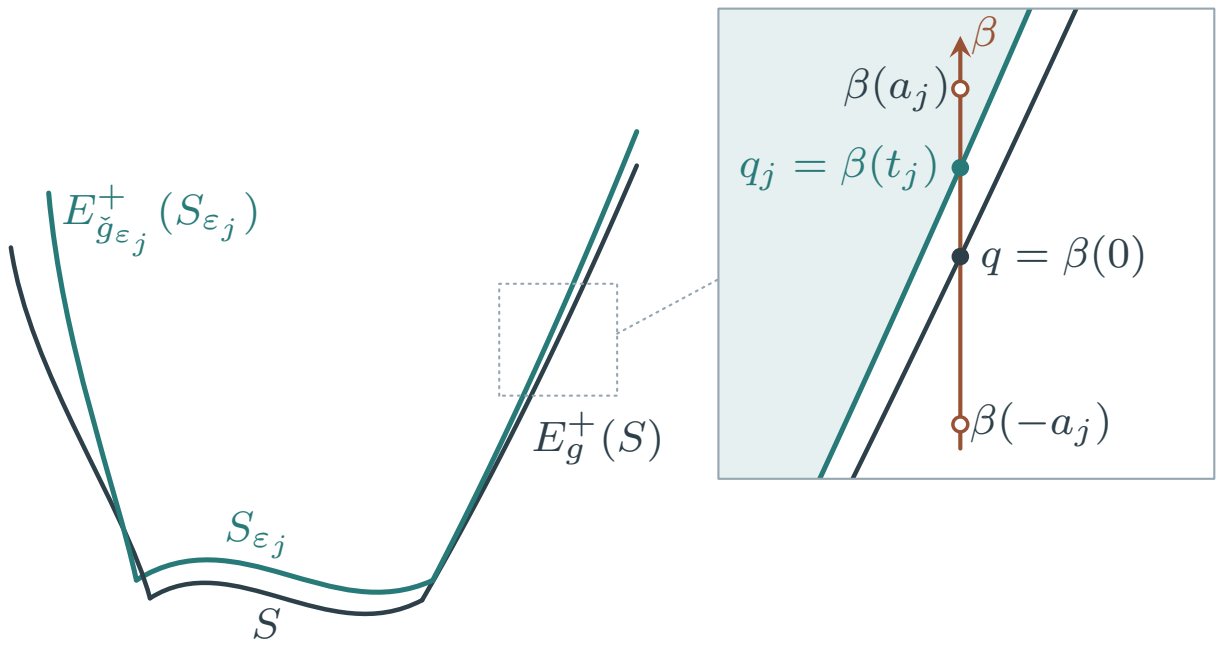
\begin{figure}[htbp]
\centering
\definecolor{hSlate}{HTML}{2D404A}
\definecolor{hTeal}{HTML}{287A79}
\definecolor{hSienna}{HTML}{975333}
\definecolor{hGuide}{HTML}{97A7B1}

\begin{tikzpicture}[
  x=1cm, y=1cm,
  font=\fontsize{8.5}{10}\selectfont,
  line cap=round, line join=round, text=hSlate,
  every node/.style={inner sep=1.6pt},
  rough/.style={draw=hSlate,line width=.85pt},
  approx/.style={draw=hTeal,line width=.95pt},
  guide/.style={draw=hGuide,line width=.4pt},
  variable=\u, samples=35,
  declare function={
    roughY(\u)=2.1*\u+.21*\u*\u;
    approxY(\u)=roughY(\u)+.14+.16*\u;
  }]

% Right branches of the two horismos, in coordinates centred at q.
\begin{scope}[shift={(3.63,1.96)}]
  \draw[rough]  plot[domain=-.89:.53] (\u,{roughY(\u)});
  \draw[approx] plot[domain=-.82:.53] (\u,{approxY(\u)});
  \coordinate (R) at (-.89,{roughY(-.89)});
  \coordinate (A) at (-.82,{approxY(-.82)});

  % Window enlarged in the detail on the right.
  \draw[guide,densely dotted] (-.38,-.35) rectangle (.40,.39);
  \draw[guide,densely dotted] (.40,.06) -- (1.07,.42);
\end{scope}

% Initial surfaces and representative left branches.
\draw[rough] (.94,.27)
  .. controls (1.49,.62) and (2.12,-.07) .. (R);
\draw[approx] (.85,.39)
  .. controls (1.53,.81) and (2.13,.08) .. (A);
\draw[rough] (.94,.27)
  .. controls (.78,.87) and (.14,1.77) .. (.02,2.59);
\draw[approx] (.85,.39)
  .. controls (.71,1.03) and (.36,1.94) .. (.27,2.95);

\node[below] at (1.71,.26) {$S$};
\node[above,text=hTeal] at (1.66,.47) {$S_{\varepsilon_j}$};
\node[right,text=hTeal] at (.29,2.77)
  {$E^+_{\check g_{\varepsilon_j}}(S_{\varepsilon_j})$};
\node[right] at (3.40,1.33) {$E_g^+(S)$};

% Enlarged detail using the same two boundary graphs.
\begin{scope}[shift={(6.30,2.53)}]
  \def\zoom{4.2}
  \begin{scope}
    \clip (-1.60,-1.47) rectangle (1.68,1.64);

    % The approximating causal future lies above its teal boundary.
    \fill[hTeal!11]
      plot[domain=-1.61:1.69] (\u,{\zoom*approxY(\u/\zoom)})
      -- (1.69,5) -- (-1.61,5) -- cycle;
    \draw[rough] plot[domain=-1.61:1.69]
      (\u,{\zoom*roughY(\u/\zoom)});
    \draw[approx] plot[domain=-1.61:1.69]
      (\u,{\zoom*approxY(\u/\zoom)});
  \end{scope}
  \draw[guide] (-1.60,-1.47) rectangle (1.68,1.64);

  % Both crossings lie on the timelike curve beta.
  \coordinate (Q)  at (0,0);
  \coordinate (Qj) at (0,{\zoom*approxY(0)});
  \draw[->,>=stealth,draw=hSienna,line width=.78pt]
    (0,-1.27) -- (0,1.46) node[right,text=hSienna] {$\beta$};

  \foreach \y in {-1.11,1.11}
    \draw[hSienna,fill=white,line width=.65pt]
      (0,\y) circle (1.4pt);
  \node[right] at (0,-1.11) {$\beta(-a_j)$};
  \node[left]  at (0, 1.11) {$\beta(a_j)$};

  \fill[hSlate] (Q) circle (1.65pt)
    node[right=2pt] {$q=\beta(0)$};
  \fill[hTeal] (Qj) circle (1.65pt)
    node[left=2pt,text=hTeal] {$q_j=\beta(t_j)$};
\end{scope}
\end{tikzpicture}

\caption{Approximation of a point $q=\beta(0)\in E_g^+(S)\setminus S$.
Along the timelike segment $\beta([-a_j,a_j])$, the first point in
$J_{\check g_{\varepsilon_j}}^+(S_{\varepsilon_j})$ is
$q_j=\beta(t_j)\in E_{\check g_{\varepsilon_j}}^+(S_{\varepsilon_j})$.
Since $|t_j|\leq a_j\to0$, we have $q_j\to q$.\\ \emph{\small TikZ code prepared with the assistance of ChatGPT.} }
\label{fig:horismos-first-entry}
\end{figure}

Then by push-up we have
\[
 \beta(-a_j)\notin J_g^+(S),\qquad
 \beta(a_j)\in I_g^+(S).
\]
By \eqref{eq:nec-timelike-stability},
\eqref{eq:nec-causal-exclusion}  we may choose $\eps_j\downarrow0$ such that
\[
\begin{gathered}
 \beta(-a_j)\notin J_{\check g_{\eps_j}}^+(S_{\eps_j}),
 \qquad
 \beta(a_j)\in I_{\check g_{\eps_j}}^+(S_{\eps_j}).
\end{gathered}
\]
Now the set
\[
 A_j:=\{t\in[-a_j,a_j]:
          \beta(t)\in J_{\check g_{\eps_j}}^+(S_{\eps_j})\}
\]
is compact and contains $a_j$, but not $-a_j$.
Let $t_j=\min A_j$. Then
$\beta(t_j)\in J_{\check g_{\eps_j}}^+(S_{\eps_j})$ and $t_j>-a_j$.
If we had $\beta(t_j)\in I_{\check g_{\eps_j}}^+(S_{\eps_j})$, then since $I_{\check g_{\eps_j}}^+(S_{\eps_j})$
is open, continuity of $\beta$ would imply the existence of some
$0<\delta<t_j+a_j$ such that
\[
 \beta(t_j-\delta)
 \in I_{\check g_{\eps_j}}^+(S_{\eps_j})
 \subset J_{\check g_{\eps_j}}^+(S_{\eps_j}).
\]
But then $t_j-\delta\in A_j$, contradicting $t_j=\min A_j$.
Consequently,
\[
 \beta(t_j)\in
 J_{\check g_{\eps_j}}^+(S_{\eps_j})
 \setminus I_{\check g_{\eps_j}}^+(S_{\eps_j}).
\] Hence
$q_j:=\beta(t_j)\in E_{\check g_{\eps_j}}^+(S_{\eps_j})$.
Finally, $|t_j|\le a_j$ implies $q_j\to q$.

\end{proof}

Finally, we shall require the following topological facts on the horismos,
formulated here for a general continuous Lorentzian metric.
\begin{Prop}
\label{prop:nec-achronal-projection}
Let $(\M,g)$ be a connected globally hyperbolic spacetime with
continuous Lorentzian metric $g$, and let $A\subset\M$ be a
nonempty compact achronal topological hypersurface without boundary.
Then $A$ is homeomorphic to every Cauchy hypersurface, and every
inextendible timelike curve meets $A$ exactly once.
In particular, all Cauchy hypersurfaces are compact.
\end{Prop}
\begin{proof}
As recalled in Section~\ref{sec:preliminaries}, the
proper cone structure defined by the future causal cones of $g$ is
globally hyperbolic.
By \cite[Thm.~2.42]{Min:19}, there are a Cauchy time function $t$,
a Cauchy hypersurface $\Sigma_0$, and a homeomorphism
\[
 \Phi=(t,P):\M\longrightarrow\mathbb{R}\times\Sigma_0
\]
such that fibres $P^{-1}(x)$ of its second component are timelike curves.
Connectedness of $\M$ implies connectedness of $\Sigma_0$.

Since $A$ is achronal, $P|_A$ is injective. Thus invariance of domain,
applied to this continuous map between the $(n-1)$-dimensional
topological manifolds $A$ and $\Sigma_0$, shows
that $P(A)$ is open in $\Sigma_0$. It is also compact and hence
closed. Since $A$ is nonempty and $\Sigma_0$ is connected,
$P(A)=\Sigma_0$. Thus the continuous bijection
$P|_A:A\to\Sigma_0$ is a homeomorphism.
By \cite[Prop.~2.22, with $k=0$]{Min:19}, every Cauchy
hypersurface of this proper cone structure is homeomorphic to
$\Sigma_0$, and hence to $A$. In particular, all Cauchy
hypersurfaces are compact.

Finally, set $u=t\circ(P|_A)^{-1}$. This is a bounded continuous
function on $\Sigma_0$, and
\begin{equation}\label{eq:A}
 A=\{\Phi^{-1}(u(x),x):x\in\Sigma_0\}.
\end{equation}
Let $\gamma$ be an inextendible future-directed timelike curve.
Since $t$ is a Cauchy time function,  $t\circ\gamma$ ranges
over all of $\mathbb{R}$. Consequently, the continuous function
\[
 t\circ\gamma-u\circ P\circ\gamma
\]
takes on both negative and positive values, so it must have a zero.
If $s_0$ is a zero and $x_0:=P(\gamma(s_0))$, then
\[
 \gamma(s_0)
 =\Phi^{-1}\bigl(t(\gamma(s_0)),x_0\bigr)
 =\Phi^{-1}\bigl(u(x_0),x_0\bigr)\in A\ \mbox{by \eqref{eq:A}.}
\]
Thus $\gamma$ intersects $A$, and by achronality
of $A$ this intersection is unique.
\end{proof}

\section{The Penrose theorem}
\label{sec:penrose-proof}

Based on the approximation, focusing, and compactness results of Section~\ref{sec:nec-approximation} we are now in a position to state and prove the Penrose singularity theorem.

\begin{Thm}[Penrose singularity theorem]
\label{thm:main-penrose}
Let $(\M,g)$ be a connected globally hyperbolic spacetime of
dimension $n\ge3$, with
\[
 g\in W^{1,p}_{\loc},\qquad
 \Riem[g]\in L^p_{\loc},\qquad 2n<p<\infty.
\]
Assume the null energy condition (Definition~\ref{Def_NEC}).
Let $S\subset\M$ be a nonempty compact smooth spacelike acausal
embedded submanifold of codimension two without boundary.
Suppose that $S$ is cooriented in a smooth spacelike Cauchy
hypersurface $\Sigma$ and is future trapped (Definition~\ref{Def_CTS_smeared}).

If $(\M,g)$ has a noncompact Cauchy hypersurface, then it is
future null RT-incomplete, i.e., there is a maximal affinely parametrised
future-directed null RT-geo\-de\-sic whose parameter interval is bounded from above.
\end{Thm}

\begin{proof}
Suppose, to the contrary, that every maximal future-directed null
RT-geodesic is future complete.

Applying the RT-regularisation of Theorem \ref{Thm_smoothing_preliminaries} we obtain a smooth atlas $\A'$, $W^{2,p}_{\loc}$-compatible with the original atlas $\A$, in which
\[
 g\in W^{2,p}_{\A',\loc}\subset C^{1,\alpha}_{\A',\loc},
 \qquad \alpha=1-\frac np>\frac12.
\]

The scalar functions $T,\widetilde f$ defining the trapped condition are in $W^{2,p}_{\loc}$, and hence in $C^{1,\alpha}_{\loc}$, so by Proposition~\ref{prop:rough-expansion-RT-invariance} condition \eqref{eq:rough-trapped-bound} is preserved.
As observed in the discussion following Definition~\ref{Def_NEC},
RT-regularisation also preserves the null energy condition.
Choosing $c>0$ and restricting the underlying neighbourhood as was done at the beginning of
Section~\ref{sec:nec-approximation}, all the standing assumptions
of that section therefore are in place.

The surface $S$ is $C^{1,\alpha}$ in the atlas $\A'$, and
as in Proposition~\ref{prop:nec-moving-surfaces} we denote
its smooth approximations by $S_\eps$.
Setting $E=E_g^+(S)$, Lemma~\ref{lem:nec-horismos-boundary} shows that
$E$ is nonempty, closed, achronal, contains $S$, and is a topological
hypersurface without boundary. It therefore suffices to establish that
$E$ is relatively compact.

By Proposition~\ref{prop:nec-uniform-horismos}, using our starting assumption of future null RT-completeness,  there exists a compact set
$L\subset\M$ and some $\eps_0>0$ such that
\[
 E_{\check g_\eps}^+(S_\eps)\subset L
 \qquad(0<\eps<\eps_0).
\]
For any $q\in E$, Lemma~\ref{lem:nec-inner-horismos-limit} gives
$\eps_j\downarrow0$ and
$q_j\in E_{\check g_{\eps_j}}^+(S_{\eps_j})$ with $q_j\to q$.
For all sufficiently large $j$, we have $q_j\in L$,
so $q\in L$. Consequently, $E\subset L$, and compactness follows.

We can now apply Proposition~\ref{prop:nec-achronal-projection}
to $A=E$ to conclude that $E$ is homeomorphic to every Cauchy hypersurface
of $(\M,g)$. This is a contradiction to our assumption that
$(\M,g)$ has a noncompact Cauchy hypersurface.

Hence at least one maximal future-directed null RT-geodesic
has an affine parameter interval that is bounded from above.
\end{proof}

Note that one can even relax the smoothness assumption on $S$ in Theorem \ref{thm:main-penrose}, by assuming $S$ is a level set $S=\tilde{f}^{-1}(0) \cap T^{-1}(0)$ for $\tilde{f}, T \in W^{2,p}$, $p>2n$.
Furthermore,  the noncompactness assumption was used only in the last step of the proof leading to the topological contradiction. We next give a related statement without this assumption.

\begin{Thm}[Compact horismos under future null completeness]
\label{thm:main-compact-horismos}
Assume all the hypotheses of Theorem~\ref{thm:main-penrose}
except the existence of a noncompact Cauchy hypersurface.
If $(\M,g)$ is future null RT-complete, then:
\begin{enumerate}[(i)]
\item The future horismos, $E_g^+(S) := J_g^+(S)\setminus I_g^+(S)$, satisfies
\begin{equation}\label{eq:main-horismos-boundaries}
 E_g^+(S) 
        =\partial I_g^+(S)=\partial J_g^+(S)
\end{equation}
and is a compact achronal topological hypersurface without
boundary, containing $S$.
\item The set $E_g^+(S)$ is homeomorphic to every Cauchy hypersurface
of $(\M,g)$. In particular, every Cauchy hypersurface is compact.
\item Every inextendible timelike curve meets $E_g^+(S)$ exactly once,
and every inextendible causal curve meets it at least once.
\end{enumerate}
\end{Thm}

\begin{proof}
Again set $E=E_g^+(S)$. The proof of Theorem~\ref{thm:main-penrose} establishes compactness of $E$. Lemma~\ref{lem:nec-horismos-boundary} shows that $E$ is achronal, contains $S$, is a topological hypersurface without boundary, and satisfies $E=\partial I_g^+(S)$.
Its proof also shows that $J_g^+(S)$ is closed and that
$\operatorname{int}J_g^+(S)=I_g^+(S)$. Consequently,
\[
 \partial J_g^+(S)
 =J_g^+(S)\setminus\operatorname{int}J_g^+(S)
 =J_g^+(S)\setminus I_g^+(S)
 =E,
\]
giving (i).
Proposition~\ref{prop:nec-achronal-projection}, applied to $A=E$,
proves (ii) and the timelike assertion of (iii).

To prove the assertion about causal curves, we use the homeomorphism
\[
 \Phi=(t,P):\M\longrightarrow\mathbb{R}\times\Sigma_0
\]
introduced in the proof of Proposition~\ref{prop:nec-achronal-projection}, where $t$ is a Cauchy time function. In that proof it was shown that
$P|_E:E\to\Sigma_0$ is a homeomorphism, and that the function
\[
 u:=t\circ(P|_E)^{-1}:\Sigma_0\longrightarrow\mathbb{R}
\]
is continuous and satisfies $E=\{\Phi^{-1}(u(x),x):x\in\Sigma_0\}$.
Since $\Sigma_0$ is compact, $u$ is bounded and the same intermediate value argument as in the proof of Proposition~\ref{prop:nec-achronal-projection} applies to any inextendible causal curve $\gamma$. That is, since $t$ is a Cauchy time function, $t\circ\gamma$ again ranges over all of $\mathbb{R}$, and thus $\gamma$ meets $E$ at least once. This completes
the proof of (iii).
\end{proof}

\begin{Remark}
\label{rem:main-Cauchy-convention}
The distinction noted in Remark~\ref{rem:smooth-penrose-comparison} applies here: O'Neill's definition \cite{ONe:83} requires exactly one intersection with every inextendible timelike curve.
Thus conclusion (iii) makes $E_g^+(S)$ a Cauchy hypersurface
in his sense, giving the counterpart of \cite[Thm.~14.61]{ONe:83} (cf.~also \cite[Thm.~3.3]{KSV:15}).

Our convention requires exactly one intersection with every
inextendible causal curve. Although (iii) guarantees existence
of such intersections, achronality does not ensure their
uniqueness, since an achronal hypersurface may contain
nontrivial null segments.
Under the hypotheses of Theorem~\ref{thm:main-compact-horismos},
including future null RT-completeness, the horismos is therefore
a Cauchy hypersurface in our sense if and only if it is acausal.
Indeed, acausality gives uniqueness of the causal intersections
whose existence was proved in (iii), and every Cauchy hypersurface
in our sense is acausal.
\end{Remark}

The causal intersection assertion also yields the following
counterpart of Corollary~B to O'Neill's
Theorem~14.61 \cite{ONe:83} (cf.~also the corresponding
consequence of \cite[Thm.~3.3]{KSV:15}).

\begin{Corollary}
\label{cor:main-avoiding-horismos}
Assume all the hypotheses of Theorem~\ref{thm:main-penrose}
except the existence of a noncompact Cauchy hypersurface.
If some inextendible causal curve is disjoint from $E_g^+(S)$,
then $(\M,g)$ is future null RT-incomplete.
\end{Corollary}

\begin{proof}
Future null RT-completeness would give
Theorem~\ref{thm:main-compact-horismos}(iii), contradicting the
existence of the stated curve.
\end{proof}

The following refinement of the proof of Theorem~\ref{thm:main-penrose} shows the
existence of
an incomplete generator of $E_g^+(S)$ together with a bound on its affine
length. For smooth data this follows
from \cite[Cor.~2.8 and the proof of Prop.~2.9]{FK:20},
cf.\ also the proof of \cite[Thm.~5.2]{FG:11}.

\begin{Corollary}\label{cor:main-incomplete-generator}
Assume all the hypotheses of Theorem~\ref{thm:main-penrose}
except the existence of a noncompact Cauchy hypersurface.
Fix defining data $(T,\widetilde f)$ and $\kappa>0$ such that
$\Theta^\pm_{g,T,\widetilde f}\le-\kappa$ almost everywhere on a
spacetime neighbourhood of $S$. If $E_g^+(S)$ is noncompact,
there exists an affinely parametrised future-directed and future inextendible null
RT-geodesic $\gamma:[0,b)\to\M$ with
$x:=\gamma(0)\in S$ and
\[
 \dot\gamma(0)\in\{L^+(x),L^-(x)\},\qquad
 \gamma([0,b))\subset E_g^+(S),\qquad
 0<b\le\frac{n-2}{\kappa}.
\]
In particular, this holds if $(\M,g)$ has a noncompact Cauchy
hypersurface.
\end{Corollary}

\begin{proof}
We work in the RT atlas as in the proof of
Theorem~\ref{thm:main-penrose}. By
Proposition~\ref{prop:rough-expansion-RT-invariance} the bound
$-\kappa$ remains unchanged. Choose a compact exhaustion $(D_j)$
of $\M$ with $S_\eps\subset D_1$ for small $\eps$
(Proposition~\ref{prop:nec-moving-surfaces}).
Since $E:=E_g^+(S)$ is closed by Lemma~\ref{lem:nec-horismos-boundary}
and noncompact by assumption, we may choose $p_j\in E\setminus D_j$
for every $j$.
By Lemma~\ref{lem:nec-inner-horismos-limit}, each $p_j$ can be
approximated by points of
$E^+_{\check g_\eps}(S_\eps)$ along a sequence $\eps\to0$.
Since $\M\setminus D_j$ is an open neighbourhood of $p_j$,
we may inductively choose  $\eps_j\downarrow0$ and
\[
 q_j\in E^+_{\check g_{\eps_j}}(S_{\eps_j})\setminus D_j.
\]
In particular, the sequence $(q_j)$ leaves every compact
subset of $\M$.

As in the last part of the proof of
Proposition~\ref{prop:nec-uniform-horismos}, join $S_{\eps_j}$ to
$q_j$ by a maximising $\check g_{\eps_j}$-null geodesic
$\gamma_j:[0,a_j]\to\M$ with $\dot\gamma_j(0)\in K_{\eps_j}$.
By Lemma~\ref{lem:nec-initial-data} we may suppose that
$\dot\gamma_j(0)\to v\in K_0$. We then extend the $\gamma_j$ maximally.
Since $\check g_{\eps_j}\to g$ in $C^1_{\loc}$, we can apply
Hartman's theorem as in the proof of
Lemma~\ref{lem:nec-geodesic-escape}. Then, up to extracting a further subsequence,
$\dot\gamma_j\to\dot\gamma$ in $T\M$ uniformly on compact subintervals
of $[0,b)$, where $\gamma$ is a future-directed and future inextendible
null RT-geodesic with $\dot\gamma(0)=v$ and $b\in(0,\infty]$.

Fix $0<t<b$. Since the Christoffel symbols are continuous in
the RT atlas, the parallel transport equation along $\gamma$
is a linear ODE with continuous coefficients. It is therefore uniquely
solvable, so  $\dot\gamma(0)\ne0$ implies $\dot\gamma(s)\ne0$ for all $s\in[0,t]$.
Consequently, the compact set $\dot\gamma([0,t])$ possesses a compact
neighbourhood $\mathcal K\subset T\M$ disjoint from the zero section.
For large $j$ we have $\dot\gamma_j([0,t])\subset\mathcal K$ and
$q_j\notin\pi(\mathcal K)$. Hence $a_j>t$ and $\gamma_j|_{[0,t]}$
still maximises the distance from $S_{\eps_j}$.
Suppose that $s\ll_g\gamma(t)$ for some $s\in S$ and choose a
smooth future-directed $g$-timelike curve $\beta:[0,1]\to\M$
from $s$ to $\gamma(t)$. With $\Phi_\eps:S\to S_\eps$ from
Proposition~\ref{prop:nec-moving-surfaces}, we have
\[
 \Phi_{\eps_j}(s)\to s,\qquad \gamma_j(t)\to\gamma(t).
\]
Hence, by modifying $\beta$ in coordinate neighbourhoods of its
endpoints using smooth cutoff functions, we obtain smooth curves
$\beta_j$ from $\Phi_{\eps_j}(s)$ to $\gamma_j(t)$ with
$\beta_j\to\beta$ in $C^1$. Since $\check g_{\eps_j}\to g$
locally uniformly, the $\beta_j$ are future-directed
$\check g_{\eps_j}$-timelike for large $j$. But then
$\gamma_j(t)\in I^+_{\check g_{\eps_j}}(S_{\eps_j})$,
a contradiction. Consequently, $\gamma(t)\in E$.

We can now sharpen \eqref{eq:nec-moving-expansions}. Indeed,
using $-\kappa$ in place of $-2c$ in the first inequality of
\eqref{eq:mc-smoothed-trapping-bound}, we obtain from
\eqref{eq:mc-main-estimate}, uniformly on $S_\eps$,
\[
 \theta_{L_\eps^\pm}\le
 -\kappa(1\star_\M\rho_\eps)+O(\eps^{1-2n/p})=-\kappa+o(1).
\]
For every $\delta>0$, Proposition~\ref{prop:nec-Ricci-compact}
applied to $\mathcal K$ and \eqref{eq:focal-basic-ineq} applied
to $\gamma_j|_{[0,t]}$ therefore yield, for all sufficiently
large $j$,
\[
 0\le\frac{n-2}{t}+\frac{\delta t}{3}-\kappa+o(1).
\]
Letting first $j\to\infty$ and then $\delta\downarrow0$ gives
$t\le(n-2)/\kappa$ for every $0<t<b$, as claimed. Finally, suppose that $(M,g)$ has a noncompact Cauchy hypersurface. Then if $E$ were compact, Lemma~\ref{lem:nec-horismos-boundary}
would allow us to apply Proposition~\ref{prop:nec-achronal-projection}
to $A=E$, implying that every Cauchy hypersurface is compact, a
contradiction.
\end{proof}

Finally, observe that Theorem~\ref{thm:smooth-penrose-summary} is
precisely the smooth special case of our main results,
Theorems~\ref{thm:main-penrose} and~\ref{thm:main-compact-horismos}, cf.\ also the discussion of the hypotheses in Remark~\ref{rem:smooth-penrose-comparison}.
Indeed, smooth metrics satisfy the local Sobolev and curvature bounds
for every finite $p>2n$, the null energy condition reduces to the
classical one by the discussion following Definition~\ref{Def_NEC}, and, for smooth
defining data, classical trappedness is equivalent to our smeared-out condition by Proposition~\ref{prop:rough-classical-trapped-equivalence}.
Moreover, RT-geodesics agree with classical geodesics in the smooth
setting (Lemma~\ref{Lem:reg-RT-geos}), so the respective completeness
notions agree as well.

\appendix
\section{Removing the coorientation assumption}
\label{app:coorientation}

In the main text we assumed that the surface $S$ has a coorientation in the spacelike Cauchy hypersurface $\Sigma$, i.e.\ it is two-sided. This allows us to use a single defining function near $S$ and to label the two future null expansions globally there. The goal of this appendix is to concisely summarize the steps required to prove the Penrose theorem without imposing this topological assumption.

To remove the coorientation assumption, we replace the scalar defining function $\tilde{f}$ of $S$ by local scalar functions that only differ by a change of sign. Such a sign reverses the normal to $S$ within $\Sigma$ and hence interchanges the two future null normals. We then pass to a two-sheeted spacetime cover in which the full inverse image of $S$ is cooriented in the lifted Cauchy hypersurface. We can therefore apply the results of the main text on each connected component of the cover, and show that
their conclusions descend back to $\M$.

Throughout this appendix, let $(\M,g)$ be a connected globally hyperbolic spacetime that satisfies the regularity and null energy hypotheses of Theorem~\ref{thm:main-penrose}. The surface $S$ is nonempty, compact, smooth, spacelike, acausal, embedded, and of codimension two, without boundary, but now no coorientation assumption is imposed on $S$.
By Lemma~\ref{lem:rough-Cauchy-through-S} (whose proof does not use coorientation), there exists a smooth spacelike Cauchy hypersurface $\Sigma=T^{-1}(0)$ containing $S$.

\subsection{Local defining functions $\tilde{f}$ of $S$}

Choose an auxiliary smooth Riemannian metric $h_\Sigma$ on $\Sigma$, and let
$NS$ denote the resulting normal line bundle of $S$ in $\Sigma$.
For some $\eta>0$, we introduce a tubular map as the diffeomorphism
\begin{equation}
     \kappa:\{(x,v)\in NS:|v|<\eta\}\longrightarrow V\subset\Sigma,
\end{equation}
where $\kappa(x,v)=\exp_x^{h_\Sigma}(v)$ and where $|v|$ is taken with respect to $h_\Sigma$. This tubular neighbourhood exists because $S$ is compact, see \cite[Thm.~5.25]{Lee:IRM18}.

Choose finitely many open sets $O_i \subset S$ covering $S$, each of them with an associated smooth unit normal field $n_i$ in $NS$. Define
\begin{equation}
     V_i=\kappa(\{(x,v):x\in O_i,\ |v|<\eta\}).
\end{equation}
On $V_i$ we introduce a smooth function $f_i$ by
\begin{equation}
    f_i(\kappa(x,s n_i(x)))=s.
\end{equation}
Then $f_i^{-1}(0)=S\cap V_i$ and $df_i\ne0$. At points on the overlaps $O_i\cap O_j$ we have for the unit vectors $n_j=\epsilon_{ij}n_i$, where $\epsilon_{ij}\in\{1,-1\}$ is locally constant. Consequently
\begin{equation}\label{eq:app-sign-transitions}
 f_i=\epsilon_{ij}f_j,\qquad
 \epsilon_{ij}\epsilon_{jk}=\epsilon_{ik},
\end{equation}
i.e., the $\epsilon_{ij}$ form a cocycle.  This cocycle defines a Euclidean line bundle $\lambda_\Sigma\to V$. For local unit frames $e_i$, we impose $e_j=\epsilon_{ij}e_i$. Then
\begin{equation}
    s_\Sigma|_{V_i}:=f_i e_i
\end{equation}
is a well-defined smooth section, whose zero set is exactly $S$. At a point of $S$, its vertical differential maps the normal line of $S$ in $\Sigma$ isomorphically onto the fibre of $\lambda_\Sigma$. We can define a flat connection through the $\epsilon_{ij}$, with respect to which the frames $e_i$ are parallel.

Next we extend the local functions using one common timelike flow. Similar to Lemma \ref{lem:rough-defining-neighbourhood}, this flow can be chosen to give a global product parametrisation
\begin{equation}\label{eq:app-temporal-product}
 \Xi:\R\times\Sigma\longrightarrow\M,\qquad
 \Xi(0,x)=x,\qquad T(\Xi(t,x))=t.
\end{equation}
We write $\Xi^{-1}=(T,P)$, with $P$ as in the proof of Proposition \ref{prop:nec-achronal-projection}.    
Thus $\Xi$ is a diffeomorphism, smooth in the original atlas. To justify this, choose a smooth future timelike field $Y$ and a complete smooth Riemannian metric $h_0$ on $\M$. Then $Z:=Y/(1+|Y|_{h_0})$ is as a smooth, nowhere zero future timelike field.
Indeed, $Z$ is complete since $|Z|_{h_0}<1$, so that on any
bounded time interval its integral curves remain in a closed (hence,
by Hopf-Rinow, compact)
$h_0$-ball.
Thus, if a maximal integral curve had a finite endpoint of its
domain, the continuation theorem for ODEs would imply that it
could be extended beyond that endpoint, contradicting maximality.
The integral curves of $Z$ have no endpoints, hence are inextendible timelike curves. Since $T$ is a Cauchy temporal function, every integral curve therefore meets every level of $T$ exactly once. Reparametrising each flow line by its $T$ value gives \eqref{eq:app-temporal-product}. Smoothness follows from the implicit function theorem and $dT(Z)>0$.

We now extend this construction to a spacetime neighbourhood. Choose $\tau>0$,
\begin{equation}
    \U=\Xi((-\tau,\tau)\times V),\qquad
 U_i=\Xi((-\tau,\tau)\times V_i),\qquad
 \widetilde f_i=f_i\circ P,
\end{equation}
where $\widetilde{f}_i$ is obtained by the construction in Lemma \ref{lem:rough-defining-neighbourhood} restricted to $U_i$.
We choose $\overline\U$ to be compact. The differentials $dT,d\widetilde f_i$ are linearly independent everywhere on $U_i$, and
\begin{equation}
     \widetilde f_i=\epsilon_{ij}\widetilde f_j
 \quad\hbox{on }U_i\cap U_j,
\end{equation}
where the signs are pulled back by $P$ from $S$ in the tubular construction. In other words, the functions $\widetilde f_i$ are the components of the section $s=P^*s_\Sigma$ of $\lambda=P^*\lambda_\Sigma$.
Moreover, the pair $(T,s)$ has zero set $S$.

We now use this cocycle condition to define the change of local coorientation on the smeared-out null expansions.

\begin{Lemma}
\label{lem:app-expansion-signs}
Let $\Theta_i^\pm=\Theta^\pm_{g,T,\widetilde f_i}$ be the local
smeared-out expansions of Definition~\ref{Def_expansion_smeared}.
They belong to $L^p_{\loc}$ and satisfy, almost everywhere on overlaps,
\begin{equation}\label{eq:app-expansion-swap}
 (\Theta_i^+,\Theta_i^-)=
 \begin{cases}
  (\Theta_j^+,\Theta_j^-),&\epsilon_{ij}=1,\\
  (\Theta_j^-,\Theta_j^+),&\epsilon_{ij}=-1.
 \end{cases}
\end{equation}
In particular, $\max\{\Theta_i^+,\Theta_i^-\}$ is a well-defined $L^p_{\loc}$ function on $\U$.
\end{Lemma}

\begin{proof}
The regularity of the expansions is obtained from
Lemma~\ref{lem:rough-normal-data} and
Proposition~\ref{prop:rough-expansions-well-defined}.
The future unit normal $\nu$ determined by $T$ is the same in all local descriptions. Following  the definitions in \eqref{eq:r-m-smooth}, we set
\begin{equation}
    \widehat m_i=\operatorname{grad}_g\widetilde f_i
       +g(\operatorname{grad}_g\widetilde f_i,\nu)\nu,
 \qquad r_i=\sqrt{g(\widehat m_i,\widehat m_i)},\qquad
 \mathfrak m_i=r_i^{-1}\widehat m_i.
\end{equation}
Since $\epsilon_{ij}$ is locally constant,
\[
 \widehat m_i=\epsilon_{ij}\widehat m_j,\qquad
 r_i=r_j,\qquad
 \mathfrak m_i=\epsilon_{ij}\mathfrak m_j.
\]
Thus $L_i^\pm=\nu\pm\mathfrak m_i$ either agree with
$L_j^\pm$ or exchange the two signs.
The tangential projector
$g^{-1}+\nu\otimes\nu-\mathfrak m_i\otimes\mathfrak m_i$
remains unchanged. Taking the weak covariant derivative and contracting
as in \eqref{expansion_smeared} proves
\eqref{eq:app-expansion-swap}.
\end{proof}

Note that, for a smooth surface, Galloway and Ling \cite[Section 2]{GalLing:18} already express the two past null expansions in terms of a local unit normal.
We can now introduce a local version of the closed trapped surface of Definition \ref{Def_CTS_smeared}:

\begin{Def}[Future trappedness without coorientation]
\label{def:app-local-trapped}
A surface $S$, without a chosen coorientation,  is future trapped if there are $\Theta_i^\pm$ as above and an open neighbourhood $\Omega\Subset \U$ of $S$ such that for every $i$
\begin{equation}\label{eq:app-local-trapped}
 \esssup_{\Omega\cap U_i}\Theta_i^+<0,
 \qquad
 \esssup_{\Omega\cap U_i}\Theta_i^-<0.
\end{equation}
\end{Def}

By Lemma~\ref{lem:app-expansion-signs}, this condition is independent of the local unit frames and of the labelling of the two null directions.

\subsection{Coorientation via a spacetime cover}

\begin{Lemma}
\label{lem:app-coorienting-cover}
There is a smooth two-sheeted covering
$\pi:\widehat\M\to\M$ such that
$\widehat S=\pi^{-1}(S)$ is compact and cooriented in
$\widehat\Sigma=\pi^{-1}(\Sigma)$.
Moreover, in an ambient neighbourhood of $\widehat S$ there exists a single smooth
defining function $\widehat f$ whose local expressions are
$\pm\widetilde f_i\circ\pi$,
and such that
\begin{equation}
    \widehat S=\{\widehat T=0,\widehat f=0\},
 \qquad \widehat T:=T\circ\pi,
\end{equation}
where $d\widehat T$ and $d\widehat f$ are locally linearly independent.
\end{Lemma}

\begin{proof}
To construct a covering of the whole spacetime, we first need to extend the line bundle $\lambda_\Sigma$ defined in $V$ to the whole $\Sigma$. The section $s_\Sigma$ vanishes exactly on $S$, so on $V\setminus S$
\begin{equation}
    e_{\rm out}:=\frac{s_\Sigma}{|s_\Sigma|}
\end{equation}
is a smooth unit frame.
Glue $\lambda_\Sigma\to V$ to the trivial Euclidean line bundle
over $\Sigma\setminus S$, identifying its constant unit frame
with $e_{\rm out}$ on the overlap.
In the frame $e_i$, this gluing map is multiplication by
$f_i/|f_i|\in\{1,-1\}$, so locally it is a constant sign.
This constructs a smooth Euclidean line bundle
$\Lambda_\Sigma\to\Sigma$, extending $\lambda_\Sigma$ to $\Sigma$.

The unit sphere bundle
\begin{equation}
    \widehat\Sigma
   :=\{(x,e):x\in\Sigma,\ e\in(\Lambda_\Sigma)_x,\ |e|=1\}
\end{equation}
is a smooth two-sheeted cover of $\Sigma$, with projection
$\pi_\Sigma(x,e)=x$.
We let $\widehat\M:=\R\times\widehat\Sigma$ and use
\eqref{eq:app-temporal-product} to define
\begin{equation}
    \pi(t,(x,e)):=\Xi(t,x).
\end{equation}
This gives a smooth two-sheeted cover of $\M$ (which may be disconnected). We identify $\widehat\Sigma$ with $\{0\}\times\widehat\Sigma$, the inverse image of $\Sigma$ in $\widehat\M$.

On $\pi^{-1}(\U)$ define
\begin{equation}\label{eq:app-lifted-defining-function}
 \widehat f(t,(x,e))
   :=\langle s_\Sigma(x),e\rangle_{\Lambda_\Sigma},
 \qquad \widehat T:=T\circ\pi.
\end{equation}
Then locally $e=\delta e_i(x)$ with a constant sign $\delta\in\{1,-1\}$,
and hence $\widehat f=\delta\widetilde f_i\circ\pi$.
It follows that
\begin{equation}
    \widehat S=\{\widehat T=0,\ \widehat f=0\}
 \quad\hbox{in }\pi^{-1}(\U),
 \qquad
 d(\widehat f|_{\widehat\Sigma})\ne0
 \quad\hbox{along }\widehat S.
\end{equation}

This differential provides the required coorientation.
Being a finite-sheeted covering, it is proper.
Thus, since $S$ is compact, $\widehat S$ is compact.
\end{proof}

\begin{figure}[htbp]
\centering
\begingroup
% Size controls. Labels receive this additional scaling before resizing.
\def\LCWidth{1}
\def\LCLabels{1.05}
% Orthographic view: elevation, and azimuth of the screen x-axis.
% The fold construction below is intended for views near these defaults.
\def\LCElev{28}
\def\LCAzim{-65}
\def\LCMobR{2.10}
\def\LCCylR{2.04}
\def\LCEta{.66}
% Position and shape controls. All distances are in picture units.
\def\LCTitleY{7.37}
\def\LCGlobalTop{5.44}
\def\LCGlobalBase{1.65}
\def\LCLocalX{6.39}
\def\LCLocalMid{3.45}
\def\LCLocalGap{2.25}
\def\LCLocalBend{.045}
\def\LCLocalSlope{18}
\def\LCLocalHalfWidth{1.17}
\def\LCTubeHalfWidth{.79}

\definecolor{lcInk}{HTML}{30454F}
\definecolor{lcEdge}{HTML}{8095A3}
\definecolor{lcBlue}{HTML}{EAF1F5}
\definecolor{lcTube}{HTML}{DCE9EB}
\definecolor{lcTeal}{HTML}{287A79}
\definecolor{lcSienna}{HTML}{99563C}
\definecolor{lcPlus}{HTML}{D8EBE8}
\definecolor{lcMinus}{HTML}{F1E3D9}
\definecolor{lcChart}{HTML}{566F85}

\resizebox{\LCWidth\linewidth}{!}{%
\begin{tikzpicture}[
  x=1cm,y=1cm,>=stealth,
  font=\fontsize{9}{10.6}\selectfont,text=lcInk,
  line join=round,line cap=round,
  every node/.style={inner sep=1.35pt,scale=\LCLabels},
  lc title/.style={font=\fontsize{10}{12}\selectfont\bfseries},
  lc edge/.style={draw=lcEdge,line width=.49pt},
  lc guide/.style={draw=lcEdge!48,line width=.31pt},
  lc rim/.style={draw=lcEdge!76!lcInk,line width=.52pt},
  lc trace/.style={draw=lcSienna!78!lcEdge,line width=.49pt,
      dash pattern=on 2pt off 1.45pt},
  lc base core/.style={draw=lcInk,line width=.94pt},
  lc lift core/.style={draw=lcTeal,line width=1.02pt},
  lc normal/.style={->,draw=lcSienna,line width=.81pt,shorten <=1pt},
  lc proj/.style={->,draw=lcEdge!88,line width=.55pt,
      dash pattern=on 2.6pt off 1.6pt,shorten <=2.5pt,shorten >=2.1pt},
  lc lead/.style={draw=lcEdge,line width=.39pt},
  lc chart i/.style={draw=lcChart!77,line width=.44pt},
  lc chart j/.style={draw=lcTeal!77!lcEdge,line width=.47pt,
      dash pattern=on 2pt off 1.35pt},
  lc formula/.style={font=\fontsize{8}{9.8}\selectfont},
  variable=\LCt, samples=45,
  declare function={
    lcmy(\t,\s)=(\LCMobR+\s*cos(\t/2))*sin(\t-\LCAzim);
    lcmx(\t,\s)=(\LCMobR+\s*cos(\t/2))*cos(\t-\LCAzim);
    lcmz(\t,\s)=sin(\LCElev)*lcmy(\t,\s)
                     +cos(\LCElev)*\s*sin(\t/2);
    lccx(\a)=\LCCylR*cos(\a);
    lccz(\a,\s)=sin(\LCElev)*\LCCylR*sin(\a)+cos(\LCElev)*\s;
    lclx(\u,\s)=cos(\LCLocalSlope)*\u+sin(\LCLocalSlope)*\s;
    lclz(\u,\s)=sin(\LCElev)*(-sin(\LCLocalSlope)*\u
              +cos(\LCLocalSlope)*\s)
              +cos(\LCElev)*(\LCLocalBend*\u*\u+.11*sin(53*\u));
  }]

% Projected samples of M(theta,s) and C(theta,s).
% TikZ angles are in degrees. For C use a = theta/2 - azimuth.
\def\LCMArc#1#2#3{plot[domain=#1:#2] ({lcmx(\LCt,#3)},{lcmz(\LCt,#3)})}
\def\LCCArc#1#2#3{plot[domain=#1:#2] ({lccx(\LCt)},{lccz(\LCt,#3)})}
\def\LCLArc#1#2#3{plot[domain=#1:#2,samples=29] ({lclx(\LCt,#3)},{lclz(\LCt,#3)})}

% TikZ distinguishes a new plot from a continuation after --.
\def\LCMJoin#1#2#3{-- plot[domain=#1:#2] ({lcmx(\LCt,#3)},{lcmz(\LCt,#3)})}
\def\LCCJoin#1#2#3{-- plot[domain=#1:#2] ({lccx(\LCt)},{lccz(\LCt,#3)})}
\def\LCLJoin#1#2#3{-- plot[domain=#1:#2,samples=29] ({lclx(\LCt,#3)},{lclz(\LCt,#3)})}

% ----------------------- (a) Global geometry -----------------------
\node[lc title] at (0,\LCTitleY) {(a) Global geometry};

\begin{scope}[shift={(0,\LCGlobalTop)}]
  % A cylindrical half-band, bounded at transverse heights s1 and s2.
  \def\LCCFace#1#2#3#4{%
    \LCCArc{#1}{#2}{#3} \LCCJoin{#2}{#1}{#4} -- cycle}
  \def\LCCRearCore{\LCCArc{0}{180}{0}}
  % Rear face first, then front face, with different tints for s>0/s<0.
  \path[fill=lcPlus!48]  \LCCFace{0}{180}{0}{\LCEta};
  \path[fill=lcMinus!54] \LCCFace{0}{180}{-\LCEta}{0};
  \path[fill=lcPlus]     \LCCFace{180}{360}{0}{\LCEta};
  \path[fill=lcMinus]    \LCCFace{180}{360}{-\LCEta}{0};
  % Clip the visible rear curves against the front, then show only
  % the occluded part of the rear core as a faint dashed continuation.
  \begin{scope}[even odd rule]
    \clip (-3,-2) rectangle (3,2)
      \LCCFace{180}{360}{-\LCEta}{\LCEta};
    \foreach \s in {-\LCEta,\LCEta}
      \draw[lcEdge!88,line width=.43pt] \LCCArc{0}{180}{\s};
    \draw[lc guide] \LCCArc{0}{180}{.32};
    \foreach \a in {28,53,78,103,128,153}
      \draw[lc guide] ({lccx(\a)},{lccz(\a,-\LCEta)}) -- ({lccx(\a)},{lccz(\a,\LCEta)});
    \draw[lc lift core,lcTeal!76] \LCCRearCore;
  \end{scope}
  \begin{scope}
    \clip \LCCFace{180}{360}{-\LCEta}{\LCEta};
    \draw[lcTeal!48!white,line width=.57pt,densely dashed] \LCCRearCore;
  \end{scope}
  \foreach \s in {-\LCEta,\LCEta}
    \draw[lc edge] \LCCArc{180}{360}{\s};
  \foreach \a in {0,180}
    \draw[lc edge] ({lccx(\a)},{lccz(\a,-\LCEta)}) -- ({lccx(\a)},{lccz(\a,\LCEta)});
  \foreach \a in {203,229,255,281,307,333}
    \draw[lc guide] ({lccx(\a)},{lccz(\a,-\LCEta)}) -- ({lccx(\a)},{lccz(\a,\LCEta)});
  \draw[lc lift core] \LCCArc{180}{360}{0};
  \foreach \a in {220,250,278}
    \draw[lc normal] ({lccx(\a)},{lccz(\a,0)}) -- ({lccx(\a)},{lccz(\a,.44)});

  % At theta_0 = 2*azimuth modulo 360 degrees, the lifts occur at
  % the two cylinder silhouettes. For the default azimuth the
  % positive lift has a=180 degrees and the negative lift has a=0.
  \coordinate (lcAplus) at ({lccx(180)},{lccz(180,0)});
  \coordinate (lcAminus) at ({lccx(0)},{lccz(0,0)});
  \node[anchor=west] at (-2.76,1.12) {$\widehat V$};
  \draw[lc lead] (-2.30,1.08) -- ({lccx(145)},{lccz(145,\LCEta)});
  \node[text=lcTeal,anchor=west] at (.51,.40) {$\widehat S$};
  \draw[lc lead] (.63,.49) -- ({lccx(70)},{lccz(70,0)});
  \node[lc formula,text=lcTeal!77!lcInk]
    at ({lccx(313)},{lccz(313,.32)}) {$\widehat f>0$};
  \node[lc formula,text=lcSienna!86!lcInk]
    at ({lccx(313)},{lccz(313,-.34)}) {$\widehat f<0$};
  \node[text=lcSienna,anchor=south west,inner sep=.65pt]
    at ({lccx(250)},{lccz(250,.44)}) {$\widehat m$};
\end{scope}

\begin{scope}[shift={(0,\LCGlobalBase)}]
  % The determinant of the projected Jacobian changes sign at the
  % apparent fold. The expression below is minus that determinant,
  % up to the positive conversion factor from degrees to radians.
  \def\LCFindFold#1#2{%
    \def\LClo{95}\def\LChi{166}\def\LCn{0}%
    \loop
      \pgfmathsetmacro{\LCmid}{(\LClo+\LChi)/2}%
      \pgfmathsetmacro{\LCjac}{%
        sin(\LCElev)*(\LCMobR+(#1)*cos(\LCmid/2))*cos(\LCmid/2)
        +cos(\LCElev)*((#1)*cos(\LCmid-\LCAzim)/2
        +(\LCMobR+(#1)*cos(\LCmid/2))
          *sin(\LCmid-\LCAzim)*sin(\LCmid/2))}%
      \ifdim\LCjac pt>0pt \let\LClo\LCmid \else \let\LChi\LCmid \fi
      \edef\LCn{\number\numexpr\LCn+1\relax}%
    \ifnum\LCn<14 \repeat
    \let#2\LCmid}
  \LCFindFold{-\LCEta}{\LCFoldLo}
  \LCFindFold{0}{\LCFoldMid}
  \LCFindFold{\LCEta}{\LCFoldHi}
  \LCFindFold{-.31}{\LCFoldGuideLo}
  \LCFindFold{.46}{\LCFoldTrace}

  % Interpolate the fold across the narrow ribbon. All displayed points
  % on this silhouette are still evaluated on M. The fold is shared by
  % both paint regions, avoiding a spurious edge at their join.
  \def\LCFold#1{%
    \LCFoldMid+(\LCFoldHi-\LCFoldLo)*(#1)/(2*\LCEta)
    +(\LCFoldHi+\LCFoldLo-2*\LCFoldMid)*(#1)*(#1)/(2*\LCEta*\LCEta)}
  \def\LCFoldJoin#1#2{-- plot[domain=#1:#2,samples=21]%
    ({lcmx(\LCFold{\LCt},\LCt)},{lcmz(\LCFold{\LCt},\LCt)})}
  \def\LCBackMob{%
    \LCMArc{0}{\LCFoldLo}{-\LCEta}
    \LCFoldJoin{-\LCEta}{\LCEta}
    \LCMJoin{\LCFoldHi}{0}{\LCEta} -- cycle}
  \def\LCFrontMob{%
    \LCMArc{\LCFoldLo}{360}{-\LCEta}
    \LCMJoin{360}{\LCFoldHi}{\LCEta}
    \LCFoldJoin{\LCEta}{-\LCEta} -- cycle}
  \path[fill=lcBlue!90!white] \LCBackMob;
  \draw[lc rim] \LCMArc{0}{\LCFoldLo}{-\LCEta};
  \draw[lc rim] \LCMArc{0}{\LCFoldHi}{\LCEta};
  \draw[lc guide] \LCMArc{0}{\LCFoldGuideLo}{-.31};
  \draw[lc trace] \LCMArc{0}{\LCFoldTrace}{.46};
  \foreach \t in {21,48,75,99}
    \draw[lc guide] ({lcmx(\t,-\LCEta)},{lcmz(\t,-\LCEta)}) -- ({lcmx(\t,\LCEta)},{lcmz(\t,\LCEta)});
  \draw[lc base core] \LCMArc{0}{\LCFoldMid}{0};
  \foreach \t in {38,79}
    \draw[lc normal] ({lcmx(\t,0)},{lcmz(\t,0)}) -- ({lcmx(\t,.46)},{lcmz(\t,.46)});

  % Paint the near side over the rear traces wherever they overlap.
  \path[fill=lcTube!91!lcEdge] \LCFrontMob;
  \begin{scope}
    \clip \LCFrontMob;
    \draw[lcInk!41!lcTube,line width=.54pt,densely dashed] \LCMArc{0}{\LCFoldMid}{0};
  \end{scope}
  \draw[lc rim] \LCMArc{\LCFoldLo}{360}{-\LCEta};
  \draw[lc rim] \LCMArc{\LCFoldHi}{360}{\LCEta};
  \draw[lc guide] \LCMArc{\LCFoldGuideLo}{360}{-.31};
  \draw[lc trace] \LCMArc{\LCFoldTrace}{360}{.46};
  \foreach \t in {151,179,206,233,260,288,315,342}
    \draw[lc guide] ({lcmx(\t,-\LCEta)},{lcmz(\t,-\LCEta)}) -- ({lcmx(\t,\LCEta)},{lcmz(\t,\LCEta)});
  \draw[lc base core] \LCMArc{\LCFoldMid}{360}{0};
  \foreach \t in {163,202,264,307}
    \draw[lc normal] ({lcmx(\t,0)},{lcmz(\t,0)}) -- ({lcmx(\t,.46)},{lcmz(\t,.46)});

  % Schematic cut at theta=0=360. The sienna trace follows s=.46
  % once around the core. It joins the two opposite rays at the cut
  % because M(360,s)=M(0,-s).
  \draw[lcEdge!90,densely dashed,line width=.48pt]
    ({lcmx(0,-\LCEta)},{lcmz(0,-\LCEta)}) -- ({lcmx(0,\LCEta)},{lcmz(0,\LCEta)});
  \draw[lc normal] ({lcmx(0,0)},{lcmz(0,0)}) -- ({lcmx(0,.63)},{lcmz(0,.63)});
  \draw[lc normal,densely dashed] ({lcmx(360,0)},{lcmz(360,0)}) -- ({lcmx(360,.63)},{lcmz(360,.63)});
  \node[lc formula,text=lcSienna,anchor=west] (lcFlip) at (1.43,1.25)
    {$n\mapsto -n$};
  \draw[lc lead] (lcFlip.west) -- ({lcmx(0,.61)},{lcmz(0,.61)});
  \coordinate (lcAx) at ({lcmx(2*\LCAzim+360,0)},{lcmz(2*\LCAzim+360,0)});
  \node[anchor=west] (lcV) at (-2.94,-.73) {$V\subset\Sigma$};
  \draw[lc lead] (lcV.north east) -- ({lcmx(149,.56)},{lcmz(149,.56)});
  \node[anchor=north] at (-.35,-1.70) {$S$};
\end{scope}

% The dashed projection arrows are schematic, not curves in a surface.
\draw[lc proj] (lcAplus)
  .. controls ([shift={(-.58,-.78)}]lcAplus)
     and (-1.76,{.50*\LCGlobalTop+.50*\LCGlobalBase})
  .. (-.98,{.39*\LCGlobalTop+.61*\LCGlobalBase})
  .. controls (.09,{.235*\LCGlobalTop+.765*\LCGlobalBase})
     and (-.32,{\LCGlobalBase-.33}) .. (lcAx);
\draw[lc proj] (lcAminus)
  .. controls ([shift={(.63,-.69)}]lcAminus)
     and (2.96,{.50*\LCGlobalTop+.50*\LCGlobalBase})
  .. (2.83,{.31*\LCGlobalTop+.69*\LCGlobalBase})
  .. controls (2.71,{\LCGlobalBase+.39})
     and (2.15,{\LCGlobalBase-.81}) .. (lcAx);
\node[anchor=south east]
  at (-1.89,{.52*\LCGlobalTop+.48*\LCGlobalBase}) {$\pi_\Sigma$};
\fill[lcTeal] (lcAplus) circle[radius=1.53pt]
  node[anchor=south east,xshift=-1pt,yshift=2pt] {$\widehat x_+$};
\fill[lcTeal] (lcAminus) circle[radius=1.53pt]
  node[anchor=south west,xshift=1pt,yshift=2pt] {$\widehat x_-$};
\fill[lcInk] (lcAx) circle[radius=1.47pt]
  node[anchor=north west,xshift=2pt,yshift=-2pt] {$x$};

% ---------------------- (b) Local construction ----------------------
\begin{scope}[shift={(\LCLocalX,0)}]
  \node[lc title] at (0,\LCTitleY) {(b) Local construction};
  % In 3D these are the ruled patches (u,s,g(u)), rotated in the
  % horizontal plane. Thus transverse fibres are orthogonal to s=0.
  % All drawn objects on a patch use the same local coordinates.
  \def\LCRect#1#2#3#4{%
    \LCLArc{#1}{#2}{#3} \LCLJoin{#2}{#1}{#4} -- cycle}
  \def\LCChartPaths{%
    \draw[lc chart i] \LCRect{-2.15}{.78}{-\LCTubeHalfWidth}{\LCTubeHalfWidth};
    \draw[lc chart j] \LCRect{-.74}{2.15}{-\LCTubeHalfWidth}{\LCTubeHalfWidth};}
  \def\LCLocalFace#1#2#3{%
    \path[lc edge,fill=lcBlue]
      \LCRect{-2.76}{2.76}{-\LCLocalHalfWidth}{\LCLocalHalfWidth};
    \path[fill=#1] \LCRect{-2.76}{2.76}{0}{\LCTubeHalfWidth};
    \path[fill=#2] \LCRect{-2.76}{2.76}{-\LCTubeHalfWidth}{0};
    \path[fill=lcTeal!32!lcEdge,fill opacity=.15]
      \LCRect{-.74}{.78}{-\LCTubeHalfWidth}{\LCTubeHalfWidth};
    \foreach \s in {-\LCTubeHalfWidth,\LCTubeHalfWidth}
      \draw[lc guide] \LCLArc{-2.76}{2.76}{\s};
    \foreach \u in {-2.49,-1.92,-1.34,.99,1.57,2.39}
      \draw[lc guide] ({lclx(\u,-\LCLocalHalfWidth)},{lclz(\u,-\LCLocalHalfWidth)}) -- ({lclx(\u,\LCLocalHalfWidth)},{lclz(\u,\LCLocalHalfWidth)});
    \LCChartPaths
    \draw[#3] \LCLArc{-2.76}{2.76}{0};}
  \def\LCLiftLabel#1#2#3#4{%
    \node[anchor=east,text=lcTeal] at ({lclx(-2.77,0)},{lclz(-2.77,0)}) {$\widehat S$};
    \node[anchor=south west] at ({lclx(2.34,1.14)},{lclz(2.34,1.14)}) {$\widehat\Sigma$};
    \node at ({lclx(-1.58,.40)},{lclz(-1.58,.40)}) {$V_i^{#1}$};
    \node at ({lclx(1.54,.40)},{lclz(1.54,.40)}) {$V_j^{#2}$};
    \node[anchor=north,text=#4] at ({lclx(-1.61,-.16)},{lclz(-1.61,-.16)})
      {$\widehat f#3 0$};}

  \begin{scope}[shift={(0,\LCLocalMid+\LCLocalGap)}]
    \LCLocalFace{lcPlus}{lcMinus}{lc lift core}
    \LCLiftLabel{+}{-}{<}{lcSienna!86!lcInk}
    \coordinate (lcBp) at ({lclx(0,0)},{lclz(0,0)});
    \draw[lc normal] (lcBp) -- ({lclx(0,.73)},{lclz(0,.73)})
      node[anchor=south west,inner sep=.65pt,text=lcSienna] {$\widehat m$};
    \node[lc formula] at (1.53,-.90) {$\widehat f=f_i\circ\pi_\Sigma$};
    \node[anchor=south east,text=lcTeal] at (-.10,.10) {$\widehat x_+$};
  \end{scope}
  \begin{scope}[shift={(0,\LCLocalMid)}]
    \LCLocalFace{lcTube}{lcTube}{lc base core}
    \node[anchor=east] at ({lclx(-2.77,0)},{lclz(-2.77,0)}) {$S$};
    \node[anchor=south west] at ({lclx(2.34,1.14)},{lclz(2.34,1.14)}) {$\Sigma$};
    \node at ({lclx(-1.58,.40)},{lclz(-1.58,.40)}) {$V_i$};
    \node at ({lclx(1.54,.40)},{lclz(1.54,.40)}) {$V_j$};
    \node[anchor=north,text=lcChart] at ({lclx(-1.62,-.16)},{lclz(-1.62,-.16)}) {$V$};
    \coordinate (lcBx) at ({lclx(0,0)},{lclz(0,0)});
    \draw[lc normal] (lcBx) -- ({lclx(0,.73)},{lclz(0,.73)})
      node[anchor=south west,inner sep=.7pt,text=lcSienna] {$n_i$};
    \draw[lc normal] (lcBx) -- ({lclx(0,-.73)},{lclz(0,-.73)})
      node[anchor=north east,inner sep=.7pt,text=lcSienna] {$n_j$};
    \node[lc formula] at (1.68,-1.01) {$\epsilon_{ij}=-1,\; f_j=-f_i$};
    \node[lc formula] at (-1.47,-.86) {$S\cap V_k=f_k^{-1}(0)$};
  \end{scope}
  \begin{scope}[shift={(0,\LCLocalMid-\LCLocalGap)}]
    \LCLocalFace{lcMinus}{lcPlus}{lc lift core}
    \LCLiftLabel{-}{+}{>}{lcTeal!77!lcInk}
    \coordinate (lcBm) at ({lclx(0,0)},{lclz(0,0)});
    \draw[lc normal] (lcBm) -- ({lclx(0,-.73)},{lclz(0,-.73)})
      node[anchor=north east,inner sep=.65pt,text=lcSienna] {$\widehat m$};
    \node[lc formula] at (1.53,-.90) {$\widehat f=-f_i\circ\pi_\Sigma$};
    \node[anchor=south east,text=lcTeal] at (-.10,.10) {$\widehat x_-$};
  \end{scope}

  % The projection arrows join corresponding points, not whole sheets.
  \draw[lc proj] (lcBp)
    .. controls ([shift={(-.29,-.65)}]lcBp) and ([shift={(-.29,.62)}]lcBx)
    .. (lcBx) node[pos=.45,anchor=east,xshift=-1pt] {$\pi_\Sigma$};
  \draw[lc proj] (lcBm)
    .. controls ([shift={(.33,.65)}]lcBm) and ([shift={(.33,-.62)}]lcBx)
    .. (lcBx) node[pos=.31,anchor=west,xshift=1pt] {$\pi_\Sigma$};
  \fill[lcTeal] (lcBp) circle[radius=1.47pt];
  \fill[lcTeal] (lcBm) circle[radius=1.47pt];
  \fill[lcInk] (lcBx) circle[radius=1.47pt]
    node[anchor=north west,xshift=1pt] {$x$};
\end{scope}

\end{tikzpicture}%
}
\endgroup

\caption{The coorienting two-fold cover. \\ \emph{\small TikZ code prepared with the assistance of ChatGPT.} }
\label{fig:local-coorientation-cover}
\end{figure}
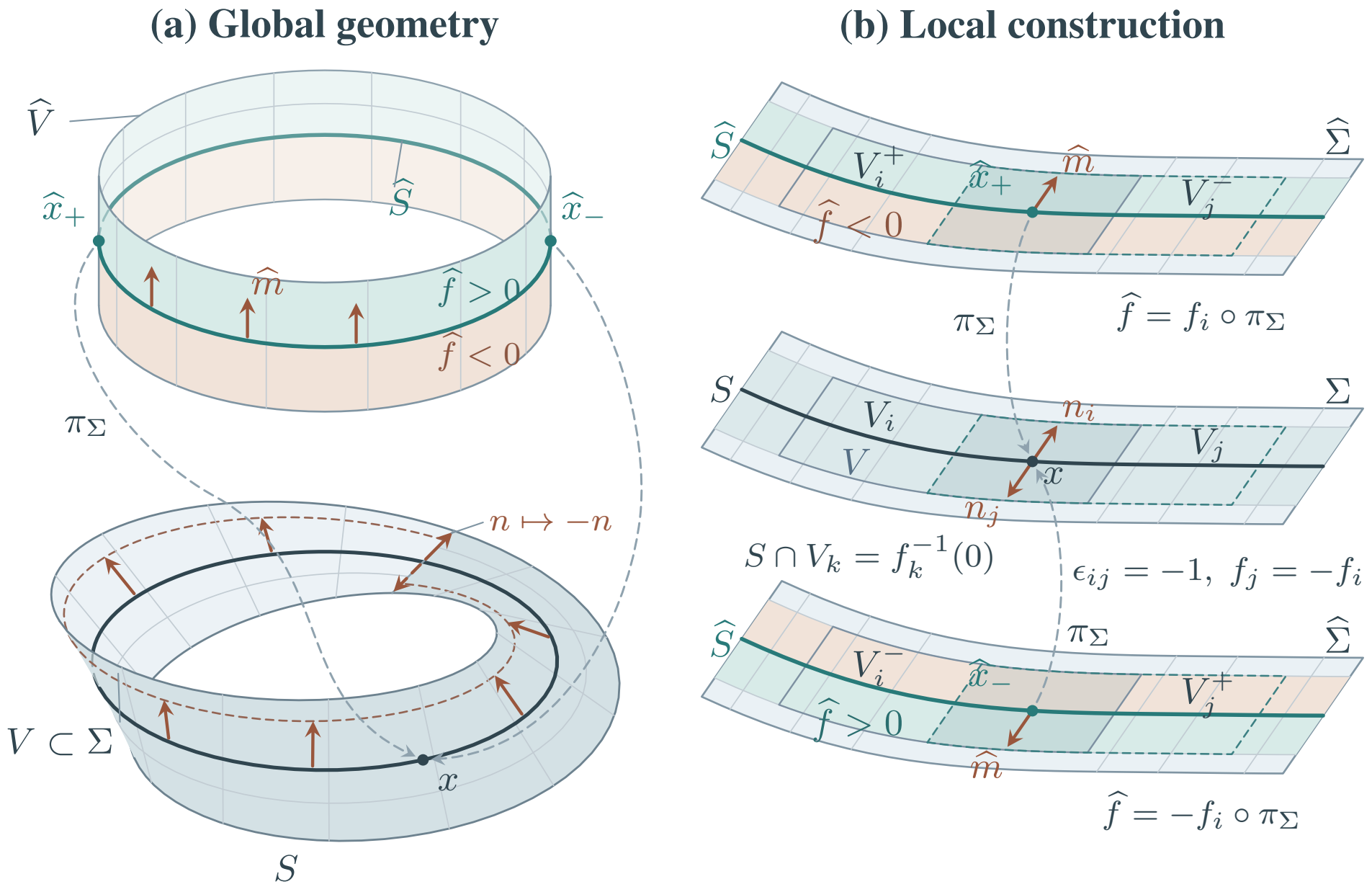

There are instances of an ambient double cover of a manifold, such as in \cite[p.~248, proof of the theorem]{Gal:FM87}, where a mod-two intersection is used to construct a double cover of the ambient
Riemannian manifold in which the full inverse image of a one-sided
compact minimal hypersurface is two-sided. For the hypersurface
line bundle and its unit-vector cover, cf.\ also Benedetti
\cite[\S\S\,13.1--13.2]{Ben:DT21}.

The next step is to lift our hypotheses from the spacetime to the covering.

\begin{Lemma} \label{lem:app-covering-hypotheses}
Equip $\widehat\M$ with $\widehat g=\pi^*g$ and the lifted time
orientation. Each connected component of $\widehat\M$ is globally
hyperbolic and satisfies the metric regularity, curvature, and null
energy hypotheses of Theorem~\ref{thm:main-penrose}.
The function $\widehat T$ is Cauchy temporal, and $\widehat S$
is smooth, spacelike and acausal.
If \eqref{eq:app-local-trapped} holds, then $\widehat S$ satisfies
Definition~\ref{Def_CTS_smeared} with defining data
$(\widehat T,\widehat f)$ and neighbourhood $\pi^{-1}(\Omega)$.
Finally, $(\M,g)$ is future null RT-complete if and only if all
components of $(\widehat\M,\widehat g)$ are future null RT-complete.
\end{Lemma}

\begin{proof}
We use the smooth atlas lifted from $\A$.
In corresponding covering charts, the components of $\widehat g$
and of its curvature are exactly those of $g$ and its curvature. Thus $\widehat g\in W^{1,p}_{\loc}$ and
$\Riem[\widehat g] = \pi^* \Riem[g] \in L^p_{\loc}$.
The null energy condition also lifts. On each evenly covered chart,
the covering map is a smooth local isometry and
$\Ric[\widehat g]=\pi^*\Ric[g]$ almost everywhere. Since this map
preserves null vectors and its inverse preserves sets of measure zero,
Definition~\ref{Def_NEC} holds on the covering manifold.

An inextendible causal curve in $\widehat\M$ projects to an inextendible
causal curve in $\M$: Indeed, if the projection had an endpoint,
its final segment would lie in an evenly covered neighbourhood of
that endpoint. The lifted segment would then lie in one sheet, where the
inverse covering map gives an endpoint, a contradiction.
Consequently, every level of $\widehat T$ is met exactly once by
every inextendible causal curve upstairs, since its projection
meets the corresponding level of $T$ exactly once.
The function $\widehat T$ is temporal because $\pi$ is a local
isometry. Its levels are therefore smooth spacelike Cauchy
hypersurfaces, which implies global hyperbolicity of each component.
The surface $\widehat S$ is a smooth spacelike submanifold of
$\widehat\Sigma$, and it is acausal because $\widehat\Sigma$ is Cauchy.

The expansions for $(\widehat g,\widehat T,\widehat f)$ are
locally the pullbacks of $(\Theta_i^+,\Theta_i^-)$, possibly
interchanged. Since the local defining cover is finite, the
essential-supremum inequalities give a common strictly negative
upper bound for all these local expansions.
The covering map is a local diffeomorphism, so its pullbacks
preserve almost-everywhere inequalities. Consequently,
\begin{equation}
    \esssup_{\pi^{-1}(\Omega)}
 \Theta^\pm_{\widehat g,\widehat T,\widehat f}<0.
\end{equation}
Moreover,
$\pi^{-1}(\Omega)\Subset\pi^{-1}(\U)$ as $\pi$ is proper.
Thus $\widehat S$ satisfies
Definition~\ref{Def_CTS_smeared}.

To check completeness, fix an RT atlas for $g$ and lift its
charts to the cover. Their compatibility with the lifted original
atlas is still $W^{2,p}_{\loc}$, and
$\widehat g\in W^{2,p}_{\loc}$ in this lifted RT atlas.
In corresponding RT charts, the affinely parametrised geodesic
equations are identical. Thus null RT-geodesics project and lift
with the same affine parameter.
Moreover, any extension of a projected RT-geodesic lifts, with
its prescribed starting lift, to an extension in $\widehat \M$ by path
lifting. Conversely, an extension in $\widehat \M$ projects to one
in $\M$. Maximality and finite future affine endpoints are
therefore preserved.
\end{proof}

Galloway and Ling \cite[Lem.~4]{GalLing:18} extend
a cover of a smooth spacelike Cauchy hypersurface to a Lorentzian
cover by taking its product with time. In our construction, the
common timelike flow used to extend the local defining functions
provides the required product decomposition
\eqref{eq:app-temporal-product}.
Global hyperbolicity of each component of the covering spacetime
then follows from the Cauchy property of the levels of $\widehat T$
by \cite[Thm.~2.43]{Min:19}.

\subsection{Penrose theorem without coorientation}

\begin{Thm}
\label{thm:app-penrose}
Replace the coorientation and trapped-surface assumptions in Theorem~\ref{thm:main-penrose} by
Definition~\ref{def:app-local-trapped}, retaining all its other hypotheses. Then the conclusion of Theorem \ref{thm:main-penrose} remains valid, i.e., a noncompact Cauchy hypersurface implies future null RT-incompleteness. Moreover, without the noncompactness assumption, future null RT-completeness implies all conclusions of Theorem~\ref{thm:main-compact-horismos}. The conclusion of Corollary~\ref{cor:main-avoiding-horismos} also remains valid under the same replacement.
\end{Thm}

\begin{proof}

We apply Lemmas~\ref{lem:app-coorienting-cover}
and~\ref{lem:app-covering-hypotheses}:
Let $N$ be a connected component of $\widehat\M$ and fix any
$\widehat p\in N$. Since $\M$ is connected, for any $q\in\M$
there exists a continuous path $\gamma:[0,1]\to\M$ joining
$\pi(\widehat p)$ to $q$. Then $\gamma$ has a  unique
lift $\widehat\gamma:[0,1]\to\widehat\M$ with
$\widehat\gamma(0)=\widehat p$. As
$\widehat\gamma([0,1])$ is connected, it is contained in $N$.
In particular, $\widehat\gamma(1)\in N$ and
$\pi(\widehat\gamma(1))=q$, implying that $\pi(N)=\M$.
Consequently, every connected component of $\widehat\M$ meets each fibre
of $\pi$, so there are at most two such components.
Furthermore, since $\widehat S=\pi^{-1}(S)$, the intersection
$\widehat S\cap N$ is nonempty and, being a closed subset of
$\widehat S$, compact. Thus, each component satisfies the
cooriented trapped-surface hypotheses of the main text.

First suppose that $\M$ has a noncompact Cauchy hypersurface $\Sigma$.
Its inverse image $\pi^{-1}(\Sigma)$ in each component is Cauchy, by the inextendibility argument in
Lemma~\ref{lem:app-covering-hypotheses}, and maps onto $\Sigma$.
It cannot be compact, since its continuous image $\Sigma$ is noncompact.
Theorem~\ref{thm:main-penrose} applies on each component and gives
a future incomplete null RT-geodesic there.
Its projection is future incomplete by
Lemma~\ref{lem:app-covering-hypotheses}.
This proves the incompleteness assertion.

Next we drop the noncompactness assumption and assume future null RT-com\-plete\-ness. The lifted spacetime is future null RT-complete, so
Theorem~\ref{thm:main-compact-horismos} applies on each component.
In particular,
\begin{equation}
    \widehat E:=E_{\widehat g}^+(\widehat S)
\end{equation}
is compact, being the union of at most two compact horismos. Projection and path lifting give
\begin{equation}\label{eq:app-lifted-causal-sets}
 \pi^{-1}(I_g^+(S))=I_{\widehat g}^+(\widehat S),\qquad
 \pi^{-1}(J_g^+(S))=J_{\widehat g}^+(\widehat S).
\end{equation}
Subtracting the two identities then yields
\begin{equation}\label{eq:app-lifted-horismos}
    \pi^{-1}(E_g^+(S))=\widehat E,\qquad
 E_g^+(S)=\pi(\widehat E).
\end{equation}
Thus $E_g^+(S)$ is compact.

The proof of Lemma~\ref{lem:nec-horismos-boundary} applies without
modification, since it does not require a coorientation of $S$.
Indeed, it relies only on global hyperbolicity, compactness and
acausality of $S$, and the push-up property for the $C^1$ metric
in the RT atlas \cite[Thm.~2.7]{Min:19}. Consequently,
\[
 E_g^+(S)=\partial I_g^+(S)=\partial J_g^+(S)
\]
is a nonempty closed achronal topological hypersurface without
boundary containing $S$. Together with the compactness of $E_g^+(S)$
established above, Proposition~\ref{prop:nec-achronal-projection}
now implies that $E_g^+(S)$ is homeomorphic to every Cauchy
hypersurface of $(\M,g)$.

Finally, the lift of any inextendible causal curve in $\M$ to the cover is itself inextendible. It intersects $\widehat E$ by the lifted compact-horismos theorem, and its projection therefore meets $E_g^+(S)$. For timelike curves the intersection is unique by
achronality. Hence the intersection conclusions of
Theorem~\ref{thm:main-compact-horismos} follow.
If an inextendible causal curve avoids $E_g^+(S)$, the same conclusion contradicts future null RT-completeness, proving the final assertion.
\end{proof}

\begin{Remark}\label{rem:app-incomplete-generator}
In Definition~\ref{def:app-local-trapped} choose $\kappa>0$ such
that $\Theta_i^\pm\le-\kappa$ almost everywhere on $\Omega\cap U_i$
for every $i$. Then Corollary~\ref{cor:main-incomplete-generator}
holds with the unordered pair $\{L_i^+(x),L_i^-(x)\}$, which is
independent of the local coorientation.

Indeed, \eqref{eq:app-lifted-horismos} holds without any
completeness assumption. Since $\pi(N)=\M$ for each connected
component $N$ of $\widehat\M$, it follows that
\[
 \pi\bigl(E_{\widehat g}^+(\widehat S)\cap N\bigr)
 = E_g^+(S)\cap\pi(N)
 = E_g^+(S).
\]
Hence $E_{\widehat g}^+(\widehat S)\cap N$ is noncompact
whenever $E_g^+(S)$ is.
By the proof of Lemma~\ref{lem:app-covering-hypotheses} the bound
$-\kappa$ is preserved under lifting. We may therefore apply Corollary~\ref{cor:main-incomplete-generator}
on $N$ and project the resulting geodesic. This preserves
the normalisation and the affine parameter, and any extension of
the projected RT-geodesic would lift to an extension in the covering.
Finally, if $\Sigma$ is a noncompact Cauchy hypersurface of
$(\M,g)$, then, as in the proof of
Theorem~\ref{thm:app-penrose}, $\pi^{-1}(\Sigma)\cap N$
is a Cauchy hypersurface of $N$ and is noncompact since it
maps onto $\Sigma$. Hence the last assertion of
Corollary~\ref{cor:main-incomplete-generator} applies on $N$,
and the conclusion follows by projection as above.
\end{Remark}

\section*{Funding}
M. Kunzinger, R. Steinbauer, and I. Vega-Gonz\'alez were funded partly by the Austrian Science Fund (FWF) [Grants DOI \href{https://doi.org/10.55776/PAT1996423}{10.55776/PAT1996423}, and \href{https://doi.org/10.55776/EFP6}{10.55776/EFP6}].
M. Reintjes was supported by the Hong Kong Research Grants Council (ECS-21306524 and GRF-11303326).
For open access purposes, the authors have applied a CC BY public copyright license to any author accepted manuscript version arising from this submission.

\section*{Acknowledgements}
We thank Jos\'e Senovilla, Argam Ohanyan, and Melanie Graf for helpful discussions. MK and RS are also grateful to the organizers of the workshop \emph{Optimal Transport and Metric Geometry Across Structures} at EPFL, Mathias Braun, Nicola Gigli, and Robert McCann, for creating a stimulating environment in which some of the ideas for this work emerged. 
\paragraph{\emph{Use of artificial intelligence.}}
The authors used LLMs (ChatGPT, Claude) to assist in revising the
exposition, checking mathematical arguments and preparing
the TikZ code for the figures. The final formulation of all results and proofs is due to
the authors, who take full responsibility for the content of this paper.

\section*{Data Availability Statement}

No data is associated with the article.

\section*{Conflict of Interest Statement}

The authors declare no conflict of interest.

\end{document}